\documentclass[11pt]{article}

\usepackage[a4paper,margin=1in]{geometry}
\usepackage{placeins}
\usepackage[T1]{fontenc}
\usepackage{lmodern}
\usepackage{microtype}
\usepackage{setspace}
\usepackage{comment}
\usepackage{tikz}
\usetikzlibrary{decorations.pathreplacing}
\usepackage{amsmath,amssymb,amsthm,mathtools}
\usepackage{bm}
\usepackage{bbm}
\usepackage{algpseudocode}
\usepackage{graphicx}
\usepackage{booktabs}
\usepackage{caption}
\usepackage{subcaption}
\usepackage{bm}
\usepackage{dsfont}

\newcommand{\ind}{\mathds{1}}
\newcommand{\R}{\mathds{R}}
\newcommand{\N}{\mathds{N}}

\newcommand{\E}{\mathds{E}}

\newcommand{\bv}{\bm{v}}

\newcommand{\bx}{\bm{x}}

\newcommand{\Mcal}{\mathcal{M}}
\newcommand{\Ncal}{\mathcal{N}}

\renewcommand{\bar}{\overline}

\DeclareMathOperator*{\argmin}{arg\,min}

\usepackage{enumitem}
\usepackage[ruled,vlined]{algorithm2e}

\usepackage[round,authoryear]{natbib}
\usepackage{xcolor}
\usepackage[
    colorlinks=true,
    linkcolor=blue!60!black,
    citecolor=blue!60!black,
    urlcolor=blue!60!black
]{hyperref}

\mathtoolsset{showonlyrefs}
\newtheorem{theorem}{Theorem}[section]
\newtheorem{proposition}[theorem]{Proposition}
\newtheorem{lemma}[theorem]{Lemma}
\newtheorem{corollary}[theorem]{Corollary}

\theoremstyle{definition}
\newtheorem{definition}[theorem]{Definition}
\newtheorem{assumption}{Assumption}[section]
\newtheorem{example}[theorem]{Example}

\theoremstyle{remark}
\newtheorem{remark}[theorem]{Remark}

\newcommand{\PR}{\mathbb{P}}

\DeclareMathOperator{\Cov}{Cov}

\title{\textbf{Sequential monitoring of concept drift\\ with neural networks
}}

\author{
Patrick Bastian
\and
Tim Kutta
\and
Sophie Langer
}

\date{June 2026}

\begin{document}

\maketitle
\begin{abstract}
We propose an open-ended sequential testing procedure for detecting concept drift in a time series of regressor--response pairs. We consider a nonparametric regression model $Y_t=f_t(X_t)+\varepsilon_t$, where concept drift corresponds to a change in the regression function $f_t$. Our procedure consists of three main steps. First, a neural network estimates the baseline regression function from a historical sample, followed by updates as more data become available. Second, using the network's predictions for recent observations $(X_t,Y_t)$, we generate a stream of empirical residuals. Third, these residuals are fed into a multiscale CUSUM detector that monitors their empirical distribution function for anomalies. The resulting procedure is omnibus consistent against a change in the regression function. \\
Our main probabilistic results include almost-sure convergence rates for the network estimator under serial dependence and an upper-tail Gaussian approximation for the strongly weighted multiscale detector. The latter requires uniform control of the empirical residual process over an unbounded time horizon and yields asymptotic false-alarm control.
\end{abstract}

\section{Introduction}
Machine-learning models are increasingly deployed in environments in which data arrive sequentially and the relationship between inputs and outputs may change over time (\cite{Gama2014ConceptDrift}). A regression estimator that accurately describes the data at the time of training can therefore become unreliable after deployment, even though its architecture and parameters remain unchanged. A particularly consequential form of non-stationarity is \textit{concept drift}, where the conditional relationship between predictors and responses changes over time. Concept drift is distinct from covariate drift, which concerns changes in the marginal distribution of the predictor without necessarily altering the conditional relationship between predictors and the response. Detecting concept drift is therefore an important component of model monitoring, particularly in risk-sensitive applications where continued reliance on an outdated model may quickly lead to harmful decisions (\cite{Gama2014ConceptDrift, Webb2016Characterizing, Hinder2024ConceptDrift}).

In this work, we study concept drift in a sequential nonparametric regression model. Let $Z_t=(X_t,Y_t) \in [0,1]^p\times \mathbb{R}$ denote a potentially dependent regressor--response pair satisfying
\begin{align}
\label{regression-model}
        Y_t=f_t(X_t)+\varepsilon_t,
    \qquad \E[\varepsilon_t\mid X_t]=0,
\end{align}
where $\varepsilon_t$ denotes observational noise and $f_t:[0,1]^p \to \mathbb{R}$ is a time-indexed regression function. We study changes in $f_t$ while assuming that $(X_t,\varepsilon_t)$ is stationary and weakly dependent according to Assumption~\ref{ass:physical-dependence} below. Let $P_X$ denote the stationary marginal law of $X_t$. We observe an initial baseline sample $(Z_1, \ldots, Z_N)$ of size $N$, during which the regression relation is assumed to be stable. After the baseline period, observations arrive sequentially over a potentially unbounded monitoring horizon. To capture concept drift, the input-output relationship $f_t$ in \eqref{regression-model} may switch after an unknown time $t^\star>N$ from an initial state $f^{(1)}$ to a post-change state $f^{(2)}$. 
 The resulting monitoring problem can be formulated as a sequential test of
\begin{equation}
\label{hypotheses}
\begin{aligned}
    H_0 &: f_t=f^{(1)} \quad\text{for all }t\geq 1,\\
    H_1 &: f^{(1)} = f_1=f_2=\ldots = f_{t^\star}
    \neq f_{t^\star+1}=f_{t^\star+2}=\ldots=f^{(2)}.
\end{aligned}
\end{equation}
Here, equality of regression functions is understood $P_X$-almost surely, so $f^{(1)}\neq f^{(2)}$ means $P_X\{x:f^{(1)}(x)\neq f^{(2)}(x)\}>0$.
The objective is to detect the change shortly after it occurs while controlling the probability of a false alarm throughout the monitoring. These two requirements reflect a fundamental trade-off. A large detection delay may lead to prolonged use of an unreliable model, whereas a false alarm may trigger costly interventions, such as unnecessary model inspection, retraining, or the premature disposal of valuable historical data. Accordingly, a monitoring procedure should achieve a small \textit{detection delay}, defined as the time elapsed between the occurrence and detection of a change, while controlling the \textit{false-alarm probability} at a user-specified level.

\textbf{Related work.} Concept-drift detection has been studied extensively in the machine-learning literature. Existing approaches monitor, for example, prediction error, model uncertainty, or discrepancies between data distributions, while adaptive-window methods such as ADWIN provide computationally efficient tools for evolving data streams (\cite{doi:10.1137/1.9781611972771.42, Gama2014ConceptDrift}). This literature is mostly concerned with rapid adaptation and empirical detection performance. Some of these methods also come with theoretical guarantees, but typically not with bounds for the global probability of false alarms, which is the focus of this paper. In parallel, the statistical literature on {\it sequential monitoring} develops procedures with explicit asymptotic false-alarm control over an open-ended monitoring horizon, that is, without a prespecified terminal time. Starting with \cite{chu:stinchcombe:white:1996}, this framework has been extended to increasingly complex data structures. More recent examples include sequences of distributions (\cite{horvath:kokoszka:wang:2021}), high-dimensional time series (\cite{gosmann:stoehr:heiny:dette:2022}), random matrices (\cite{doernemann:2027}),
functional data (\cite{Kutta:kokoszka:2025}), and intraday volatility curves (\cite{andersen:tan:todorov:zhang:2025}). Related procedures monitor changes in moments or in the predictor distribution. For instance, \cite{steland:2026} considers projected second-moment functionals in high-dimensional networks. These procedures, however, do not directly target changes in the conditional mean function $x\mapsto \E(Y\mid X=x)$, i.e., the regression function. For an introduction to sequential monitoring we refer to the monograph of \cite{horvath:rice:2024} and for a comprehensive literature review to \cite{aue:kirch:2024}.
Existing sequential regression monitoring procedures are predominantly formulated for linear or other parametric time series models; see, e.g., \cite{horvath:kokoszka:huskova:steinebach:2004, otto:breitung:2023, ghezzi:rossi:trapani:2025}. 

Nonparametric regression-change tests are also available in the retrospective setting. In particular, \citet{mohr:neumeyer:2020} combine CUSUM and marked empirical processes of residuals to test stability of the conditional mean function.

The above cited regression works explicitly account for fluctuations in their estimators through linear representations. These can be difficult to obtain for general classes of estimators, including neural networks. We avoid the need for such a representation by evaluating the same regression fit on different parts of a held-out test set (which evolves over time). This sample splitting eliminates an important source of bias, but serial dependence can still link training and test data. Accounting for the resulting biases over an infinite time horizon is a main challenge when calibrating our detector.

\textbf{This work.} 
Our main contributions are as follows:
\begin{enumerate}
\item We introduce an open-ended multiscale procedure for detecting changes in a general nonlinear regression function from sequentially arriving, dependent observations. The detector compares empirical distribution functions of estimated residuals and is compatible with a broad class of updating schedules and nonparametric regression estimators.

\item We use neural networks to estimate the unknown regression function and establish corresponding almost-sure $L^2(P_X)$ convergence rates for network classes with bounded output and Lipschitz constant under physical dependence. This result is also of separate interest beyond the monitoring framework.

\item We establish a uniform upper-tail Gaussian approximation for the resulting class of detectors, extending above-threshold approximation to residual-based multiscale monitoring under serial dependence. This result allows asymptotic calibration over an unbounded monitoring horizon for all sufficiently small target false-alarm probabilities.

\end{enumerate}

\textbf{Notation.}
For two nonnegative sequences $(a_n)_{n\geq1}$ and $(b_n)_{n\geq1}$, with $b_n>0$ eventually, we write $a_n=O(b_n)$ if there exist constants $C>0$ and $n_0\in\mathbb N$ such that $a_n\leq Cb_n$ for all $n\geq n_0$. We write $a_n=o(b_n)$ if 
    $(a_n/b_n)\to 0 $ as $n\to\infty$. For a real-valued random variable $U$, define
\begin{align} \label{eq:orlicz}
    \|U\|_{\Psi_2}
:=
\inf\left\{
c>0:
\E\left[\exp(U^2/c^2)\right]\leq2
\right\}.
\end{align}
Denoting the Euclidean norm by $\|\cdot\|_2$, we define the $\Psi_2$-norm of a random vector $V$ by $\|V\|_{\Psi_2}:=\left\|\|V\|_2\right\|_{\Psi_2}$.

\textbf{Overview.} Section~\ref{sec:sequential} presents the monitoring scheme, beginning with the methodology in Section~\ref{sec:distribution-function-monitoring} and its theoretical justification in Sections~\ref{sec:gaussian-approx} and \ref{sec:df-consistency}. The required convergence and stability properties are established for neural networks under serial dependence in Section~\ref{sec:networks}. 
Proofs are deferred to the supplement.

\section{Monitoring for concept drift}
\label{sec:sequential}

In this section, we develop the main monitoring methodology and give its
theoretical justification. Our procedure sequentially splits the data into
a training set for learning the historical regression relation and a test
set for evaluating regression residuals on recent, held-out observations.
At any given time, the residuals are thus evaluated out of sample to
reduce bias. Over time, however, the sample split changes, and former test
observations enter the training sample, so that all observations are
eventually used for training. This procedure follows the popular
test-then-train  principle reviewed by \cite{gunasekara:2023}.

We use the test set residuals in a distributional scan to detect concept
drift. We establish omnibus consistency of this approach in
Proposition~\ref{prop:df-consistency}. The main theoretical challenge,
however, is to calibrate the procedure for time series data. For example,
serial dependence can persist across the split between training and test
sets, and a careful analysis is needed to show that the resulting bias has
an asymptotically negligible effect on the false alarm probability. Asymptotically valid calibration is guaranteed by the Gaussian approximation in our main result, 
Theorem~\ref{thm:df-monitor}.

\subsection{Monitoring methodology}\label{sec:distribution-function-monitoring}

\textbf{The test residuals.} Recall the regression model \eqref{regression-model} and the testing problem \eqref{hypotheses}. At monitoring time $t>N$, the analyst has observed the sample $\mathcal{X}(t):=\{Z_s:1\leq s\leq t\}$ and decides whether concept drift has already occurred. Therefore, the sample is divided into a historical training sample and a subsequent test sample
\begin{align}
\label{eq:train:test}
\mathcal X_{\mathrm{train}}(t)
&:=\{Z_s:1\leq s\leq r_N(t)\},
&\mathcal X_{\mathrm{test}}(t)
&:=\{Z_s:r_N(t)<s\leq t\}.
\end{align}
Here $r_N(t)$ denotes the boundary between the training and test samples and is nondecreasing in $t$. We specify this boundary through a deterministic updating schedule, given by a finite or infinite sequence of integer endpoints
\[
N=R_{0,N}<R_{1,N}<R_{2,N}<\cdots,
\]
where, in case there is a last, finite endpoint $R_{A,N}$, we set $R_{A+1,N}=\infty$. We then define the split into training and test samples as
\[
r_N(t):=R_{a,N}\qquad\text{for }R_{a,N}<t\leq R_{a+1,N}.
\]
Using the growing training sample $\mathcal X_{\mathrm{train}}(t)$, we construct a corresponding regression estimator
\[
\widehat f_{1:r_N(t)}
=\widehat f\bigl(Z_1,\ldots,Z_{r_N(t)}\bigr).
\]
Our monitoring theory does not prescribe a particular estimation method, but instead requires only suitable convergence and stability properties of $\widehat f_{1:r_N(t)}$; see Assumption~\ref{ass:convergence}. It therefore accommodates a broad class of parametric and nonparametric regression estimators. Our main focus is on neural-network least-squares estimators, which are particularly flexible and can adapt to a wide range of structural properties of the target function; see, e.g., \cite{nagler:langer:2026}.

The fitted regression function $\widehat f_{1:r_N(t)}$ is evaluated on the test sample, yielding the residuals
\begin{equation}
\label{eq:residual-definition}
\widehat\varepsilon_{s,t}
:=Y_s-\widehat f_{1:r_N(t)}(X_s),
\qquad r_N(t)<s\leq t.
\end{equation}
By \eqref{regression-model}, these residuals admit the decomposition
\begin{equation}
\label{eq:res:dec}
\widehat\varepsilon_{s,t}
=\bigl[f_s(X_s)-\widehat f_{1:r_N(t)}(X_s)\bigr]+\varepsilon_s.
\end{equation}
Under the null hypothesis, $f_s=f^{(1)}$ for all $s\geq1$, and hence the residuals are close to the model errors $\varepsilon_s$ (provided that $\widehat f_{1:r_N(t)} \approx f^{(1)}$). Under the alternative, suppose that a change has occurred at some time $t^\star<t$ and that the training sample still contains only pre-change observations, that is, $r_N(t)\leq t^\star<t$. In this case, $\widehat f_{1:r_N(t)}$ continues to estimate $f^{(1)}$, whereas $Y_s$ for $t^\star<s\leq t$ is generated according to $f^{(2)}$, leading to a persistent shift
\begin{align}
\label{eq:h}
    \widehat\varepsilon_{s,t}
\approx\bigl[f^{(2)}(X_s)-f^{(1)}(X_s)\bigr]+\varepsilon_s.
\end{align}
This shift need not be in the mean parameter, since $\mathbb{E}\bigl[f^{(2)}(X_s)-f^{(1)}(X_s)\bigr]$ may be $0$. However, 
as we discuss in Section~\ref{sec:df-consistency}, under mild assumptions, the post-change residuals in \eqref{eq:h} follow a different distribution than the pre-change residuals. This makes the change detectable. Our detection strategy is therefore to scan the entire empirical cumulative distribution function (cdf) of residuals for a change.
We define, for $R_{a,N}<i\leq R_{a+1,N}$, the residual indicators as
\begin{equation}
\label{eq:df-updated-indicators}
\widehat h_{a,i}(x)
:=\ind\{Y_i-\widehat f_{1:R_{a,N}}(X_i)\leq x\},
\qquad x\in\R.
\end{equation}
Sums of the residual indicators form the empirical residual distribution functions.

\textbf{The change point detector.}  To describe the scan over the test set, suppose we are at monitoring time $t$ with $R_{a,N}+2\leq t\leq R_{a+1,N}$. We compare the residual indicators from the first $\ell$ observations after $R_{a,N}$ with those from the most recent $\ell$ observations up to and including $t$. The split is illustrated in Figure~\ref{fig:df-monitoring-windows}:
\begin{figure}[h!]
\centering
\begin{tikzpicture}[x=0.62cm,y=0.95cm,>=stealth]

\draw[thick] (0,0) -- (24,0);

\foreach \x in {0.8,1.6,...,18.4}
  \fill (\x,0) circle (0.045);

\foreach \x in {19.2,20.0,...,23.2}
  \fill[gray!55] (\x,0) circle (0.045);

\draw[line width=0.9pt] (0.8,0.18) -- (0.8,-0.18);    
\draw[line width=1.2pt] (8.0,0.24) -- (8.0,-0.24);    
\draw[line width=1.2pt] (18.4,0.24) -- (18.4,-0.24);  
\draw[line width=1.2pt,gray!70] (22.4,0.24) -- (22.4,-0.24); 

\node[below=6pt] at (0.8,0) {$1$};
\node[below=6pt] at (1.6,0) {$2$};
\node[below=4pt] at (3.2,0) {$\cdots$};

\node[below=10pt] at (8.0,0) {$r_N(t)=R_{a,N}$};

\node[below=8pt] at (18.4,0) {$t$};
\node[above=10pt] at (18.4,0) {\footnotesize current time};

\node[below=20pt,gray!70] at (19.2,0) {\footnotesize $t+1$};
\node[below=4pt,gray!70] at (20.8,0) {$\cdots$};
\node[below=8pt,gray!70] at (22.4,0) {$R_{a+1,N}$};

\draw[decorate,decoration={brace,amplitude=5pt}]
  (0.8,1.0) -- (8.0,1.0)
  node[midway,above=6pt] {\footnotesize training sample};

\draw[decorate,decoration={brace,amplitude=5pt}]
  (8.8,1.0) -- (18.4,1.0)
  node[midway,above=6pt] {\footnotesize test sample};

\draw[decorate,decoration={brace,mirror,amplitude=5pt}]
  (8.8,-0.95) -- (12.8,-0.95)
  node[midway,below=8pt,align=center]
  {\footnotesize first $\ell$ observations};

\draw[decorate,decoration={brace,mirror,amplitude=5pt}]
  (14.4,-0.95) -- (18.4,-0.95)
  node[midway,below=7pt,align=center]
  {\footnotesize  most recent $\ell$ observations};

\node at (13.6,-0.83) {\footnotesize $\cdots$};

\end{tikzpicture}
\caption{Training and test samples at time $t$. The detector compares the residual cdfs of the first and most recent $\ell$ test observations. Residuals are computed using the same regression function $\widehat f_{1:R_{a,N}}$ across the entire test sample.}
\label{fig:df-monitoring-windows}
\end{figure}
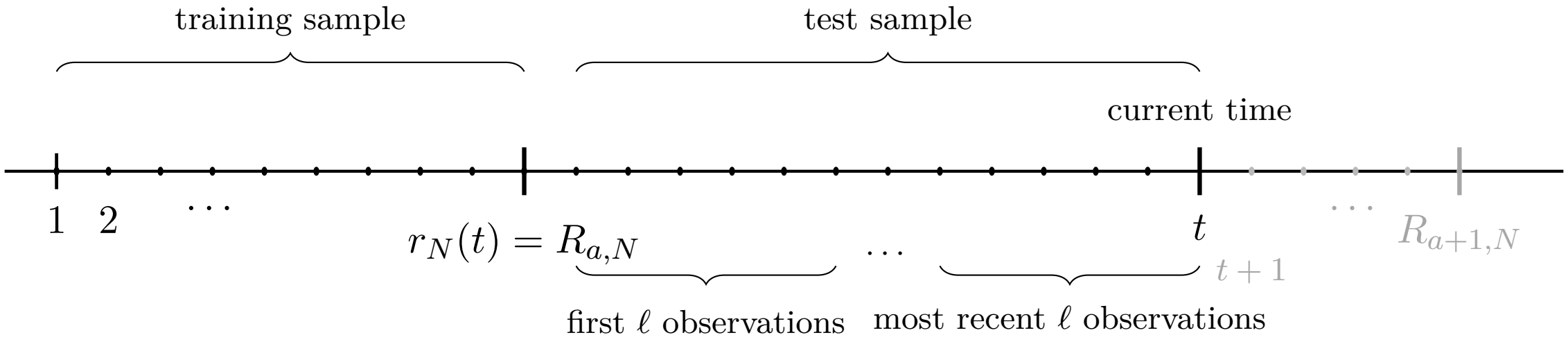
\FloatBarrier
\noindent Now, if there is a change within the test set such that $R_{a,N}+\ell\leq t^\star\leq t-\ell$, the first window only includes pre-change data and the second window only post-change data. A large discrepancy between their empirical cdfs provides evidence for a change.
Since the change time is unknown, we scan over all possible values of $\ell$, subject to the constraint that there be no overlap, i.e. that
\[
1\leq\ell\leq\left\lfloor\frac{t-R_{a,N}}2\right\rfloor.
\]
Similar window constructions of first-$\ell$-versus-last-$\ell$ type have been used in the retrospective change point literature, and we refer to \cite{liu:2021} and \cite{moen:2027} for minimax analyses. These examples, however, are formulated for distributional parameters (a high-dimensional mean and a covariance matrix, respectively), not for the entire cdf.
We now define our detector: For a fixed constant $C>1$, define the weight
\begin{equation}
\label{eq:df-weight}
w_{F,N}(t,\ell)
:=\left[\sqrt\ell\left\{
\log\left(C+\frac N\ell\right)
+\log\left(C+\frac{t-N}N\right)
\right\}\right]^{-1}
\end{equation}
and therewith the weighted contrast at window length $\ell$ 
\begin{equation}
\label{eq:df-window-statistic}
\widehat\Gamma_{F,N}(a,t,\ell)
:=w_{F,N}(t,\ell)
\left\|
\sum_{i=t-\ell+1}^{t}\widehat h_{a,i}
-\sum_{i=R_{a,N}+1}^{R_{a,N}+\ell}\widehat h_{a,i}
\right\|_\infty,
\end{equation}
where $\|g\|_\infty:=\sup_{x\in\R}|g(x)|$ and $\widehat h_{a,i}$ is as in \eqref{eq:df-updated-indicators}. Taking the supremum norm means that we are maximizing over all arguments of the empirical residual distribution functions from the two windows.
The CUSUM detector at time $t$ then scans over all permissible $\ell$,
\begin{equation}
\label{eq:df-time-statistic}
\widehat\Gamma_{F,N}(t)
:=\max_{1\leq\ell\leq\lfloor(t-R_{a,N})/2\rfloor}
\widehat\Gamma_{F,N}(a,t,\ell),
\qquad R_{a,N}<t\leq R_{a+1,N},
\end{equation}
with the convention that a maximum over an empty set is zero. In particular, the detector is zero at the first observation after each update. For subsequent reference, we also define the supremum over the entire monitoring horizon,
\begin{equation}
\label{eq:df-overall-statistics}
\widehat T_{F,N}
:=\sup_{t>N}\widehat\Gamma_{F,N}(t)
=\sup_{a:\,R_{a,N}<\infty}\sup_{R_{a,N}+2\leq t\leq R_{a+1,N}}
\max_{1\leq\ell\leq\lfloor(t-R_{a,N})/2\rfloor}
\widehat\Gamma_{F,N}(a,t,\ell),
\end{equation}
where a supremum over an empty set is zero.

Remark~\ref{rem:weights} below explains the construction and the role of the weights. Given a critical value $q_{\gamma,N}$ for a target false-alarm probability $\gamma$, our procedure raises an alarm at the first time $t>N$ for which 
\begin{align} \label{e:q}
\widehat\Gamma_{F,N}(t)>q_{\gamma,N}.
\end{align}
Algorithm~\ref{alg:1} summarizes the procedure. Section~\ref{sec:gaussian-approx} provides the theoretical basis for choosing the critical value $q_{\gamma,N}$.
\begin{algorithm}[h]
\caption{Sequential monitoring for concept drift}
\label{alg:1}
\KwIn{Initial sample $Z_1,\ldots,Z_N$; incoming observations; update schedule $(R_{a,N})_a$; $C>1$; target false-alarm probability $\gamma$ and corresponding critical value $q_{\gamma,N}$; regression estimation method.}
Set $a:=0$ and fit $\widehat f_{1:N}$ using $Z_1,\ldots,Z_N$.\;
\For{$t=N+1,N+2,\ldots$}{
    Observe $Z_t=(X_t,Y_t)$.\;
    Compute its residual using $\widehat f_{1:R_{a,N}}$ and append it to the current test sample.\;
    Compute $\widehat\Gamma_{F,N}(t)$ from \eqref{eq:df-time-statistic}, using the residuals in the current test sample.\;
    \If{$\widehat\Gamma_{F,N}(t)>q_{\gamma,N}$}{
        Report concept drift at time $t$ and stop monitoring.\;
    }
    \If{$t=R_{a+1,N}$}{
        Set $a:=a+1$ and fit $\widehat f_{1:R_{a,N}}$ using $Z_1,\ldots,Z_{R_{a,N}}$.\;
        Start a new test sample.\;
    }
}
\end{algorithm}

\begin{remark}
\label{rem:weights}
Both under the null hypothesis and the alternative, the multiscale weight function $w_{F,N}(t,\ell)$ plays an important role. Under the null hypothesis, weighting with $w_{F,N}(t,\ell)$ allows for an upper-tail Gaussian approximation as $N \to \infty$. The factor $\sqrt{\ell}$ provides the usual central limit scaling, while the additional logarithmic factors account for repeated scans over different window lengths and an unbounded time horizon. At a fixed residual threshold, the Gaussian counterpart resembles a weighted modulus of continuity for Brownian motion over an infinite horizon; see, e.g., \cite{chevallier2023}. Our analysis additionally requires uniform control over the residual threshold $x$.
Other weights could also be used for Gaussian approximation under $H_0$. Under a fixed change, however, the present weight preserves signal growth of order $\sqrt{\ell}$ up to logarithmic penalties, which is favorable for detecting changes promptly. For related discussions of weighting and detection delay, see \cite{kutta:doernemann:2025,boniece:horvath:trapani:2026}.
\end{remark}

\subsection{Theory for calibration}
\label{sec:gaussian-approx}
In the following we develop an asymptotic justification of our detection methodology. This section is dedicated to theory under $H_0$, and the main result is the Gaussian approximation in Theorem~\ref{thm:df-monitor}, which allows approximation of the critical value in \eqref{e:q} for a given long-run covariance kernel. We begin by stating our main assumptions.

\paragraph{Assumptions.} We study the null behavior of $\widehat T_{F,N}$ in \eqref{eq:df-overall-statistics}. We begin by imposing high-level consistency and regularity assumptions on the regression estimator.

\begin{assumption}
\label{ass:convergence}
Suppose that $H_0$ holds and let
\[
\Delta_r:=\widehat f_{1:r}-f^{(1)}.
\]
Let $\mathcal M:=\operatorname{supp}(P_X)$. There exist constants $a\geq0$, $b\in(0,1/2]$, $\lambda\geq0$, and $B<\infty$ such that, almost surely,
\begin{align}
\label{eq:L2-regression-rate}
\|\Delta_r\|_{L^2(P_X)}
&=O\big((\log r)^a r^{-b}\big),\\
\label{eq:regression-bounded-envelope}
\|\Delta_r\|_{\infty,\mathcal M}
&\leq B\qquad\text{eventually},\\
\label{eq:regression-lipschitz-envelope}
\operatorname{Lip}_{\mathcal M}(\Delta_r)
&=O(r^\lambda).
\end{align}
\end{assumption}
Here $\|g\|_{\infty,\mathcal M}:=\sup_{u\in\mathcal M}|g(u)|$, and $\operatorname{Lip}_{\mathcal M}(g)$ denotes the Lipschitz constant of $g$ on $\mathcal M$ with respect to the Euclidean norm. The first condition \eqref{eq:L2-regression-rate} requires an almost-sure convergence rate as $r\to\infty$. The boundedness and Lipschitz conditions control the stability of the regression error on the support of the regressor distribution. All conditions are satisfied for the neural-network estimator constructed in Section~\ref{sec:networks}.

Next we specify the serial dependence in our model, invoking physical-dependence introduced by \cite{wu2005}. For the statement, suppose that $\{(\varepsilon_t,X_t)\}_{t\in\mathbb Z}$ is a stationary causal Bernoulli shift, i.e.
\begin{equation}
\label{eq:bernoulli-shift}
(\varepsilon_t,X_t)=G(\mathcal F_t),
\qquad
\mathcal F_t:=(\eta_t,\eta_{t-1},\ldots),
\end{equation}
where $(\eta_t)_{t\in\mathbb Z}$ is an iid innovation sequence and $G$ is measurable. Recall the $\Psi_2$-norm in \eqref{eq:orlicz}.

\begin{definition}[$\Psi_2$-physical dependence]
\label{def:physical-dependence}
For $j\geq0$, replace $\eta_{t-j}$ in $\mathcal F_t$ by an independent copy $\eta_{t-j}'$ and write
\begin{equation}
\label{eq:coupled-innovations}
\mathcal F_t^{(j)}
:=(\eta_t,\ldots,\eta_{t-j+1},\eta_{t-j}',\eta_{t-j-1},\ldots),
\qquad
(\varepsilon_t^{(j)},X_t^{(j)}):=G(\mathcal F_t^{(j)}).
\end{equation}
For $j=0$, the coupled sequence is $\mathcal F_t^{(0)}=(\eta_t',\eta_{t-1},\ldots)$. The corresponding physical-dependence coefficient is
\begin{equation}
\label{eq:physical-dependence}
\delta_{\Psi_2}(j)
:=\big\|\varepsilon_t-\varepsilon_t^{(j)}\big\|_{\Psi_2}
+\big\|X_t-X_t^{(j)}\big\|_{\Psi_2}.
\end{equation}
By stationarity, $\delta_{\Psi_2}(j)$ does not depend on $t$.
\end{definition}

$\delta_{\Psi_2}(j)$ measures the effect of replacing the innovation from $j$ periods ago on the current observation. Geometric decay of these coefficients formalizes short-range dependence. 

\begin{assumption}
\label{ass:physical-dependence}
We have $\E\varepsilon_0=0$ and $\|\varepsilon_0\|_{\Psi_2}<\infty$. Moreover, there exist constants $A>0$ and $\rho\in(0,1)$ such that
\[
\delta_{\Psi_2}(j)\leq A\rho^j
\qquad\text{for every }j\geq0.
\]
\end{assumption}

Our last assumption concerns the conditional residual distributions, which we assume have a bounded density. Heuristically, this ensures that a small perturbation of a model error influences its indicator only with a small probability. Mathematically it is used in our proofs to replace the regression residuals by the true model errors.

\begin{assumption}
\label{ass:df-regularity}
Under $H_0$, the conditional law of $\varepsilon_t$ given $X_t=u$ admits a density $p_{\varepsilon\mid X}(\cdot\mid u)$ satisfying
\begin{equation}
\label{eq:df-density}
\sup_{u\in[0,1]^p}\sup_{z\in\R}
p_{\varepsilon\mid X}(z\mid u)\leq M<\infty.
\end{equation}
\end{assumption}

\textbf{Gaussian approximation.} Let $F_\varepsilon$ denote the marginal distribution function of $\varepsilon_t$ and put $\xi_t(x):=\ind\{\varepsilon_t\leq x\}-F_\varepsilon(x)$. The long-run covariance kernel of the centered error-indicator process is
\begin{equation}
\label{eq:df-long-run-covariance}
\Gamma_F(x,y)
:=\sum_{r\in\mathbb Z}\Cov\{\xi_0(x),\xi_r(y)\},
\qquad x,y\in\R.
\end{equation}
Under Assumptions~\ref{ass:physical-dependence} and \ref{ass:df-regularity}, the series is absolutely convergent. Let $\mathbb K_F$ be a centered Gaussian process with covariance
\begin{equation}
\label{eq:df-kiefer-covariance}
\Cov\{\mathbb K_F(x,s),\mathbb K_F(y,t)\}
=(s\wedge t)\Gamma_F(x,y),
\qquad s,t\geq0.
\end{equation}
Gaussian approximations of empirical distribution functions are naturally expressed through such Kiefer--M\"uller processes; see \cite{shorack:wellner:1986} and, for stationary dependent sequences, \cite{berkes:hormann:schauer:2009,dedecker:merlevede:rio:2013}. To describe the Gaussian approximation, we rescale monitoring times and window lengths by $N$ and pass from the resulting grid to a continuous domain.
For every finite update endpoint, set
\begin{equation}
\label{eq:df-rescaled-update}
\rho_{a,N}:=\frac{R_{a,N}-N}{N}.
\end{equation}
With $s=(t-N)/N$ and $h=\ell/N$, the corresponding continuous domain is
\begin{equation}
\label{eq:df-schedule-domain}
\mathcal D_{F,N}
:=\bigcup_{a\geq0}
\left\{(a,s,h):
\rho_{a,N}<s\leq\rho_{a+1,N},\quad
0<h\leq\frac{s-\rho_{a,N}}2
\right\},
\end{equation}
where $\rho_{a+1,N}=\infty$ if $R_{a+1,N}=\infty$. The Gaussian statistic corresponding to \eqref{eq:df-overall-statistics} is
\begin{equation}
\label{eq:df-gaussian-benchmark}
T_{F,N}^{G}
:=\sup_{(a,s,h)\in\mathcal D_{F,N}}
\frac{
\left\|
\mathbb K_F(\cdot,s)-\mathbb K_F(\cdot,s-h)
-\mathbb K_F(\cdot,\rho_{a,N}+h)
+\mathbb K_F(\cdot,\rho_{a,N})
\right\|_\infty
}{\sqrt h\{\log(C+1/h)+\log(C+s)\}}.
\end{equation}
The two Gaussian increments in the numerator have the same length $h$ and correspond to the two residual blocks in \eqref{eq:df-window-statistic}. The update endpoints enter through the rescaled locations $\rho_{a,N}$. Since we do not assume that these locations converge, the limiting theorem takes the form of a Gaussian approximation (with a Gaussian still depending on $N$). The approximation holds for all sufficiently large thresholds $q$; this is similar to the phenomenon of above-threshold convergence, described by \cite{koehne:mies:2025}. Why is the approximation not given for all thresholds? 
This formulation reflects the different treatment of long and short windows in our proof. On long windows, the residual-indicator sums can be approximated by Gaussians. On short windows, our proofs do not yield a Gaussian approximation, but we can show that the small window contributions are collectively bounded by a finite constant (with probability tending to one). Above this constant, the long windows dominate, allowing an approximation of the upper quantiles (which are the quantiles relevant for testing).

\begin{theorem}
\label{thm:df-monitor}
Suppose that $H_0$ and Assumptions~\ref{ass:physical-dependence}, \ref{ass:convergence}, and \ref{ass:df-regularity} hold. Consider any deterministic update schedule satisfying
\begin{equation}
\label{eq:df-update-spacing}
\inf_{a\geq0}(R_{a+1,N}-R_{a,N})\geq c_R N,
\end{equation}
where $c_R>0$ is fixed across $N$ and the schedules under consideration. Then $T_{F,N}^{G}<\infty$ almost surely for every $N$. Moreover, there exists a finite constant $\tau_F$, independent of the particular schedule, such that
\begin{equation}
\label{eq:df-tail-approximation}
\sup_{q>\tau_F}
\left|
\PR(\widehat T_{F,N}>q)-\PR(T_{F,N}^{G}>q)
\right|\longrightarrow0.
\end{equation}
If $\Gamma_F(x_0,x_0)>0$ for some $x_0\in\R$, then for every $K<\infty$ there is $p_K>0$ such that
\begin{equation}
\label{eq:df-uniform-unbounded-support}
\PR(T_{F,N}^{G}>K)\geq p_K
\end{equation}
for every $N$ and every valid update schedule.
\end{theorem}

The proof is given in the supplement. The condition $\Gamma_F(x_0,x_0)>0$ excludes a degenerate Gaussian statistic. The uniform lower bound in \eqref{eq:df-uniform-unbounded-support} ensures that the relevant quantiles exceed $\tau_F$ for sufficiently small significance levels.

\begin{remark} $ $
\begin{itemize}
    \item[1)] \textit{On the proof of Theorem \ref{thm:df-monitor}.}
The proof of Theorem~\ref{thm:df-monitor} develops tools for uniform control over an unbounded monitoring horizon and all window lengths. Proofs of asymptotic validity for sequential monitoring typically combine a Gaussian approximation on part of the time domain with uniform bounds on the remaining indices; see \cite{aue:kirch:2024}. One example of the latter is the use of global modulus-of-continuity bounds for partial sum processes in \cite{bastian:kutta:2025}. Here, we obtain quantitative bounds through a dyadic shell argument. Such arguments are widely used in empirical process theory and M-estimation to decompose an index set into more homogeneous subclasses on which suitable maximal inequalities can be applied \cite{Shao:1996, kosorok:2008, howard:ramdas:mcauliffe:sekhon:2021}. We use this decomposition to control both distant monitoring times and windows that are short relative to the relevant time horizon. This approach may also be useful for other multiscale monitoring problems.\\
One challenge is controlling the difference between the empirical cdfs of estimated residuals and model errors over the infinite time horizon and all scales. The $\Psi_2$-physical-dependence bounds are not inherited in the same form by indicator functions, so we develop concentration bounds tailored to the residual empirical process. A second challenge is making these bounds summable across all update intervals, time shells, and window scales. This requires simultaneous control of the regression remainder and the variances of the centered indicator differences. 
\item[2)]\textit{On the updating schedule.}
Condition~\eqref{eq:df-update-spacing} requires update intervals to have length at least a fixed fraction of the baseline sample size. Frequent updating is computationally costly and leaves fewer test observations for scanning. As the training sample grows, increasing the distance between updates may therefore be useful. For example, $R_{a,N}=2^aN$, $a\geq0$, doubles the training sample at each update and satisfies \eqref{eq:df-update-spacing} with $c_R=1$. For this schedule $\rho_{a,N}=2^a-1$, so the Gaussian benchmark $T_{F,N}^{G}$ has the same distribution for every $N$. We impose no upper bound on these distances and allow updates to terminate, using the convention $R_{a+1,N}=\infty$ after the last finite update endpoint.
\end{itemize}
\end{remark}

With the Gaussian approximation of Theorem \ref{thm:df-monitor} in place, we can formulate our main result on asymptotic control of the false-alarm probability.

\begin{corollary}
\label{cor:df-calibration}
Under the assumptions of Theorem~\ref{thm:df-monitor}, suppose additionally that $\Gamma_F(x_0,x_0)>0$ for some $x_0\in\R$. Fix $\gamma\in(0,1)$ and define the schedule-specific Gaussian quantile
\begin{equation}
\label{eq:df-gaussian-quantile}
q_{\gamma,N}
:=\inf\{q\in\R:\PR(T_{F,N}^{G}\leq q)\geq1-\gamma\}.
\end{equation}
If $\gamma$ is sufficiently small, then
\begin{equation}
\label{eq:df-calibration}
\PR(\widehat T_{F,N}>q_{\gamma,N})\longrightarrow\gamma.
\end{equation}
\end{corollary}

The event in \eqref{eq:df-calibration} is precisely the event that the sequential procedure raises at least one false alarm over the entire monitoring horizon. 
The Gaussian statistic is not pivotal because it still depends on the (unknown) long-run covariance kernel $\Gamma_F$ and on the (known) update schedule through $\rho_{a,N}$. For numerical calibration on a finite threshold grid, the covariance kernel can be estimated from residual-indicator vectors using, for example, the heteroskedasticity and autocorrelation consistent (HAC) estimator of \citet{newey:west:1987}.

\begin{remark}
Mathematically, our detector is based on monitoring the empirical cdf of estimated residuals. It therefore connects to the well-developed literature on residual empirical processes. Such processes have been studied in stochastic regression and time series models, e.g., by \citet{lee:wei:1999}, as well as in nonparametric regression, where estimation of the regression function can have a non-negligible effect on the residual process \citep{khmaladze:koul:2009}. Bootstrap methods for residual processes have been investigated by \citet{neumeyer:vankeilegom:2019}. Sequential residual empirical processes have further been used for change-point analysis in nonparametric regression and autoregression \citep{neumeyer:vankeilegom:2009,selk:neumeyer:2013}.

Our work can be viewed as a continuation of this research line, extending residual empirical process methodology to open-ended multiscale monitoring and allowing the underlying regression relation to be estimated by a neural network. A key feature of our construction is that it avoids requiring an asymptotic linear representation of the regression estimator, which is generally unavailable for flexible estimators such as neural networks. It does so by avoiding in-sample evaluations of the estimator. Rather, we follow a test-then-train pipeline, where test and training sets are (at each time) non-overlapping.  
The mathematical idea is then to decouple the monitoring observations from the training past through an innovation-replacement argument. Then, conditional on the training sample, the fitted regression function acts as a fixed disturbance of the residuals. Across the training set, we use the same regression fit, so the resulting conditional mean distortion cancels exactly in their difference. The remaining centered indicator-difference process has a shrinking conditional $L^2$ radius, controlled by the $L^2(P_X)$ regression rate and the conditional-density bound. 

\end{remark}

\subsection{Consistency against concept drift}
\label{sec:df-consistency}

We turn to the asymptotic theory of detecting concept drift with our monitoring statistic. Our main result is omnibus consistency against a general (fixed) alternative.

As before, assume that $(X_t,\varepsilon_t)_{t\in\mathbb Z}$ is a stationary causal Bernoulli shift satisfying the physical-dependence and conditional-density bounds in Assumptions~\ref{ass:physical-dependence} and \ref{ass:df-regularity}, with $\E[\varepsilon_t\mid X_t]=0$. However, the regression function now changes, as in \eqref{hypotheses}, after a deterministic time $t_N^\star>N$ from $f^{(1)}$ to $f^{(2)}$, with the difference satisfying $0<\|f^{(2)}-f^{(1)}\|_{L^2(P_X)}<\infty$. We also continue to impose Assumption~\ref{ass:convergence} for data generated under the null $Y_t^{(1)}=f^{(1)}(X_t)+\varepsilon_t$ (so that it applies to every fit computed entirely from pre-change observations).

To see why any such fixed change alters the residual distribution, suppose for the moment that the pre-change estimator equals $f^{(1)}$. Since $\E[\varepsilon_0\mid X_0]=0$, the second moment of the residual changes by
\begin{align} \label{e:normdiff}
    \E\bigl[(\varepsilon_0+f^{(2)}(X_0)-f^{(1)}(X_0))^2\bigr]
-\E[\varepsilon_0^2]
=\|f^{(2)}-f^{(1)}\|_{L^2(P_X)}^2>0.
\end{align}
Consequently, writing $F_\varepsilon^{(2)}$ for the distribution function of $\varepsilon_0+f^{(2)}(X_0)-f^{(1)}(X_0)$, we have $\|F_\varepsilon^{(2)}-F_\varepsilon\|_\infty>0$. To turn this distributional difference into a detectable signal, the change must leave sufficiently many observations on either side within the same update interval. The following result makes this requirement precise.

\begin{proposition}
\label{prop:df-consistency}
Consider the fixed-alternative model described above and a deterministic update schedule satisfying the spacing condition of Theorem~\ref{thm:df-monitor}. Let $a_N$ satisfy $R_{a_N,N}<t_N^\star<R_{a_N+1,N}$, and suppose that
\begin{equation}
\label{eq:df-change-separation}
\frac{\min\{t_N^\star-R_{a_N,N},\,R_{a_N+1,N}-t_N^\star\}}
{(\log t_N^\star)^2}
\longrightarrow\infty.
\end{equation}
Then, with $\ell_N:=\min\{t_N^\star-R_{a_N,N},\,R_{a_N+1,N}-t_N^\star\}$,
\begin{equation}
\label{eq:df-power-divergence}
\widehat\Gamma_{F,N}(t_N^\star+\ell_N)
\xrightarrow{\PR}\infty.
\end{equation}
In particular, for every fixed $\gamma\in(0,1)$, the procedure using the Gaussian critical values in \eqref{eq:df-gaussian-quantile} satisfies
\begin{equation}
\label{eq:df-power-consistency}
\PR(\widehat T_{F,N}>q_{\gamma,N})\longrightarrow1.
\end{equation}
\end{proposition}

The proof is given in the supplement. Notice that at time $t_N^\star+\ell_N$, the first scanning window lies entirely before the change and the second window entirely after it. Both use the same estimate of $f^{(1)}$, learned from pre-change observations. Their empirical distribution functions converge to different limits, and condition~\eqref{eq:df-change-separation} ensures that the resulting weighted signal diverges. 
Importantly, we do not require the change to remain a fixed fraction of an update interval away from its endpoints. For example, when $t_N^\star=O(N)$, distances of order $(\log N)^3$ from both endpoints suffice. The result also allows $t_N^\star/N\to\infty$ rapidly, as long as \eqref{eq:df-change-separation} is still satisfied.

\begin{remark}
The omnibus consistency result in Proposition~\ref{prop:df-consistency} holds
against any alternative for which $\|f^{(2)}-f^{(1)}\|_{L^2(P_X)}^2>0$.
However, condition~\eqref{eq:df-change-separation} imposes a logarithmic
lower bound on the distance between the change time $t^\star$ and the
nearest updating point. One way to remove this technical restriction is
to set $R_{0,N}=\lfloor\kappa N\rfloor$ for some $\kappa\in(0,1)$ and
to redefine $r_N(t)$ by
\[
r_N(t):=R_{a-1,N}
\qquad\text{for } R_{a,N}<t\leq R_{a+1,N}, \quad a\geq 1.
\]
With this choice, consecutive test sets overlap, so a change near the
boundary of one test set lies well inside another.
\end{remark}

\section{Learning the regression function}
\label{sec:networks}
Our monitoring procedure relies on residuals computed from an estimate of the pre-change regression function. The accuracy and stability of this estimate are therefore essential for the subsequent detection step. In particular, the estimator needs to fulfill Assumption \ref{ass:convergence}. This section constructs such regression estimators. Throughout, we work under $H_0$, write $f:=f^{(1)}$, and let $\mathcal M=\operatorname{supp}(P_X)\subseteq[0,1]^p$. We always impose the causal Bernoulli-shift representation and Assumption~\ref{ass:physical-dependence}.

Least squares provide a common starting point for the estimator construction.  Given training observations $(X_t,Y_t)$, $t=1,\ldots,n$, we fit $f$ over a prespecified class $\mathcal G_n$ by minimizing the average squared prediction error, i.e.,
\begin{align}
\label{eq:nn-empirical-risk}
\widehat f_{1:n}\in\argmin_{h\in\mathcal G_n}R_n(h), \qquad R_n(h):=\frac1n\sum_{t=1}^n\{Y_t-h(X_t)\}^2,
\qquad h\in\mathcal G_n.
\end{align}
We take a measurable minimizer whenever it exists. The choice of $\mathcal G_n$, which may depend on $n$, determines the resulting estimator. 

To satisfy Assumption~\ref{ass:convergence}, the estimation error
must converge almost surely in $L^2(P_X)$ at a polynomial rate,
up to logarithmic factors, remain eventually uniformly bounded
on $\mathcal M$, and have an at most polynomially growing
Lipschitz constant. The following examples illustrate how
classical least-squares estimators meet these requirements.

\begin{example}
\label{ex:classical-learners}
 Suppose that the regression model \eqref{regression-model} and
Assumption~\ref{ass:physical-dependence} hold, with $f$ bounded
and Lipschitz on $\mathcal M$. The following two least-squares
estimators satisfy Assumption~\ref{ass:convergence}

\smallskip
\noindent\textit{(i) Parametric regression.}
Let $\psi:[0,1]^p\to\mathbb R^d$ be a fixed vector of bounded
Lipschitz functions, and suppose that
$f(x)=\beta_0^\top\psi(x)$ on $\mathcal M$.
For a fixed compact set $\Theta\subset\mathbb R^d$ containing
$\beta_0$, let $\widehat f_{1:n}$ be a measurable least-squares
minimizer over
$\{x\mapsto\beta^\top\psi(x):\beta\in\Theta\}$.
Then 
\[
\|\widehat f_{1:n}-f\|_{L^2(P_X)}
=O_{\mathrm{a.s.}}\!\left(
n^{-1/2}(\log n)^{3/2}
\right).
\]
Compactness of $\Theta$ and the regularity of $\psi$ give
deterministic uniform bounds on the fitted functions and their
Lipschitz constants. Consequently,
Assumption~\ref{ass:convergence} holds with
$a=3/2$, $b=1/2$, and $\lambda=0$.
This includes linear regression and regression on a fixed
collection of polynomial features.

\smallskip
\noindent\textit{(ii) Spline regression.}
Let $\{B_{j,n}:1\le j\le J_n\}$ be the tensor-product linear
B-spline basis on $[0,1]^p$, with $q_n$ equally spaced
subintervals per coordinate and $J_n=(q_n+1)^p$.
The basis functions are nonnegative and sum to one.
Fix a coefficient bound $B_{\mathrm{spl}}>\|f\|_{\infty,\mathcal M}$
and let $\widehat f_{1:n}$ be a measurable least-squares minimizer over
\[
\mathcal S_n
:=
\left\{
x\mapsto\sum_{j=1}^{J_n}\theta_j B_{j,n}(x):
|\theta_j|\le B_{\mathrm{spl}},\quad 1\le j\le J_n
\right\}.
\]
Choose
$q_n\asymp\{n/(\log n)^3\}^{1/(p+2)}$.
Then
\[
\|\widehat f_{1:n}-f\|_{L^2(P_X)}
=O_{\mathrm{a.s.}}\!\left(
n^{-1/(p+2)}(\log n)^{3/(p+2)}
\right).
\]
The coefficient constraint also yields, deterministically,
\[
\|\widehat f_{1:n}-f\|_{\infty,\mathcal M}\le 2B_{\mathrm{spl}},
\qquad
\operatorname{Lip}_{\mathcal M}(\widehat f_{1:n}-f)
\le C B_{\mathrm{spl}}q_n+\operatorname{Lip}_{\mathcal M}(f),
\]
where $C$ depends only on $p$.
Thus Assumption~\ref{ass:convergence} holds with
$a=3/(p+2)$, $b=1/(p+2)$, and $\lambda=1/(p+2)$.
Both rates follow from Proposition \ref{prop:dependent-oracle}. A complete proof is provided in Appendix \ref{sec:stoch-bound}.
\end{example}

In the following, we focus on neural network estimators which are particularly suitable for estimating complex nonparametric
regression functions \citep{schmidt-hieber2020nonparametric, kohler2021rate}.

To show that a network estimator fulfills \autoref{ass:convergence} under the physical dependence of \autoref{ass:physical-dependence}, we need to establish an almost sure $L_2$-convergence result. This complements existing work on the expected $L_2$-convergence rate under independent observations \citep{schmidt-hieber2020nonparametric, nagler:langer:2026, kohler2021rate} and under mixing-type dependencies \citep{MaSafikhani2022TemporallyDependent, KurisuFukamiKoike2025Adaptive}. The resulting convergence analysis is therefore of independent interest beyond the monitoring application.

To obtain quantitative convergence rates, we impose further assumptions on the regression function $f$. A common starting point to avoid obtaining trivial results \cite[Section 2]{gyorfi2002distribution} is to impose some smoothness conditions.

\begin{definition}[Hölder smoothness]
\label{def:holder-smoothness}
Let $K\subset\mathbb R^p$ be a compact rectangle, and let
$s,C>0$. Write
\[
r:=\lceil s\rceil-1,
\qquad
\alpha:=s-r\in(0,1].
\]
The Hölder ball $\mathcal H_s(K,C)$ consists of functions
$f:K\to\mathbb R$ with partial derivatives through order $r$
satisfying
\[
\sum_{|\nu|\le r}
\|\partial^\nu f\|_{\infty,K}
+
\sum_{|\nu|=r}
\sup_{\substack{x,y\in K\\x\ne y}}
\frac{|\partial^\nu f(x)-\partial^\nu f(y)|}
     {\|x-y\|_\infty^\alpha}
\le C,
\]
where $\nu\in\mathbb N_0^p$ is a multiindex and
$\partial^0f:=f$.
\end{definition}
In particular, $s=1$ gives bounded Lipschitz functions. For integer $s\ge2$, derivatives of order $s-1$ are Lipschitz.

For regression functions $f\in\mathcal{H}_s(K,C)$,
\citet{stone1982optimal} established the optimal $L^2$ convergence
rate $n^{-s/(2s+p)}$ in probability under independent observations
and suitable regularity conditions on the design and noise. As the input dimension $p$ increases, this rate deteriorates significantly, which is known as the \emph{curse of dimensionality}. Faster rates become possible when the regression function has compositional structure \citep{schmidt-hieber2020nonparametric, kohler2021rate}, or when the covariate distribution is supported on a set of low intrinsic
dimension \citep{nakada2020adaptive}. In \cite{nagler:langer:2026} these two assumptions are combined, which provides a very flexible class of regression functions. Here the intrinsic dimension of inputs or intermediate layers of the composition are measured via the Minkowski dimension, defined as follows.

\begin{definition}[Minkowski dimension]
    The Minkowski dimension of a bounded set $\Mcal \subset \R^D$ is defined as
    \begin{align*}
        \dim_M(\Mcal) := \limsup_{\epsilon \to 0} \frac{\log \Ncal(\epsilon, \Mcal, \| \cdot \|_\infty)}{\log(1/\epsilon)},
    \end{align*}
    where $\Ncal(\epsilon,\Mcal,\|\cdot\|_\infty)$ is the smallest
number of sup-norm balls of radius $\epsilon$ covering $\Mcal$.
\end{definition}

Following \cite{nagler:langer:2026}, we consider regression function with compositional structure and low intrinsic dimensionality defined below.
\newpage

\begin{definition}[Compositional structure and intrinsic dimension]
\label{def:compos_structure}
There exist a nonnegative integer $q$, positive integers
$D_0,\ldots,D_{q+1}$ with $D_0=p$ and $D_{q+1}=1$, constants
$K\ge1$, $C>0$, a covering constant $C_{\mathcal M}>0$ independent of $n$, and maps
$g_i:[-K,K]^{D_i}\to[-K,K]^{D_{i+1}}$ and a smoothness and intrinsic dimension parameter set
\begin{align}
\label{eq:parameterset}
    \mathcal{P}=\{(d_{ij}, s_{ij}) \in \R_{\geq 1} \times \R_{\geq 1}: i=0, \dots, q, j=1, \dots, D_{i+1}\},
\end{align}
such that
\begin{equation}
\label{eq:nn-composition}
f=g_q\circ g_{q-1}\circ\cdots\circ g_0.
\end{equation}
Write $g_i=(g_{ij})_{j=1}^{D_{i+1}}$ and define the partial compositions
\[
G_{-1}:=\operatorname{id},
\qquad G_i:=g_i\circ\cdots\circ g_0,
\qquad i=0,\ldots,q.
\]
Each $g_i$ satisfies the following conditions.
    \begin{itemize}
        \item[\textnormal{(C)}] (\emph{Coordinate sparsity}) There exist a subset $S_{ij} \subseteq \{1, \dots, D_i\}$ and a function
        $\bar g_{ij}:[-K,K]^{|S_{ij}|}\to[-K,K]$ such that
        \[
        g_{ij}(\bx)=\bar g_{ij}(\pi_{S_{ij}}(\bx)),
        \]
        where $\pi_{S_{ij}}(\bx)=(x_k)_{k\in S_{ij}}$ is the coordinate projection, with the selected coordinates listed in increasing order.
        \item[\textnormal{(S)}] (\emph{Smoothness}) The reduced function satisfies
        $\bar g_{ij}\in\mathcal{H}_{s_{ij}}([-K,K]^{|S_{ij}|},C)$ with $s_{ij}\ge1$.
        \item[\textnormal{(M)}] (\emph{Intrinsic dimension}) The component input set
        $\mathcal M_{ij}:=\pi_{S_{ij}}(G_{i-1}(\mathcal M))$
        satisfies the covering bound
        \begin{equation}
        \label{eq:nn-minkowski-dimension}
        \Ncal(\eta,\mathcal M_{ij},\|\cdot\|_\infty)
        \le C_{\mathcal M}\eta^{-d_{ij}},
        \qquad 0<\eta\le1.
        \end{equation}
        In particular, $\mathcal M_{0j}=\pi_{S_{0j}}(\mathcal M)$.
    \end{itemize}
The corresponding class of compositional models is defined as
\begin{align*}
        \mathcal{G}(q, \mathcal{P}, \bm{D})=\{f \text{ of the form }\eqref{eq:nn-composition}\}.
        \end{align*}
\end{definition}
Intuitively, this function class describes functions that are formed by compositions of potentially simpler functions with smaller input dimension of each component. The lower intrinsic dimensionality accounts for input data that lie on a lower dimensional space but also for a potentially lower intrinsic dimension of inputs at some arbitrary composition level $\ell \in \{0, \dots, q\}$.
\begin{assumption}
\label{ass:nn-composition} For a parameter set $\mathcal{P}$ as in \eqref{eq:parameterset}, $\ell \in \N$ and $\mathbf{D}=(D_0, \dots, D_{q+1})$, we assume that the true regression function $f^{(1)} \in \mathcal{G}(\ell, \mathcal{P},  \bm{D})$.
\end{assumption}
    
Functions within $\mathcal{G}(\ell, \mathcal{P},  \bm{D})$ also provide the boundedness and Lipschitz regularity needed to control the estimation error. Since $s_{ij}\ge1$, every component is Lipschitz on its bounded domain. The finite composition $f$ is therefore bounded and Lipschitz on the covariate support $\mathcal M=\operatorname{supp}(P_X)$. Consequently, there are constants $B_f,\Lambda_0<\infty$, independent of $n$, such that
\begin{equation}
\label{eq:nn-target-envelope}
\|f\|_{\infty,\mathcal M}\le B_f,
\qquad
\operatorname{Lip}_{\mathcal M}(f)\le\Lambda_0.
\end{equation}

\subsection{A stabilized neural network estimator}
\label{sec:nn-estimator}
We consider the following class of feedforward neural networks.

\begin{definition}[Class of fully connected neural networks]
    Let $\sigma : \R \to \R$, $\sigma(x)=\max\{x,0\}=(x)_+$ be the ReLU activation function, and for $v \in \R$ denote by
    $\sigma_v(t) = \sigma(t + v)$ the $v$-biased ReLU function.
    For vectors $\bx = (x_1, \dots, x_p)^\top \in \R^p$ and $\bv = (v_1, \dots, v_p)^\top \in \R^p$, we apply $\sigma_{\bv}$ componentwise, i.e.,
    \begin{align*}
        \sigma_{\bv}(\bx) = (\sigma(x_1+v_1), \dots, \sigma(x_D+v_D))^\top = ((x_1+v_1)_+, \dots, (x_D+v_D)_+)^\top.
    \end{align*}
    A function $f : \R^{N_0} \to \R^{N_{L + 1}}$ is called a
    \emph{fully connected neural network} with depth $L \in \N$
    and width vector $(N_0, N_1, \dots, N_{L + 1})$
    if it can be written as
    \begin{align}
        \label{eq:FNN}
        h(\bx) = \bv_L +  W_L  \sigma_{\bv_{L-1}} \cdots W_1 \sigma_{\bv_0} W_0 \bx ,
    \end{align}
    where for each $i = 0, \dots, L$,
    $W_i \in \R^{N_{i + 1} \times N_{i}}$ is the weight matrix and
    $\bv_i \in \R^{N_{i + 1}}$ is the bias vector. Let $B_i = \max\{\max_{j,k} |W_{i, j,k}|, \|\bv_i\|_{\infty}\}$ be the maximum parameter magnitude in layer $i$. 
    The class of such networks with depth $L$,
    maximum width $N \in \N$ and maximum parameter magnitude $B \in \R$ is defined as
    \begin{align*}
        \mathcal{F}_{p, 1}(N, L, B)
        = \Bigl\{ h\text{ of the form \eqref{eq:FNN}}
        : N_0 = p,  N_{L + 1} = 1, \max_{i} N_i \le N, \max_{i} B_i \le B\Bigr\}.
    \end{align*}
\end{definition}

Fix an output bound $B_{\mathrm{out}}\ge 1$ a parameter bound
$B_{\rm net}\ge1$, and a Lipschitz exponent $\lambda>0$. 
 We restrict
the underlying networks to have polynomially bounded Lipschitz
constants and define depending on the sample size $n$
\begin{equation}
\label{eq:nn-stabilized-sieve}
\mathcal F_{p,1}(N_n, L_n, B_{\text{net}}, \lambda, B_{\text{out}})
:=
\left\{h\in\mathcal F_{p,1}(N_n,L_n,B_{\rm net}):
\operatorname{Lip}_{[0,1]^p}(h)\le n^\lambda, \ \|h\|_{\infty, [0,1]^p} \leq B_{\text{out}}
\right\}.
\end{equation}

The network width, depth and parameter bound will be chosen depending on the sample size $n$, which in our monitoring procedure is $n=r_N(t)$, i.e., we have $N=N_n$, $L=L_n$ and $B=B_n$ with the concrete parameter choices stated below. Lipschitz constants are taken with respect to the
Euclidean norm. The explicit Lipschitz constraint is needed because
bounded individual weights do not by themselves guarantee polynomial Lipschitz control when the width and depth increase with $n$. Our final estimator is an empirical risk minimizer over the network class, i.e.,
\begin{equation}
\label{eq:nn-erm}
\widehat f_{1:n}
\in\argmin \big\{R_n(h):h\in\mathcal F_n^{(\lambda)} \big\}
\end{equation}
where we use the abbreviation $\mathcal F_n^{(\lambda)}:=\mathcal F_{p,1}(N_n, L_n, B_{\text{net}}, \lambda, B_{\text{out}})$ for our network class.

Together with the corresponding bounds of $f$ in \eqref{eq:nn-target-envelope}, triangle inequality yields
\begin{equation}
\label{eq:nn-envelope-conclusions}
\|\widehat f_{1:n}-f\|_{\infty,\mathcal M}
\le B_{\mathrm{out}}+K,
\qquad
\operatorname{Lip}_{\mathcal M}(\widehat f_{1:n}-f)
\le n^\lambda+\Lambda_0.
\end{equation}

Thus the boundedness and Lipschitz requirements of
Assumption~\ref{ass:convergence} hold deterministically.
It remains to show the almost-sure $L^2$ convergence
rate. This requires balancing the approximation properties of
the network class against its statistical complexity under
physical dependence. 

\subsection{Almost-sure convergence under physical dependence and compositional structure}
\label{sec:nn-rate}
The convergence rate of the network estimator depends on the complexity of the regression function. Under \autoref{ass:nn-composition} the rate depends on the least favorable combination of component smoothness and intrinsic dimension occurring in the composition of $f$. This is
\begin{equation}
\label{eq:nn-intrinsic-rate}
b_*:=\min_{0\le i\le q}\min_{1\le j\le D_{i+1}}
\frac{s_{ij}}{2s_{ij}+d_{ij}}.
\end{equation}

Accordingly, we choose a network class $F_n^{(\lambda)}$ with network depth $L_n$ and width $N_n$ that satisfies
\begin{equation}
\label{eq:nn-architecture}
L_n\asymp\log n,
\qquad
N_n^2L_n\asymp
\left\{\frac{n}{(\log n)^4}\right\}^{1-2b_*}.
\end{equation}
Here $N_n^2L_n$ gives the order of the number of parameters in the
dense network class. The multiplicative constants and the fixed
weight bound $B_{\rm net}$ are chosen sufficiently large to contain
the approximating networks.  An explicit integer-valued choice
of $L_n,N_n$ is given in Appendix~\ref{app:nn-low-dimensional}.

To apply the estimator in our sequential monitoring setting, the approximating networks must also satisfy the Lipschitz
constraint in \eqref{eq:nn-stabilized-sieve}.
Proposition~\ref{prop:nn-composite-approx} in
Appendix~\ref{app:nn-low-dimensional} establishes that, under
Assumption~\ref{ass:nn-composition} and with the architecture
specified above, there exist networks that approximate $f$
at the required rate and have Lipschitz constants bounded
by $C n^{\lambda_{\rm NL}}$, where
\begin{equation}
\label{eq:nn-kappa-lambda}
\kappa_i
:=\max_{1\le j\le D_{i+1}}
\left(1+2\frac{d_{ij}}{s_{ij}}\right),
\qquad
\lambda_{\rm NL}:=b_*\sum_{i=0}^q\kappa_i.
\end{equation}
Choosing $\lambda>\lambda_{\rm NL}$ therefore ensures that these
approximants satisfy the prescribed Lipschitz bound for all
sufficiently large $n$. 

\begin{theorem}
\label{thm:nn-physical-dependence}
Suppose that $H_0$ holds in model \eqref{regression-model},
the process admits the causal Bernoulli-shift representation
\eqref{eq:bernoulli-shift}, and
Assumptions~\ref{ass:physical-dependence} and
\ref{ass:nn-composition} hold. Fix $\lambda>\lambda_{\rm NL}$ and
$B_{\mathrm{out}}\ge\max\{B_f,K,1\}$. Choose the architecture according to \eqref{eq:nn-architecture},
with sufficiently large multiplicative constants, and choose
$B_{\rm net}$ sufficiently large but independent of $n$.
Then the constrained least-squares estimator \eqref{eq:nn-erm}
over $\mathcal F_n^{(\lambda)}$ satisfies
\begin{equation}
\label{eq:nn-as-rate}
\|\widehat f_{1:n}-f\|_{L^2(P_X)}
=O_{\mathrm{a.s.}}\!\left(n^{-b_*}(\log n)^{4b_*}\right).
\end{equation}
\end{theorem}

The complete proof of the result is given in Appendix \ref{app:nn-low-dimensional}. Roughly, we build on the approximation construction of \citet{nagler:langer:2026}, where we modify the storage of local Taylor
coefficient to ensure a polynomial Lipschitz control of the approximating network. 
The construction and its size bounds are
given in Appendix~\ref{app:nn-low-dimensional}. We further extend the result to dependent data, with the corresponding least-squares argument given in 
Appendix~\ref{sec:stoch-bound}.

Up to logarithmic factors, our almost-sure $L^2(P_X)$ convergence
rate matches the root mean squared rate obtained
under independent observations for the corresponding compositional
model \citep{nagler:langer:2026}. Thus, under the geometrically decaying $\Psi_2$-physical dependence of \autoref{ass:physical-dependence}, the power of $n$ in the convergence rate is preserved. The rate is governed by the least favorable combination of component smoothness and intrinsic dimension, allowing faster convergence when the component input sets have low intrinsic dimension even if the ambient dimension $p$ is large.

\begin{corollary}
\label{cor:nn-assumption-convergence}
Under the assumptions of Theorem~\ref{thm:nn-physical-dependence},
the estimator \eqref{eq:nn-erm} satisfies
Assumption~\ref{ass:convergence} with
\begin{equation}
\label{eq:nn-assumption-parameters}
a=4b_*,
\qquad b=b_*,
\qquad B=B_{\mathrm{out}}+B_f,
\end{equation}
and with the same Lipschitz exponent $\lambda$ as in
\eqref{eq:nn-stabilized-sieve}. Consequently,
Theorem~\ref{thm:df-monitor} applies to this estimator whenever
its remaining assumptions hold.
\end{corollary}

\begin{proof}
Combine the rate \eqref{eq:nn-as-rate} with the deterministic
bounds \eqref{eq:nn-envelope-conclusions}. Since $d_{ij}\ge1$
and $s_{ij}\ge1$, the exponent in
\eqref{eq:nn-intrinsic-rate} satisfies $b_*\in(0,1/2)$.
\end{proof}

\section{Discussion}

We study the problem of monitoring concept drift, which in a non-parametric regression problem corresponds to a change in the regression function. To the best of our knowledge, this is the first procedure for detecting such changes while controlling the probability of a false alarm over time. Alarm control matters in practice because a false alarm may trigger costly retraining or require a model to be taken offline for inspection. We also establish omnibus consistency against fixed changes and logarithmically short delay times. This means that, in practice, reaction times for concept drift are short.

Our delay times are rate optimal, up to a log-factor.
For the much simpler problem of a fixed mean change and independent noise, \citet{Yu:Madrid:Wang:Alessandro:2023} obtain a detection delay of (roughly) order $\log t^\star$. Our procedure comes very close to this rate, in a non-parametric regression setting and under serial dependence. Proposition~\ref{prop:df-consistency} implies detection delays of order $(\log t^\star)^2$. For independent observations, even the optimal rate can be recovered. Here, the main tool is then the Dvoretzky--Kiefer--Wolfowitz inequality, applied to the residual cdfs conditional on the training sample. This offers a way to calibrate a modified weight function (similar to \cite{bastian:kutta:2025}) and recover the logarithmic rate. Whether this rate can also be attained in the dependent case remains an open question.

A practical feature of our method is its compatibility with a wide range of regression estimators, from linear models and splines to neural networks. Existing regression monitoring with false-alarm control typically focuses on specific linear or parametric models (among many others, \cite{otto:breitung:2023,ghezzi:rossi:trapani:2025,horvath:trapani:2026}). For more flexible estimators, an asymptotic linear representation can be very difficult to obtain. We avoid the need for such a representation by sequential sample splitting. At each monitoring time, we compute the residuals in both windows using the same regression fit, trained on earlier observations.

Various research questions remain. For example, it may be interesting to study our procedure for other types of distributional scan statistics (e.g., based on kernel-embedded residuals rather than empirical cdfs). More broadly, our construction may be useful for monitoring streams with more complex output data, such as functional data or manifold data.
\section*{AI use declaration}
We have made use of LLMs in the course of this project. Use has included text editing, spell-checking, proof-reading, and proof editing. We have also used LLMs to generate parts of proofs, concerning our updating schedule. We did not use LLMs for methodological development. We reviewed all AI-assisted material and take responsibility for the final manuscript.

\section*{Acknowledgment} S.L.'s work was supported by the Deutsche Forschungsgemeinschaft (DFG) under project number
460867398 (DFG Research unit 5381 Mathematical Statistics in the Information Age). 
T.K. was partially support from the Aarhus University Research Foundation (AUFF) through grants~47331 and~47222. P.B. was partially supported by AUFF grant 47222.

\clearpage
\appendix

\begin{center}
    {\LARGE\bfseries Supplementary Material}
\end{center}
\bigskip

\section{Proofs for the distribution-function monitor}

\subsection{Notations}
\label{app:df-main}
The proof of our main result is, unfortunately, somewhat notation heavy. Reducing notations is possible, but leads to very long formulas, and so we have tried to strike a reasonable balance. We recommend reading through the notations one time before starting the proof, and then revisiting, when needed.\\ 
\textbf{Notations related to time and indexing} First, recall that for our scan statistic, the most important quantity is the time since the last update, from the updating schedule; it therefore deserves its own notation with
\[
    d_{a,N}:=R_{a,N}-N.
\]
Second, we redefine the object $\xi_i$ used in the main paper as
\[
    \xi_i(x):=\ind\{\varepsilon_{N+i}\le x\}-F_\varepsilon(x).
\]
This is a harmless index shift on $N$, alleviating notation later.\\
Third, if $k=R_{a,N}+u$, then $k-N=d_{a,N}+u$. For
\[
    2\le u\le R_{a+1,N}-R_{a,N},
    \qquad 1\le\ell\le u/2,
\]
define the two oracle intervals
\begin{equation}
\label{eq:df-scheduled-oracle-intervals}
 I^{(1)}_{a,u,\ell}
 :=\{d_{a,N}+u-\ell+1,\ldots,d_{a,N}+u\},
 \qquad
 I^{(0)}_{a,\ell}
 :=\{d_{a,N}+1,\ldots,d_{a,N}+\ell\}.
\end{equation}
The two intervals stand for the two scanning intervals useed in our statistic (as will be clarified below).
The superindices have no particular meaning and are just there to help us distinguish the intervals in the proofs. Notice that both intervals have cardinality $\ell$. \\
\textbf{Notations related to the oracle statistic and its limit.} Fourth, we come to the oracle statistics (which would be available if the true regression function were known), defined as
\begin{align}
\label{eq:df-oracle-window}
 \Gamma_{F,N}^{\rm or}(a,u,\ell)
 &:={w_{F,N}(R_{a,N}+u,\ell)}
 \left\|
 \sum_{i\in I^{(1)}_{a,u,\ell}}\xi_i
 -\sum_{i\in I^{(0)}_{a,\ell}}\xi_i
 \right\|_\infty,\\
\label{eq:df-oracle-statistic}
 T_{F,N}^{\rm or}
 &:=\sup_{a\ge0}
 \sup_{2\le u\le R_{a+1,N}-R_{a,N}}
 \max_{1\le\ell\le u/2}
 \Gamma_{F,N}^{\rm or}(a,u,\ell).
\end{align}
Here, we have already put to work our new notation of $\xi_i$ introduced above, and our two indexing intervals  $I^{(1)}_{a,u,\ell}
 ,
 I^{(0)}_{a,\ell}$. The time $k$ (which was used in our statistic in the main body of this paper) is replaced by $k \to u+R_{a,N}$. \\
As a side note, we make the convention in the following that if $R_{a+1,N}=\infty$, the condition $2\le u\le R_{a+1,N}-R_{a,N}$ is interpreted as $u\ge2$.\\
Fifth, the Gaussian approximants we will use are defined by means of the Kiefer coupling of Proposition~\ref{prop:df-kiefer-coupling}, i.e. we define the integer-grid Gaussian contrast
\begin{align}
\label{eq:df-kiefer-window}
 \Gamma_{F,N}^{K}(a,u,\ell)
 &:={w_{F,N}(R_{a,N}+u,\ell)}
 \left\|
 \mathbb K_F(\cdot,d_{a,N}+u)
 -\mathbb K_F(\cdot,d_{a,N}+u-\ell)\right.\notag\\
 &\hspace{41mm}\left.
 -\mathbb K_F(\cdot,d_{a,N}+\ell)
 +\mathbb K_F(\cdot,d_{a,N})
 \right\|_\infty,\\
\label{eq:df-kiefer-statistic}
 T_{F,N}^{K}
 &:=\sup_{a\ge0}
 \sup_{2\le u\le R_{a+1,N}-R_{a,N}}
 \max_{1\le\ell\le u/2}
 \Gamma_{F,N}^{K}(a,u,\ell).
\end{align}
\textbf{Notations related to shells and Gaussian approximations.} Sixth, we come to the key tool we will use repeatedly is the decomposition of the post-training times $j=k-N$. Decomposition will be into the "shells"
\begin{equation}
\label{eq:df-time-shells}
 J_0(N):=\{2\le j\le2N\},
 \qquad
 J_r(N):=\{2^rN<j\le2^{r+1}N\},\quad r\ge1.
\end{equation}
The use of such shells already suggests (correctly) the use of a subsequent Borel-Cantelli argument, that will be used to control remote horizons.
Further put
\begin{equation}
\label{eq:df-shell-horizon-cutoff}
    H_r:=2^{r+1}N,
    \qquad
    M_r:=\lceil H_r^\gamma\rceil,
\end{equation}
where  \begin{align} \label{eq:df-gamma-choice}
    \gamma \in (  1-2\eta_F, 1)
\end{align}
and $\eta_F$ is the exponent from Proposition \ref{prop:df-kiefer-coupling}, where we state
\begin{equation}
\label{eq:df-kiefer-rate-main}
 R_F(H):=
 \max_{1\le v\le H}
 \left\|\sum_{i=1}^{v}\xi_i-\mathbb K_F(\cdot,v)\right\|_\infty
 =O_{\rm a.s.}(H^{1/2-\eta_F}).
\end{equation}
For a window $(a,u,\ell)$ write $j=d_{a,N}+u$. It is called "short in shell $r$" if $j\in J_r(N)$ and $\ell<M_r$, and "large in shell $r$" if $j\in J_r(N)$ and $\ell\ge M_r$. This distinction is meaningful for our proofs, but also has a heuristic content. Large scales (long sums where a CLT kicks in) essentially behave like Gaussians, whereas short sums do not, and have to be controlled (a.s. bounded) by a Borel-Cantelli argument over the corresponding shells.\\
\textbf{Notations related to the nonparametric estimator.} Seventh, in the proofs we will also need to replace residuals by oracle errors. On the interval $R_{a,N}<i\le R_{a+1,N}$, every residual in \eqref{eq:df-window-statistic} is computed with $\widehat f_{1:R_{a,N}}$. For $r\ge1$ write
\[
    \Delta_r:=\widehat f_{1:r}-f.
\]
For any finite update endpoint $r=R_{a,N}$ and $v\ge1$, define
\begin{equation}
\label{eq:df-D-main}
 D_{a,v}(x)
 :=\ind\{\varepsilon_{r+v}-\Delta_r(X_{r+v})\le x\}
 -\ind\{\varepsilon_{r+v}\le x\}.
\end{equation}
$ D_{a,v}$ captures the difference between oracle and empirical residual process. 
Now, for $2\le u\le R_{a+1,N}-R_{a,N}$ and $1\le\ell\le u/2$, put
\begin{equation}
\label{eq:df-remainder-window}
 \mathcal R_{F,N}(a,u,\ell)
 :=w_{F,N}(R_{a,N}+u,\ell)
 \left\|
 \sum_{v=u-\ell+1}^{u}D_{a,v}
 -\sum_{v=1}^{\ell}D_{a,v}
 \right\|_\infty.
\end{equation}
The triangle inequality gives, window by window,
\begin{equation}
\label{eq:df-basic-remainder}
 \left|
 \widehat\Gamma_{F,N}(a,R_{a,N}+u,\ell)
 -\Gamma_{F,N}^{\rm or}(a,u,\ell)
 \right|
 \le\mathcal R_{F,N}(a,u,\ell).
\end{equation}
So, showing "smallness" (in some appropriate sense) of $\mathcal R_{F,N}(a,u,\ell)$ is a main step in our proofs. The details are given in the separate Proposition \ref{prop:df-estimated-remainder}.

\begin{proof}[Proof of Theorem~\ref{thm:df-monitor}]
Define the feasible short- and large-window suprema by
\begin{align*}
 \widehat S_{F,N}
 &:={\sup}_{r\ge0}{\sup}_{a\ge0}
 {\sup}_{\substack{2\le u\le R_{a+1,N}-R_{a,N}\\d_{a,N}+u\in J_r(N)}}
 {\max}_{\substack{1\le\ell<M_r\\\ell\le u/2}}
 \widehat\Gamma_{F,N}(a,R_{a,N}+u,\ell),\\
 \widehat L_{F,N}
 &:={\sup}_{r\ge0}{\sup}_{a\ge0}
 {\sup}_{\substack{2\le u\le R_{a+1,N}-R_{a,N}\\d_{a,N}+u\in J_r(N)}}
 {\max}_{M_r\le\ell\le u/2}
 \widehat\Gamma_{F,N}(a,R_{a,N}+u,\ell).
\end{align*}
Then $\widehat T_{F,N}=\max\{\widehat S_{F,N},\widehat L_{F,N}\}$.
Let $L_{F,N}^{\rm or}$ and $L_{F,N}^{K}$ be the analogous  suprema of
$\Gamma_{F,N}^{\rm or}(a,u,\ell)$ and
$\Gamma_{F,N}^{K}(a,u,\ell)$, respectively, over the tuples satisfying
\[
 d_{a,N}+u\in J_r(N),
 \qquad M_r\le\ell\le u/2
\]
for some $r\ge0$, i.e. the oracle and Gaussian versions of $\widehat L_{F,N}$. Let us first consider the short windows. 
By the bound \eqref{eq:df-basic-remainder} and the decay in eq. \eqref{eq:df-estimated-short} (Proposition \ref{prop:df-estimated-remainder}) it suffices to consider the oracle versions of the short windows. Combination with Lemma~\ref{lem:df-short-windows} then gives 
\begin{equation}
\label{eq:df-feasible-short-bound}
 \PR\{\widehat S_{F,N}>\tau_{\rm sh}+\tau_{\rm est,sh}\}
 \longrightarrow0.
\end{equation}
We can now make a similar argument for the long shells, with \eqref{eq:df-basic-remainder} and \eqref{eq:df-estimated-large} (also part of Proposition \ref{prop:df-estimated-remainder}) giving
\begin{equation}
\label{eq:df-feasible-large-oracle}
    |\widehat L_{F,N}-L_{F,N}^{\rm or}|=o_{\PR}(1).
\end{equation}
\eqref{eq:df-feasible-large-oracle} thus reduces the large windows to the oracle version. Lemma~\ref{lem:df-large-windows} further reduces to the Gaussian large windows and gives
\begin{equation}
\label{eq:df-oracle-large-kiefer-coupling}
    |L_{F,N}^{\rm or}-L_{F,N}^{K}|=o_{\PR}(1).
\end{equation}
By Lemma~\ref{lem:df-short-windows}, additionally maximizing over the short Gaussian windows changes nothing. More precisely, since
\[
    T_{F,N}^{K}=\max\{L_{F,N}^{K},S_{F,N}^{K}\},
\]
we have
\begin{equation}
\label{eq:df-gaussian-large-full}
    |L_{F,N}^{K}-T_{F,N}^{K}|=o_{\PR}(1).
\end{equation}
$L_{F,N}^{K}$ is, of course, Gaussian, but still a scan over a discrete grid. We now switch the the continuous limit $T_{F,N}^{G}$ (defined in \eqref{eq:df-gaussian-benchmark}), which is according to 
Lemma~\ref{lem:df-gaussian-grid} almost surely finite.
The same lemma then shows that we may switch to the full continuous time indexing, i.e.
\[
    |\widehat L_{F,N}-T_{F,N}^{G}|=o_{\PR}(1).
\]
If $\Gamma_F\equiv0$, then $T_{F,N}^G=0$ almost surely and the preceding
coupling gives the required comparison uniformly over $q\ge b$ for every
fixed $b>0$. Otherwise, choose $x_0$ with $\Gamma_F(x_0,x_0)>0$.
Let $D:=\{(r,s,h):r\ge0,\ h>0,\ r+2h\le s\}$ and set
\begin{align}
    G_F(x;r,s,h)&:=
 \frac{\mathbb K_F(x,s)-\mathbb K_F(x,s-h)
       -\mathbb K_F(x,r+h)+\mathbb K_F(x,r)}
      {\sqrt h\,\{\log(C+1/h)+\log(C+s)\}},\\
 U&:=\sup_{(r,s,h)\in D}\|G_F(\cdot;r,s,h)\|_\infty .
\end{align}
With the threshold indexed by its percentile $u=F_\varepsilon(x)$,
$G_F$ has almost surely continuous paths in $(u,r,s,h)$
\citep[Theorem~2.1]{dedecker:merlevede:rio:2013}. Applying
\eqref{eq:df-gaussian-horizon} to both increments shows that $G_F$
vanishes uniformly as $h\downarrow0$ or $s\to\infty$. Thus $G_F$ is a
centered Gaussian element of $C_0([0,1]\times D)$, so
$\PR(U<\varepsilon)>0$ for every $\varepsilon>0$
\citep[Sec.~3.6]{Bogachev:1998}.

By \eqref{eq:df-update-spacing}, $(a,s,h)=(0,c_R/2,c_R/4)$ belongs to
$\mathcal D_{F,N}$ for every $N$. Hence \eqref{eq:df-gaussian-benchmark}
gives $|Z|\le T_{F,N}^G\le U$, where $Z:=G_F(x_0;0,c_R/2,c_R/4)$ has
numerator variance $(c_R/2)\Gamma_F(x_0,x_0)>0$ by
\eqref{eq:df-kiefer-covariance}. These bounds give every subsequential
weak limit lower endpoint zero and no atom there. Its cdf inherits
log-concavity from the Gaussian seminorm cdfs
\citep[Sec.~4.2]{Bogachev:1998} and is therefore continuous everywhere.
Tightness and the the continuity everywhere then yield
\begin{equation}
\label{eq:df-feasible-large-tail}
 \sup_{q\in\R}
 \left|\PR(\widehat L_{F,N}>q)-\PR(T_{F,N}^{G}>q)\right|
 \longrightarrow0.
\end{equation}
Notice the interesting part here: In eq. \eqref{eq:df-feasible-large-tail} we see ordinary weak convergence, which is stronger than our final result will be (where we only get convergence for all $q$ sufficiently large). If we get the full weak convergence for large windows, the reason that we only end up with a weaker form of convergence must lie in the small scales. That is indeed so, because we do not show that $\widehat S_{F,N}$ behaves like a Gaussian, but only satisfies the weaker result eq. \eqref{eq:df-feasible-large-tail} shown above. Whether complete weak convergence could be shown is an open question (even though we suspect that the answer is affirmative in the case of independent data).
Now, choose
$\tau_F>\tau_{\rm sh}+\tau_{\rm est,sh}$, then for any
 $q>\tau_F$, \eqref{eq:df-feasible-short-bound} implies
\[
 0\le
 \PR(\widehat T_{F,N}>q)-\PR(\widehat L_{F,N}>q)
 \le
 \PR(\widehat S_{F,N}>\tau_{\rm sh}+\tau_{\rm est,sh})
 \longrightarrow0.
\]
Together with \eqref{eq:df-feasible-large-tail}, this proves \eqref{eq:df-tail-approximation}.\\
For \eqref{eq:df-uniform-unbounded-support}, take $a=0$, $s=c_R/2$, and $h=c_R/4$. By \eqref{eq:df-update-spacing}, this point belongs to $\mathcal D_{F,N}$ for every admissible schedule. At $x_0$, the numerator in \eqref{eq:df-gaussian-benchmark} is the difference of the Kiefer increments on $[c_R/4,c_R/2]$ and $[0,c_R/4]$. These increments are independent in the time coordinate and the resulting centered Gaussian variable has variance
\[
    \frac{c_R}{2}\Gamma_F(x_0,x_0)>0.
\]
The denominator at $(s,h)=(c_R/2,c_R/4)$ is a fixed positive number. Hence $T_{F,N}^{G}$ dominates the absolute value of the same nondegenerate Gaussian variable for every $N$ and every admissible schedule. This proves \eqref{eq:df-uniform-unbounded-support}.
\end{proof}

\begin{proof}[Proof of Corollary~\ref{cor:df-calibration}]
For every $N$, the random variable $T_{F,N}^{G}$ is a nonconstant convex functional of the Gaussian process $\mathbb K_F$. Hence its distribution is continuous (see \cite{Bogachev:1998}). Therefore, for the generalized quantile in \eqref{eq:df-gaussian-quantile},
\[
    \PR(T_{F,N}^{G}>q_{\gamma,N})=\gamma.
\]
For $\gamma$ small and because of \eqref{eq:df-uniform-unbounded-support}, $q_{\gamma,N}>\tau_F$ for all sufficiently large $N$. Thus \eqref{eq:df-tail-approximation} gives
\begin{align*}
\left|
\PR(\widehat T_{F,N}>q_{\gamma,N})-\gamma
\right|
&=
\left|
\PR(\widehat T_{F,N}>q_{\gamma,N})
-
\PR(T_{F,N}^{G}>q_{\gamma,N})
\right|\\
&\le
\sup_{q>\tau_F}
\left|
\PR(\widehat T_{F,N}>q)
-
\PR(T_{F,N}^{G}>q)
\right|
\longrightarrow0.
\end{align*}
This proves \eqref{eq:df-calibration}.
\end{proof}

\begin{proof}[Proof of Proposition~\ref{prop:df-consistency}]
Write $r=R_{a_N,N}$ and $t^\star=t_N^\star$. At time $t^\star+m$, any
$m\le\ell_N$ gives two windows of length $m$, one on either side of the change.
For either window $I$, independence of $X_{a_N,v}^\circ$ from the pre-change
fit, together with \eqref{eq:df-estimated-good-event-r} and
\eqref{eq:df-estimated-replacement-forgetting}, gives
\[
 \E\!\left[\frac{\ind\{\mathcal G_r\}}{m}
       \sum_{i\in I}|\Delta_r(X_i)|\right]
 \le r^{-\beta}+\frac1m\sum_{v\ge1}\min\{2B_1,Cr^{\lambda_1}\rho^v\}
 =O\!\left(r^{-\beta}+\frac{\log r}{m}\right).
\]
Since $\PR(\mathcal G_r)\to1$, for $m/\log t^\star\to\infty$ and each $\eta>0$,
\[
 \frac1m\sum_{i\in I}\ind\{|\Delta_r(X_i)|>\eta\}
 \le \frac1{m\eta}\sum_{i\in I}|\Delta_r(X_i)|=o_{\PR}(1).
\]
By stationarity and ergodicity, the two empirical cdfs computed with
$f^{(1)}$ converge in probability at each $x$ to $F_\varepsilon(x)$ and
$F_\varepsilon^{(2)}(x)$, respectively. Both limits are continuous by
Assumption~\ref{ass:df-regularity}, so bracketing at $x\pm\eta$ and letting
$\eta\downarrow0$ gives the same limits for the fitted residuals.

By \eqref{e:normdiff}, choose $x$ with $d:=|F_\varepsilon^{(2)}(x)-F_\varepsilon(x)|>0$.
Since $t^\star+m\le2t^\star$,
\[
 \widehat\Gamma_{F,N}(t^\star+m)
 \ge m w_{F,N}(t^\star+m,m)\{d+o_{\PR}(1)\}
 \ge \frac{\sqrt m\,\{d+o_{\PR}(1)\}}{2\log(C+2t^\star)}.
\]
Taking $m=\ell_N$ proves \eqref{eq:df-power-divergence} by
\eqref{eq:df-change-separation}. Since \eqref{eq:df-schedule-gaussian-global-bound}
gives $\sup_N q_{\gamma,N}<\infty$, \eqref{eq:df-power-consistency} follows.
In fact, for $m=\lceil A(\log t^\star)^2\rceil$ with
$d\sqrt A>2\sup_N q_{\gamma,N}$, \eqref{eq:df-change-separation} gives
$m\le\ell_N$ eventually and the same bound yields
$\PR\{\widehat\Gamma_{F,N}(t^\star+m)>q_{\gamma,N}\}\to1$.
\end{proof}

The remainder of this section collects the high level results we used in the above proof. Section \ref{app:df-aux} contains most of the auxiliary technical details used in these proofs.

\begin{lemma}
\label{lem:df-large-windows}
From the coupling in \eqref{eq:df-kiefer-rate-main}, we get
\begin{align}
\label{eq:df-large-window-comparison}
&\sup_{r\ge0}
 \sup_{a\ge0}
 \sup_{\substack{2\le u\le R_{a+1,N}-R_{a,N}\\ d_{a,N}+u\in J_r(N)}}
 \max_{M_r\le\ell\le u/2}
 w_{F,N}(R_{a,N}+u,\ell)\notag\\
&\quad\times
 \bigg\|
 \sum_{i\in I^{(1)}_{a,u,\ell}}\xi_i
 -\sum_{i\in I^{(0)}_{a,\ell}}\xi_i
 -\mathbb K_F(\cdot,d_{a,N}+u)
 +\mathbb K_F(\cdot,d_{a,N}+u-\ell).\notag\\
&\hspace{45mm}.
 +\mathbb K_F(\cdot,d_{a,N}+\ell)
 -\mathbb K_F(\cdot,d_{a,N})
 \bigg\|_\infty
 =o(1)
\end{align}
almost surely.
\end{lemma}

\begin{proof}
Fix an index tuple in \eqref{eq:df-large-window-comparison} and put
$j=d_{a,N}+u\in J_r(N)$. The four endpoints
\[
 d_{a,N},\quad d_{a,N}+\ell,\quad j-\ell,\quad j
\]
belong to $[0,H_r]$. Applying the definition of $R_F(H_r)$ to these four endpoints and using the triangle inequality gives
\begin{align*}
&\left\|
 \sum_{i\in I^{(1)}_{a,u,\ell}}\xi_i
 -\sum_{i\in I^{(0)}_{a,\ell}}\xi_i
 -\mathbb K_F(\cdot,j)+\mathbb K_F(\cdot,j-\ell)
 +\mathbb K_F(\cdot,d_{a,N}+\ell)-\mathbb K_F(\cdot,d_{a,N})
 \right\|_\infty
 \le4R_F(H_r).
\end{align*}
Since \eqref{eq:df-weight} implies
\[
 w_{F,N}(R_{a,N}+u,\ell)
 \le(2\log C)^{-1}\ell^{-1/2}
\]
and $\ell\ge M_r\ge H_r^\gamma$,
\[
 4R_F(H_r)w_{F,N}(R_{a,N}+u,\ell)
 \le C H_r^{(1-\gamma)/2-\eta_F}.
\]
The exponent is negative by \eqref{eq:df-gamma-choice}. Taking the suprema in \eqref{eq:df-large-window-comparison} therefore gives
$O_{\rm a.s.}(N^{(1-\gamma)/2-\eta_F})=o(1)$.
\end{proof}

\begin{lemma}
\label{lem:df-short-windows}
Define
\begin{align*}
 S_{F,N}^{\rm or}
 &:={\sup}_{r\ge0}{\sup}_{a\ge0}
 {\sup}_{\substack{2\le u\le R_{a+1,N}-R_{a,N}\\d_{a,N}+u\in J_r(N)}}
 {\max}_{\substack{1\le\ell<M_r\\\ell\le u/2}}
 \Gamma_{F,N}^{\rm or}(a,u,\ell),\\
 S_{F,N}^{K}
 &:={\sup}_{r\ge0}{\sup}_{a\ge0}
 {\sup}_{\substack{2\le u\le R_{a+1,N}-R_{a,N}\\d_{a,N}+u\in J_r(N)}}
 {\max}_{\substack{1\le\ell<M_r\\\ell\le u/2}}
 \Gamma_{F,N}^{K}(a,u,\ell).
\end{align*}
There is a finite constant $\tau_{\rm sh}$, independent of the update schedule, such that
\begin{equation}
\label{eq:df-short-oracle}
    \PR(S_{F,N}^{\rm or}>\tau_{\rm sh})\longrightarrow0,
\end{equation}
and
\begin{equation}
\label{eq:df-short-gaussian}
    S_{F,N}^{K}=o_{\PR}(1).
\end{equation}
\end{lemma}

\begin{proof}
Our proof strategy for \eqref{eq:df-short-oracle} is as follows: Recall the definition of the oracle statistic in \eqref{eq:df-oracle-statistic}. Using a triangle inequality for the norm, leaves us with suprema over two weighted sums. We then exploit separate bounds for the weights (deterministic) and for the sums (asymptotically hold with probability going to $1$). Combined these show \eqref{eq:df-short-oracle}. We now establish said bounds, beginning with the sum of random variables.\\
Fix a shell $J_r$ and partition $\{\ell: 1\le\ell<M_r\}$ into dyadic classes $m/2<\ell\le m$ (i.e. $m \in \{2,...,\lceil \log_2(M_r)\rceil\}$). Choose $\gamma_1\in(\gamma,1)$. We have, for any dyadic class that contains a short window, and for sufficiently large $N$, that
\[
    m<2M_r\le H_r^{\gamma_1}.
\]
Proposition~\ref{prop:df-colored-scan} gives, simultaneously for every consecutive interval $I\subset\{1,\ldots,H_r\}$ with $m/2<|I|\le m$,
\begin{equation}
\label{eq:df-short-oracle-block-bound}
 \left\|\sum_{i\in I}\xi_i\right\|_\infty
 \le C\sqrt m\,\log(eH_r/m)
\end{equation}
except on an event of probability at most $C(m/H_r)^4$. Lemma~\ref{lem:df-geometric-shell-bookkeeping}(a) shows that the sum of these failure probabilities over $r$ and the dyadic classes containing short windows is $o(1)$. This gives us the bound for the sums of random variables.\\
Next, we want to bound the weight function.
 So, fix $a,u,\ell$ entering $S_{F,N}^{\rm or}$ and let $m/2<\ell\le m$. Since $j:=d_{a,N}+u\in J_r(N)$ (definition of the index sets), both intervals in \eqref{eq:df-scheduled-oracle-intervals} are contained in $\{1,\ldots,H_r\}$. By construction both have length $\ell$. Lemma~\ref{lem:df-log-comparison} gives
\[
 w_{F,N}(R_{a,N}+u,\ell)
 =w_{F,N}(N+j,\ell)
 \le\frac{C}{\sqrt\ell\,\log(eH_r/m)}.
\]
Consequently \eqref{eq:df-short-oracle-block-bound}, applied to $I^{(1)}_{a,u,\ell}$ and $I^{(0)}_{a,\ell}$, yields (with probability going to $1$)
\[
 \Gamma_{F,N}^{\rm or}(a,u,\ell)
 \le
 \frac{2C\sqrt m\,\log(eH_r/m)}{\sqrt\ell\,\log(eH_r/m)}
 \le C.
\]
Choosing $\tau_{\rm sh}$ larger than this constant proves \eqref{eq:df-short-oracle}.\\
For the Gaussian statistic, the reasoning is similar but simpler.  Proposition~\ref{prop:df-gaussian-scan} gives, with a summable failure probability,
\[
 \max_{\substack{I\subset\{1,\ldots,H_r\}\text{ consecutive}\\m/2<|I|\le m}}
 \|\mathbb K_F(I)\|_\infty
 \le C\sqrt{m \log(eH_r/m)}.
\]
Applying this bound to the two intervals in \eqref{eq:df-scheduled-oracle-intervals} gives (with the triangle inequality)
\[
 \Gamma_{F,N}^{K}(a,u,\ell)
 \le C\{\log(eH_r/m)\}^{-1/2}.
\]
Since $m\le H_r^{\gamma_1}$,
\[
 \log(eH_r/m)\ge(1-\gamma_1)\log H_r+1
 \ge c\log N
\]
uniformly in $r$. This proves \eqref{eq:df-short-gaussian}.
\end{proof}
For the next result, recall the definition of $T_{F,N}^G$ (in eq. \eqref{eq:df-gaussian-benchmark}) and of $T_{F,N}^G$ (in eq. \eqref{eq:df-kiefer-window}). 

\begin{lemma}
\label{lem:df-gaussian-grid}
Uniformly over deterministic schedules satisfying
\eqref{eq:df-update-spacing}, there exists a random variable
$\widetilde T_{F,N}^{G}$, defined on the same probability space as
$T_{F,N}^{K}$, such that
\[
\widetilde T_{F,N}^{G}\stackrel{d}=T_{F,N}^{G}
\]
and
\begin{equation}
\label{eq:df-gaussian-grid-limit}
    \left|T_{F,N}^{K}-\widetilde T_{F,N}^{G}\right|
    =o_{\PR}(1).
\end{equation}
Moreover, $T_{F,N}^{G}<\infty$ almost surely for every $N$.
\end{lemma}
\begin{proof}
Define the rescaled Kiefer process
$\mathbb K_{F,N}(\cdot,s)
:=
N^{-1/2}\mathbb K_F(\cdot,Ns).$
By \eqref{eq:df-kiefer-covariance},
$\mathbb K_{F,N}\stackrel{d}=\mathbb K_F.$
Let $\widetilde T_{F,N}^{G}$ denote the statistic in
\eqref{eq:df-gaussian-benchmark} with $\mathbb K_F$ replaced by
$\mathbb K_{F,N}$. Then
$\widetilde T_{F,N}^{G}\stackrel{d}=T_{F,N}^{G}.$
Moreover, by a direct substitution, $T_{F,N}^{K}$ is exactly the
restriction of $\widetilde T_{F,N}^{G}$ to the grid
\begin{equation}
\label{eq:df-schedule-grid}
 \mathcal G_{F,N}
 :=\left\{
 \left(a,\rho_{a,N}+\frac uN,\frac\ell N\right):
 2\le u\le R_{a+1,N}-R_{a,N},\quad
 1\le\ell\le u/2
 \right\}.
\end{equation}
Equivalently, the pair
$(T_{F,N}^{K},\widetilde T_{F,N}^{G})$ has the same law as the pair
consisting of the grid supremum and the continuous supremum in
\eqref{eq:df-gaussian-benchmark}, both constructed from the same process
$\mathbb K_F$. We work with this latter pair below.\\
Now consider more closely the supremum in
\eqref{eq:df-gaussian-benchmark}. Its numerator is the difference of two
increments, which we may bound separately by the triangle inequality.
For this purpose, equation~\eqref{eq:df-gaussian-increment-tail},
together with stationarity of the increments, verifies the
one-increment condition \eqref{eq:df-shell-gaussian-tail} of
Lemma~\ref{lem:df-geometric-shell-bookkeeping}(b). Consequently,
that lemma entails
\begin{equation}
\label{eq:df-gaussian-horizon}
 M:=
 \sup_{s>0}\sup_{0<h\le s}
 \frac{\|\mathbb K_F(\cdot,s)-\mathbb K_F(\cdot,s-h)\|_\infty}
 {\sqrt{h\{\log(C+1/h)+\log(C+s)\}}}
 <\infty
 \qquad\text{almost surely}.
\end{equation}

If $(a,s,h)\in\mathcal D_{F,N}$, then
$\rho_{a,N}+h\le s$. Hence the two increments in
\eqref{eq:df-gaussian-benchmark} satisfy
\begin{align*}
 \|\mathbb K_F(\cdot,s)-\mathbb K_F(\cdot,s-h)\|_\infty
 &\le
 M\sqrt{h\{\log(C+1/h)+\log(C+s)\}},\\
 \|\mathbb K_F(\cdot,\rho_{a,N}+h)
       -\mathbb K_F(\cdot,\rho_{a,N})\|_\infty
 &\le
 M\sqrt{h\{\log(C+1/h)
       +\log(C+\rho_{a,N}+h)\}}\\
 &\le
 M\sqrt{h\{\log(C+1/h)+\log(C+s)\}}.
\end{align*}
Thus every ratio in \eqref{eq:df-gaussian-benchmark} is bounded by
\begin{equation}
\label{eq:df-schedule-gaussian-global-bound}
    \frac{2M}
    {\sqrt{\log(C+1/h)+\log(C+s)}}.
\end{equation}
Since $C>1$ and $M<\infty$ almost surely, this proves that
$T_{F,N}^{G}<\infty$ almost surely.
Moreover, fix $\varepsilon>0$. Since $M<\infty$ almost surely, there
exists a deterministic constant $K_\varepsilon<\infty$ such that
\[
\PR(M\le K_\varepsilon)\ge1-\varepsilon.
\]
Choose $c_0>0$ sufficiently small and $C_0<\infty$ sufficiently large
that
\[
\frac{2K_\varepsilon}
{\sqrt{\log(C+1/c_0)}}\le\varepsilon
\qquad\text{and}\qquad
\frac{2K_\varepsilon}
{\sqrt{\log(C+C_0)}}\le\varepsilon.
\]
On the event $\{M\le K_\varepsilon\}$,
\eqref{eq:df-schedule-gaussian-global-bound} is at most $\varepsilon$
whenever $h<c_0$ or $s>C_0$. Consequently,
\[
\PR\left\{
\sup_{\substack{(a,s,h)\in\mathcal D_{F,N}\\
                 h<c_0\ {\rm or}\ s>C_0}}
\frac{
 \left\|
 \mathbb K_F(\cdot,s)-\mathbb K_F(\cdot,s-h)
 -\mathbb K_F(\cdot,\rho_{a,N}+h)
 +\mathbb K_F(\cdot,\rho_{a,N})
 \right\|_\infty
}
{\sqrt h\{\log(C+1/h)+\log(C+s)\}}
>\varepsilon
\right\}
\le\varepsilon.
\]
Thus the indices with very small $h$ or very large $s$ make a uniformly
negligible contribution in probability.
It remains to consider the indices satisfying $h\ge c_0$ and
$s\le C_0$. On
\[
 \Theta(c_0,C_0)
 :=\{(r,s,h):0\le r<s\le C_0,\ c_0\le h\le(s-r)/2\},
\]
the map
\[
 (r,s,h)\mapsto
 \frac{
 \mathbb K_F(\cdot,s)-\mathbb K_F(\cdot,s-h)
 -\mathbb K_F(\cdot,r+h)+\mathbb K_F(\cdot,r)
 }
 {\sqrt h\{\log(C+1/h)+\log(C+s)\}}
\]
has almost surely uniformly continuous sample paths in the time
coordinates, with values in $\ell^\infty(\R)$.

For a point $(a,s,h)\in\mathcal D_{F,N}$ with $h\ge c_0$ and
$s\le C_0$, keep the anchor $r=\rho_{a,N}$ fixed and choose integers
$u_N,\ell_N$ satisfying
\[
 \left|\rho_{a,N}+\frac{u_N}{N}-s\right|\le\frac1N,
 \qquad
 \left|\frac{\ell_N}{N}-h\right|\le\frac1N,
 \qquad
 1\le\ell_N\le u_N/2.
\]
Thus the corresponding grid point differs from $(a,s,h)$ by at most
$1/N$ in each of the two varying time coordinates. Uniform continuity
on $\Theta(c_0,C_0)$ therefore implies that the supremum over the grid
points in \eqref{eq:df-schedule-grid} with $h\ge c_0$ and $s\le C_0$
differs by $o(1)$ almost surely from the supremum in
\eqref{eq:df-gaussian-benchmark} over
$(a,s,h)\in\mathcal D_{F,N}$ with $h\ge c_0$ and $s\le C_0$.
Together with the preceding bound for $h<c_0$ or $s>C_0$, this gives,
uniformly over the schedules satisfying \eqref{eq:df-update-spacing},
\[
\left|T_{F,N}^{K}-\widetilde T_{F,N}^{G}\right|
=o_{\PR}(1).
\]
Since $\widetilde T_{F,N}^{G}\stackrel{d}=T_{F,N}^{G}$, this proves the
claimed coupled Gaussian approximation.
\end{proof}

\section{Auxiliary results for distribution-function monitoring}
\label{app:df-aux}

This section collects the concentration and approximation results used in Appendix~\ref{app:df-main}. Proposition~\ref{prop:df-estimated-remainder} and Proposition ~\ref{prop:df-kiefer-coupling} are the two main results and are quoted directly in the proof of Theorem \ref{thm:df-monitor} - everything else is scaffolding for these results or serves only to de-clutter other proofs.
\begin{enumerate}
    \item Lemma~\ref{lem:df-log-comparison} collects some elementary bounds on the logarithmic weights to reduce clutter in other proofs. 
    \item Lemma~\ref{lem:df-schedule-count} gives an elementary bound on the number of updates that can happen in each shell. This is important for some of the union bound argument we use.
    \item Lemma~\ref{lem:df-geometric-shell-bookkeeping} summarizes union bounds over the shells and their dyadic decompositions, decluttering other proofs. Its second part gives a global Gaussian modulus for Brownian-motion like Gaussian processes which is used to control the Gaussian versions of the statistics.
    \item Lemma~\ref{lem:df-indicator-smoothing} converts an $L^q$ bound for two scalar variables into $L^1$ and $L^2$ bounds for the difference of their half-line indicators. This is used to convert the physical dependence assumptions on the data into physical dependence for the ecdfs of the residuals.
    \item  Proposition~\ref{prop:df-colored-scan} controls the oracle empirical process on short dyadic window classes.
    \item Proposition~\ref{prop:df-kiefer-coupling} couples the oracle residual-indicator partial sums to the Kiefer process. Appendix~\ref{app:df-main} uses this coupling on the large-window region $\ell\ge M_r$.
    \item Proposition~\ref{prop:df-gaussian-scan} controls Kiefer increments on short dyadic window classes.  
    \item Lemma~\ref{lem:df-localized-scan} gives conditional Hoeffding- and Bernstein-type interval-scan bounds for centered sums of finitely many half-line indicators with a small conditional $L^2$ radius. Corollary~\ref{cor:df-localized-weighted} does the bookkeeping to turn the bounds on single sums into uniform bounds over short and long scales.
    \item Proposition~\ref{prop:df-estimated-remainder} applies Corollary~\ref{cor:df-localized-weighted} to the perturbation caused by replacing the model errors with estimated residuals. 
\end{enumerate}

\begin{lemma}
\label{lem:df-log-comparison}
There is a constant $C_C<\infty$, depending only on $C$, such that for all $N,j,\ell\ge1$,
\begin{align}
\label{eq:df-log-comparison-1}
 w_{F,N}(N+j,\ell)
 &\le \frac{C_C}{\sqrt\ell\left\{1+
      \log\!\left(1+\frac j\ell\right)
      +\log\!\left(1+\frac jN\right)\right\}},\\
\label{eq:df-log-comparison-2}
 w_{F,N}(N+j,\ell)
 &\le \frac{C_C}{\sqrt\ell\left\{1+
      \log\!\left(1+\frac N\ell\right)\right\}},\\
\label{eq:df-log-comparison-3}
 w_{F,N}(N+j,\ell)
 &\le \frac{C_C}{\sqrt\ell\left\{1+
      \log\!\left(1+\frac N\ell\right)
      +\log\!\left(1+\frac jN\right)\right\}}.
\end{align}
\end{lemma}

\begin{proof}
Put $c=\log C>0$. Clearly
\[
 \log\!\left(C+\frac N\ell\right)+\log\!\left(C+\frac jN\right)\ge2c.
\]
Moreover, because $C>1$
\[
 \log\!\left(C+\frac N\ell\right)+\log\!\left(C+\frac jN\right)
 \ge\log\!\left(1+\frac N\ell\right)
    +\log\!\left(1+\frac jN\right)
 \ge\log\!\left(1+\frac j\ell\right).
\]
 Hence, combining the above two lower bounds we get
\[
 \log\!\left(C+\frac N\ell\right)+\log\!\left(C+\frac jN\right)
 \ge \frac13\left\{2c+\log\left(1+\frac j\ell\right)
              +\log\left(1+\frac jN\right)\right\}.
\]
Together with \eqref{eq:df-weight}, this proves \eqref{eq:df-log-comparison-1} after increasing $C_C$ if necessary. Likewise,
\[
 \log\!\left(C+\frac N\ell\right)+\log\!\left(C+\frac jN\right)
 \ge\frac12\left\{2c+\log\left(1+\frac N\ell\right)\right\},
\]
which proves \eqref{eq:df-log-comparison-2} after increasing $C_C$ once more if necessary. Finally, the two inequalities
\[
 \log\!\left(C+\frac N\ell\right)\ge\log\!\left(1+\frac N\ell\right),
 \qquad
 \log\!\left(C+\frac jN\right)\ge\log\!\left(1+\frac jN\right)
\]
and the lower bound by $2c$ give
\[
 \log\!\left(C+\frac N\ell\right)+\log\!\left(C+\frac jN\right)
 \ge c'\left\{1+\log\!\left(1+\frac N\ell\right)+\log\!\left(1+\frac jN\right)\right\},
\]
which proves \eqref{eq:df-log-comparison-3}.
\end{proof}

\begin{lemma}
\label{lem:df-schedule-count}
Assume \eqref{eq:df-update-spacing}. For $H\ge N$,
\begin{equation}
\label{eq:df-schedule-count}
 \#\{a\ge0:R_{a,N}-N\le H,
       \ R_{a,N}<\infty\}
 \le 1+\frac{H}{c_RN}.
\end{equation}
In particular, with $H_r=2^{r+1}N$,
\begin{equation}
\label{eq:df-schedule-count-shell}
 \#\{a:R_{a,N}-N\le H_r\}
 \le C_{c_R}2^r.
\end{equation}
\end{lemma}

\begin{proof}
If $R_{a,N}$ is finite, repeated use of \eqref{eq:df-update-spacing} gives
\[
    R_{a,N}-N\ge a c_RN.
\]
Thus $R_{a,N}-N\le H$ implies $a\le H/(c_RN)$, which proves
\eqref{eq:df-schedule-count}. Substituting $H=H_r$ gives
\eqref{eq:df-schedule-count-shell}.
\end{proof}

\begin{lemma}
\label{lem:df-geometric-shell-bookkeeping}
The following two bookkeeping facts will be used repeatedly.
\begin{enumerate}[label=(\alph*)]
\item Let $H_r=2^{r+1}N$, $r\ge0$, and fix $\gamma_0<1$. For dyadic scales $m$ with $1\le m\le H_r^{\gamma_0}$, suppose that events $E_{r,m}$ satisfy
\begin{equation}
\label{eq:df-shell-discrete-tail}
    \PR(E_{r,m}^c)\le A(m/H_r)^p,
    \qquad p>0,
\end{equation}
then
\begin{equation}
\label{eq:df-shell-discrete-sum}
    \PR\!\left(\bigcup_{r\ge0}\bigcup_{\substack{m\le H_r^{\gamma_0}\\m\ \mathrm{dyadic}}}E_{r,m}^c\right)
    \le C_{A,p,\gamma_0}N^{-p(1-\gamma_0)}=o(1).
\end{equation}
More generally, consider a case where the events $E_{r,m}(y)$ are parameterized in $y \in \mathbb{R}$. If $1\le m\le H_r/2$ and
\begin{equation}
\label{eq:df-shell-discrete-tail-y}
    \PR(E_{r,m}(y)^c)\le A(m/H_r)^p e^{-cy},
\end{equation}
then, for $cd>2$,
\begin{equation}
\label{eq:df-shell-discrete-sum-y}
    \PR\!\left(\bigcup_{r\ge0}\bigcup_{\substack{m\le H_r/2\\m\ \mathrm{dyadic}}}
      E_{r,m}(u+d\log(r+2))^c\right)
    \le C e^{-cu}.
\end{equation}

\item Let $G(t)$ be a centered separable Gaussian process with values in a normed space, continuous in $t$, with stationary increments, and suppose that for constants $\mu,v<\infty$,
\begin{equation}
\label{eq:df-shell-gaussian-tail}
 \PR\{\|G(t+a)-G(t)\|>\sqrt a(\mu+z)\}
 \le2\exp\{-z^2/(2v)\},\qquad a>0,z>0.
\end{equation}
Then, for every $C>1$,
\begin{equation}
\label{eq:df-shell-gaussian-global}
 \sup_{s>0}\sup_{0<h\le s}
 \frac{\|G(s)-G(s-h)\|}
 {\sqrt{h\{\log(C+1/h)+\log(C+s)\}}}<\infty
 \qquad\text{almost surely}.
\end{equation}
\end{enumerate}
\end{lemma}

\begin{proof}

\emph{Part (a): discrete time and window shells.}
For a fixed $r$, summing the dyadic window scales gives
\begin{align*}
 \sum_{\substack{m\le H_r^{\gamma_0}\\m\ \mathrm{dyadic}}}(m/H_r)^p
 &=H_r^{-p}\sum_{q=0}^{\lfloor\gamma_0\log_2 H_r\rfloor}2^{pq}
 \le C_p H_r^{-p(1-\gamma_0)}.
\end{align*}
A second geometric summation over $r$ yields
\begin{align*}
 \sum_{r=0}^{\infty}H_r^{-p(1-\gamma_0)}
 &= (2N)^{-p(1-\gamma_0)}
    \sum_{r=0}^{\infty}2^{-rp(1-\gamma_0)}\le C_{p,\gamma_0}N^{-p(1-\gamma_0)}.
\end{align*}
The union bound proves \eqref{eq:df-shell-discrete-sum}.\\
For \eqref{eq:df-shell-discrete-sum-y}, the dyadic scales now run up to $H_r/2$. Hence
\[
 \sum_{\substack{m\le H_r/2\\m\ \mathrm{dyadic}}}(m/H_r)^p
 \le \sum_{j=1}^{\infty}2^{-pj}<\infty.
\]
Therefore,
\begin{align*}
 \sum_{r\ge0}\sum_m A(m/H_r)^p e^{-c\{u+d\log(r+2)\}}
 &\le C e^{-cu}\sum_{r\ge0}(r+2)^{-cd}\le C e^{-cu},
\end{align*}
where the last series is finite because $cd>2$. This proves \eqref{eq:df-shell-discrete-sum-y}.

\emph{Part (b): continuous Gaussian shells.}

We first treat $s\ge1$. The proof proceeds in four steps. We first
partition the pairs $(s,h)$ into shells and obtain a lower bound for the
denominator on each shell. For each shell we use a chaining argument to control the increments, i.e. to control the numerator. The details are somewhat technical but essentially routine.

\paragraph{Step 1: Shells and the denominator.}
For $r\ge0$ and $q\le r+1$, put
\[
 S_r=[2^r,2^{r+1}),
 \qquad
 H_q=(2^{q-1},2^q],
\]
and define
\[
 \mathcal D_{r,q}
 :=
 \{(s,h):s\in S_r,\ h\in H_q,\ 0<h\le s\}.
\]
The sets $\mathcal D_{r,q}$ cover all $(s,h)$ with $s\ge1$ and
$0<h\le s$. Put
\[
 A_{r,q}:=1+r+(-q)_+.
\]
If $(s,h)\in\mathcal D_{r,q}$, then, with constants depending only on
$C$,
\begin{align}
 h\{\log(C+1/h)+\log(C+s)\}
 &\ge c_C 2^q\{1+r+(-q)_+\}
 =c_C2^qA_{r,q}.
 \label{eq:df-shell-denominator-large}
\end{align}
Thus it remains to show that, uniformly over $(s,h)\in\mathcal D_{r,q}$,
\[
 \|G(s)-G(s-h)\|
 \le C(\omega)\sqrt{2^qA_{r,q}}.
\]

\paragraph{Step 2: Discretizing the two time endpoints on a fixed shell.}
Fix $r,q$. For every $(s,h)\in\mathcal D_{r,q}$, the increment to be
controlled is
\[
    G(s)-G(s-h).
\]
It is determined by the two time points
\[
    a:=s-h,
    \qquad
    b:=s.
\]
Since $s<2^{r+1}$, both $a$ and $b$ belong to $[0,2^{r+1}]$.

We control these increments by approximating $a$ and $b$ on a sequence
of nested grids of the time axis. At refinement level $u\ge0$, use the
grid spacing
\[
    \delta_{q,u}:=2^{q-u}
\]
and the grid
\[
    \mathcal T_{r,q,u}
    :=
    \left\{
    k\delta_{q,u}:k\in\mathbb N_0,\ 
    k\delta_{q,u}\le2^{r+1}+2^q
    \right\}.
\]
The extra interval of length $2^q$ ensures that the right neighbor of
every relevant grid point is included.

By an adjacent level-$u$ grid increment we mean an increment of $G$
between two neighboring points of $\mathcal T_{r,q,u}$, that is,
\[
    G((k+1)\delta_{q,u})-G(k\delta_{q,u}).
\]
The number of such adjacent increments is at most
\begin{equation}
\label{eq:df-shell-mesh-cardinality}
    M_{r,q,u}\le C2^{r-q+u+2}.
\end{equation}

The reason for controlling these adjacent increments is the following.
At level $u$, each endpoint $a$ or $b$ will be replaced by the largest
grid point not exceeding it. Passing from level $u$ to level $u+1$
moves this approximation by at most one adjacent level-$(u+1)$ grid
increment. Consequently, bounds for all adjacent grid increments at all
levels yield a bound for $G(b)-G(a)$ by telescoping over the successive
approximations of the two endpoints. We make this rigorous in step 4. For now we obtain control over the probability of some increment behaving badly.

Choose a constant $B>0$ and call an adjacent level-$u$ grid increment
bad if its norm exceeds
\[
    B\sqrt{2^{q-u}\{A_{r,q}+u+1\}}.
\]
In \eqref{eq:df-shell-gaussian-tail} take
\[
    z=\frac B2\sqrt{A_{r,q}+u+1}.
\]
Choose $B\ge4\mu$. Since $A_{r,q}+u+1\ge1$,
\[
    B\sqrt{A_{r,q}+u+1}
    \ge
    \mu+\frac B2\sqrt{A_{r,q}+u+1},
\]
so \eqref{eq:df-shell-gaussian-tail}, followed by a union bound over all
adjacent level-$u$ grid increments, gives
\begin{align}
 \PR(\text{some level-$(r,q,u)$ grid increment is bad})
 &\le
 C2^{r-q+u}
 \exp\{-cB^2(A_{r,q}+u+1)\}.
 \label{eq:df-shell-level-probability}
\end{align}

\paragraph{Step 3: Summation over shells and grid levels.}
We now verify that the probabilities in
\eqref{eq:df-shell-level-probability} are summable over all admissible
$r,q,u$.

If $q\ge0$, then $A_{r,q}=1+r$ and $0\le q\le r+1$. Hence
\begin{align*}
 &\sum_{r\ge0}\sum_{q=0}^{r+1}\sum_{u\ge0}
 2^{r-q+u}e^{-cB^2(1+r+u)}
\le
 C\sum_{r\ge0}(r+2)2^r e^{-cB^2r}
 \sum_{u\ge0}2^u e^{-cB^2u}
 <\infty
\end{align*}
provided $B$ is sufficiently large.

If $q<0$, write $v=-q\ge1$. Then $A_{r,q}=1+r+v$, and
\[
 \sum_{r\ge0}\sum_{v\ge1}\sum_{u\ge0}
 2^{r+v+u}e^{-cB^2(1+r+v+u)}
 <\infty
\]
for the same choice of $B$. Therefore
\[
 \sum_{r\ge0}\sum_{q\le r+1}\sum_{u\ge0}
 \PR(\text{some level-$(r,q,u)$ grid increment is bad})
 <\infty.
\]
By Borel--Cantelli, almost surely only finitely many triples $(r,q,u)$
contain a bad grid increment.

\paragraph{Step 4: Reconstructing an arbitrary increment from the grids.}
Fix $(s,h)\in\mathcal D_{r,q}$ and write
\[
    a:=s-h,
    \qquad
    b:=s.
\]
For each refinement level $u$, let
\[
    \pi_u(t)
    :=
    \delta_{q,u}
    \left\lfloor\frac{t}{\delta_{q,u}}\right\rfloor
\]
be the largest point of the level-$u$ grid not exceeding $t$. Then
\[
    \pi_u(t)\uparrow t
    \qquad (u\to\infty).
\]
Since the level-$(u+1)$ grid is obtained by bisecting the level-$u$
grid,
\[
    \pi_{u+1}(t)-\pi_u(t)
    \in\{0,\delta_{q,u+1}\}.
\]
Hence
\[
    G(\pi_{u+1}(t))-G(\pi_u(t))
\]
is either zero or one adjacent level-$(u+1)$ grid increment.

Moreover,
\[
    b-a=h\le2^q=\delta_{q,0}.
\]
Therefore $\pi_0(a)$ and $\pi_0(b)$ are either equal or neighboring
points of the level-$0$ grid. Thus
\[
    G(\pi_0(b))-G(\pi_0(a))
\]
is either zero or one adjacent level-$0$ grid increment.
By continuity of $G$,
\begin{align*}
 G(b)-G(a)
 &=
 G(\pi_0(b))-G(\pi_0(a))
+
 \sum_{u=0}^{\infty}
 \{G(\pi_{u+1}(b))-G(\pi_u(b))\}
 \\
 &\quad-
 \sum_{u=0}^{\infty}
 \{G(\pi_{u+1}(a))-G(\pi_u(a))\}.
\end{align*}
On the event that the grid increments appearing in this decomposition
are good, we obtain
\begin{align*}
 &\|G(b)-G(a)\|
 \le
 CB\sum_{u=0}^{\infty}
 \sqrt{2^{q-u}\{A_{r,q}+u+1\}}
 \\
 &\le
 CB\sqrt{2^qA_{r,q}}
 \sum_{u=0}^{\infty}
 2^{-u/2}
 \sqrt{1+\frac{u+1}{A_{r,q}}}
 \le
 C'B\sqrt{2^qA_{r,q}},
\end{align*}
because $A_{r,q}\ge1$ and
\[
    \sum_{u\ge0}2^{-u/2}\sqrt{u+2}<\infty.
\]

By Step~3, almost surely only finitely many triples $(r,q,u)$ contain a
bad grid increment. For each such triple there are only finitely many
grid increments, and all of them have finite norm almost surely.
Enlarging the random constant once therefore absorbs all exceptional
increments. Consequently,
\[
 \sup_{r\ge0}\sup_{q\le r+1}
 \sup_{(s,h)\in\mathcal D_{r,q}}
 \frac{\|G(s)-G(s-h)\|}
      {\sqrt{2^qA_{r,q}}}
 <\infty
 \qquad\text{almost surely}.
\]
Together with \eqref{eq:df-shell-denominator-large}, this gives
\[
 \sup_{s\ge1}\sup_{0<h\le s}
 \frac{\|G(s)-G(s-h)\|}
 {\sqrt{h\{\log(C+1/h)+\log(C+s)\}}}
 <\infty
 \qquad\text{almost surely}.
\]

\paragraph{Step 5: The region $0<s<1$.}
So far, we have focused on $s>1$; mopping up the remaining case is comparatively less difficultt. For $0<s<1$, use
\[
 S_r^-=(2^{-r-1},2^{-r}],
 \qquad
 H_q^-=(2^{-q-1},2^{-q}],
 \qquad
 q\ge r\ge0,
\]
and define
\[
 \mathcal D_{r,q}^-
 :=
 \{(s,h):s\in S_r^-,\ h\in H_q^-,\ 0<h\le s\}.
\]
These sets cover all $(s,h)$ with $0<s<1$ and $0<h\le s$. 
On any particular shell, say $(s,h)\in\mathcal D_{r,q}^-$, we can lower bound the weight by
\begin{equation}
\label{eq:df-shell-denominator-small}
 h\{\log(C+1/h)+\log(C+s)\}
 \ge c_C2^{-q}(1+q).
\end{equation}
Then, for fixed $(r,q)$, the two endpoints $s-h$ and $s$ lie in
$[0,2^{-r}]$. Essentially repeating the previous arguments yields
\[
 \sup_{0<s<1}\sup_{0<h\le s}
 \frac{\|G(s)-G(s-h)\|}
 {\sqrt{h\{\log(C+1/h)+\log(C+s)\}}}
 <\infty
 \qquad\text{almost surely}.
\]

Combining the regions $s\ge1$ and $0<s<1$ proves
\eqref{eq:df-shell-gaussian-global}.
\end{proof}
\begin{lemma}
\label{lem:df-indicator-smoothing}
Let $U,V$ be real-valued random variables, assume that $U$ has density bounded by $M$, and let $q>2$. If $d:=\|U-V\|_q$, then for constants depending only on $M$ and $q$,
\begin{align}
\label{eq:df-smoothing-L1}
 \sup_x\E|\ind\{U\le x\}-\ind\{V\le x\}|
 &\le C d^{q/(q+1)},\\
\label{eq:df-smoothing-L2}
 \sup_x\|\ind\{U\le x\}-\ind\{V\le x\}\|_2
 &\le C d^{q/[2(q+1)]}.
\end{align}
\end{lemma}

\begin{proof}
For every $\eta>0$, disagreement of the two indicators implies either $|U-x|\le\eta$ or $|U-V|>\eta$. Hence
\[
 \PR\{\ind(U\le x)\ne\ind(V\le x)\}
 \le2M\eta+d^q\eta^{-q}.
\]
If $d=0$ there is nothing to prove. For $d>0$, choose
$\eta=d^{q/(q+1)}$. Then both terms on the right are constant multiples of $d^{q/(q+1)}$:
\[
 2M\eta+d^q\eta^{-q}
 =2M d^{q/(q+1)}+d^{q/(q+1)}.
\]
Taking the supremum over $x$ proves \eqref{eq:df-smoothing-L1}. Since the absolute difference of two indicators takes only the values $0$ and $1$, its squared $L^2$ norm equals its disagreement probability; taking square roots therefore gives \eqref{eq:df-smoothing-L2}.
\end{proof}

\begin{proposition}
\label{prop:df-colored-scan}
For every fixed $\gamma_0<1$ there is $C_{\gamma_0}<\infty$ such that, uniformly for $H\ge4$ and $1\le m\le H^{\gamma_0}$,
\begin{equation}
\label{eq:df-colored-scan}
 \PR\left\{
 \max_{\substack{I\subset\{1,\ldots,H\}\text{ consecutive}\\m/2<|I|\le m}}
 \left\|\sum_{i\in I}\xi_i\right\|_\infty
 >
 C_{\gamma_0}\sqrt m\,\log(eH/m)
 \right\}
 \le C_{\gamma_0}(m/H)^4.
\end{equation}
More generally, for $y\ge1$,
\begin{equation}
\label{eq:df-colored-scan-general}
 \PR\left\{
 \max_{\substack{I\subset\{1,\ldots,H\}\text{ consecutive}\\m/2<|I|\le m}}
 \left\|\sum_{i\in I}\xi_i\right\|_\infty
 >
 C\sqrt m\{y+\log(eH)\}
 \right\}
 \le Ce^{-y}.
\end{equation}
\end{proposition}

\begin{proof}
The idea is as follows: Use an $L$-dependent approximation, divide the time series into $L$ classes
which are iid, apply Dvoretzky-Kiefer-Wolfowitz to each, combine.

Fix $y\ge1$ and put
\[
    R:=y+\log(eH).
\]
Let $q>2$ be fixed and choose
\[
    L:=\lceil c_0R\rceil,
\]
where $c_0$ will be chosen sufficiently large below.

We first construct an $L$-dependent approximation of the error
sequence. For every $i$, let
$(\eta_j^{(i)})_{j\le i-L}$ be an iid copy of the remote innovation
tail, with these copies independent over $i$ and independent of the
original innovations, and define
\[
 \varepsilon_i^{[L]}
 :=
 G_\varepsilon(\eta_i,\ldots,\eta_{i-L+1},
                \eta_{i-L}^{(i)},\eta_{i-L-1}^{(i)},\ldots).
\]
Since all arguments fed into $G_\varepsilon$ have the same joint law
as in the original Bernoulli shift,
\[
    \varepsilon_i^{[L]}\stackrel d=\varepsilon_i.
\]
Moreover, if $|i-j|\ge L$, the retained original innovation blocks are
disjoint and the copied tails are independent. Hence
$(\varepsilon_i^{[L]})$ is $(L-1)$-dependent; in particular, for each
$c\in\{0,\ldots,L-1\}$,
\[
    (\varepsilon_i^{[L]})_{i\equiv c\!\!\!\pmod L}
\]
is an iid sequence with distribution function $F_\varepsilon$.

Finally, the physical-dependence bound in Assumption~\ref{ass:physical-dependence} gives
\[
    \|\varepsilon_i-\varepsilon_i^{(r)}\|_q
    \le C_q\rho^r.
\]
Replacing successively the innovations at lags
$L,L+1,\ldots$ and applying Minkowski's inequality therefore yields
\begin{equation}
\label{eq:df-value-memory-coupling}
    \sup_{i\in\mathbb Z}
    \|\varepsilon_i-\varepsilon_i^{[L]}\|_q
    \le C_q\sum_{r\ge L}\rho^r
    \le C_q'\rho^L.
\end{equation}

Define
\[
    \xi_i^{[L]}(x)
    :=
    \ind\{\varepsilon_i^{[L]}\le x\}-F_\varepsilon(x).
\]
Since $\varepsilon_i^{[L]}\stackrel d=\varepsilon_i$, this quantity is centered.

We first control the $L$-dependent process.  For a consecutive
interval $I\subset\{1,\ldots,H\}$ and a residue
$c\in\{0,\ldots,L-1\}$, write
\[
    I_c:=\{i\in I:i\equiv c\pmod L\},
    \qquad n_c:=|I_c|.
\]
For each fixed $c$ the
variables $(\varepsilon_i^{[L]})_{i\equiv c\!\!\!\pmod L}$ are iid
with distribution function $F_\varepsilon$.  Hence, whenever
$n_c\ge1$, the Dvoretzky--Kiefer--Wolfowitz inequality
\cite{dvoretzky:kiefer:wolfowitz:1956,massart:1990} yields
\begin{align}
\label{eq:df-DKW-color}
 \PR\left\{
   \left\|\sum_{i\in I_c}\xi_i^{[L]}\right\|_\infty
   >A\sqrt{n_cR}
 \right\}
 &=
 \PR\left\{
   \sup_x\left|
     \frac1{n_c}\sum_{i\in I_c}\ind\{\varepsilon_i^{[L]}\le x\}
     -F_\varepsilon(x)
   \right|
   >A\sqrt{\frac{R}{n_c}}
 \right\}
 \notag\\
 &\le 2\exp(-2A^2R).
\end{align}
There are at most $Hm$ consecutive intervals $I$ satisfying
$m/2<|I|\le m$.  Moreover, each such interval contains at most
$\min\{L,m\}\le H$ nonempty residue classes.  Therefore, by a union
bound,
\begin{align}
\label{eq:df-DKW-union}
 &\PR\left\{
   \exists I,\exists c:
   \left\|\sum_{i\in I_c}\xi_i^{[L]}\right\|_\infty
   >A\sqrt{n_cR}
 \right\}
 \notag\\
 &\qquad\le
 2HmH\,e^{-2A^2R}
 \le 2H^3e^{-2A^2R}.
\end{align}
Since $R=y+\log H$, choosing $A$ sufficiently large gives
\begin{equation}
\label{eq:df-DKW-union-small}
    2H^3e^{-2A^2R}\le Ce^{-y}.
\end{equation}

On the complementary event, for every admissible interval $I$,
Cauchy--Schwarz over the nonempty colors gives
\begin{align}
\label{eq:df-color-combination-DKW}
 \left\|\sum_{i\in I}\xi_i^{[L]}\right\|_\infty
 &\le
 \sum_{c:n_c>0}
 \left\|\sum_{i\in I_c}\xi_i^{[L]}\right\|_\infty
 \notag\\
 &\le
 A\sqrt R\sum_{c:n_c>0}\sqrt{n_c}
 \notag\\
 &\le
 A\sqrt R
 \sqrt{\#\{c:n_c>0\}\sum_c n_c}
 \notag\\
 &\le
 A\sqrt{R\,L\,|I|}
 \le C\sqrt m\,R,
\end{align}
where the last inequality follows from $L\le C R$ and $|I|\le m$.
Thus
\begin{equation}
\label{eq:df-truncated-scan}
 \PR\left\{
 \max_{\substack{I\subset\{1,\ldots,H\}\ {\rm consecutive}\\
                 m/2<|I|\le m}}
 \left\|\sum_{i\in I}\xi_i^{[L]}\right\|_\infty
 >C\sqrt m\,R
 \right\}
 \le Ce^{-y}.
\end{equation}

It remains to transfer this estimate from the truncated variables to
the original ones. By \eqref{eq:df-value-memory-coupling}, Markov's inequality and a
union bound over $1\le i\le H$,
\begin{align}
\label{eq:df-value-coupling-union}
 \PR\left\{
   \max_{1\le i\le H}
   |\varepsilon_i-\varepsilon_i^{[L]}|>m^{-1}
 \right\}
 &\le
 Hm^q
 \sup_i\E|\varepsilon_i-\varepsilon_i^{[L]}|^q
 \notag\\
 &\le
 C Hm^q\rho^{qL}
 \le
 C H^{q+1}\rho^{qL}.
\end{align}
Using
$L\ge c_0R$, the last expression is bounded by
\[
 C\exp\left\{
 (q+1)\log H-q \log(\rho^{-1}) c_0\{y+\log(eH)\}
 \right\}.
\]
Hence $c_0$ can be chosen, depending only on $q$ and $\rho$, so large
that
\begin{equation}
\label{eq:df-value-coupling-small}
 \PR\left\{
   \max_{1\le i\le H}
   |\varepsilon_i-\varepsilon_i^{[L]}|>m^{-1}
 \right\}
 \le Ce^{-y}.
\end{equation}

On the event in the complement of
\eqref{eq:df-value-coupling-small}, for every $i\le H$ and $x\in\R$,
\[
 \ind\{\varepsilon_i^{[L]}\le x-m^{-1}\}
 \le
 \ind\{\varepsilon_i\le x\}
 \le
 \ind\{\varepsilon_i^{[L]}\le x+m^{-1}\}.
\]
Let $I$ be any admissible interval and put $u:=|I|\le m$.  Since the
density of $F_\varepsilon$ is bounded by $M$, we obtain
\begin{align*}
 \sum_{i\in I}\xi_i(x)
 &\le
 \sum_{i\in I}\xi_i^{[L]}(x+m^{-1})
   +u\{F_\varepsilon(x+m^{-1})-F_\varepsilon(x)\}\\
 &\le
 \left\|\sum_{i\in I}\xi_i^{[L]}\right\|_\infty
   +uM/m\le
 \left\|\sum_{i\in I}\xi_i^{[L]}\right\|_\infty+M.
\end{align*}
Similarly,
\[
 \sum_{i\in I}\xi_i(x)
 \ge
 -\left\|\sum_{i\in I}\xi_i^{[L]}\right\|_\infty-M.
\]
Consequently,
\begin{equation}
\label{eq:df-original-truncated-transfer}
 \left\|\sum_{i\in I}\xi_i\right\|_\infty
 \le
 \left\|\sum_{i\in I}\xi_i^{[L]}\right\|_\infty+M
\end{equation}
simultaneously for all admissible $I$.  Since $R\ge1$ and $m\ge1$,
the additive constant $M$ can be absorbed into $C\sqrt m\,R$.
Combining \eqref{eq:df-truncated-scan} and
\eqref{eq:df-value-coupling-small} therefore proves
\[
 \PR\left\{
 \max_{\substack{I\subset\{1,\ldots,H\}\text{ consecutive}\\
                 m/2<|I|\le m}}
 \left\|\sum_{i\in I}\xi_i\right\|_\infty
 >
 C\sqrt m\{y+\log(eH)\}
 \right\}
 \le Ce^{-y},
\]
which is \eqref{eq:df-colored-scan-general}.

For \eqref{eq:df-colored-scan}, choose
\[
    y=6\log(eH/m).
\]
If $m\le H^{\gamma_0}$, then
\[
 \log(eH/m)
 =1+\log(H/m)
 \ge 1+(1-\gamma_0)\log H,
\]
and therefore
\[
 \log(eH)=1+\log H
 \le \frac{\log(eH/m)}{1-\gamma_0}.
\]
Thus
\[
 R=y+\log(eH)
 \le C_{\gamma_0}\log(eH/m).
\]
Moreover,
\[
 e^{-y}
 =e^{-6\log(eH/m)}
 =e^{-6}(m/H)^6
 \le (m/H)^4.
\]
Substitution into \eqref{eq:df-colored-scan-general} proves
\eqref{eq:df-colored-scan}.
\end{proof}

The enxt result states the main Gaussian approximation used in this manuscript (namely for the long scales).
\begin{proposition}
\label{prop:df-kiefer-coupling}
Under Assumptions~\ref{ass:physical-dependence} and \ref{ass:df-regularity}, there exist $\eta_F>0$ and a version of the Gaussian process $\mathbb K_F$ in \eqref{eq:df-kiefer-covariance} such that
\begin{equation}
\label{eq:df-kiefer-coupling}
    \max_{1\le u\le H}
    \left\|\sum_{i=1}^{u}\xi_i-\mathbb K_F(\cdot,u)\right\|_\infty
    =O_{\mathrm{a.s.}}(H^{1/2-\eta_F}).
\end{equation}
\end{proposition}

\begin{proof}
The proof consists of verifying 
the bound $\beta_{2,\varepsilon}(r)\le C\rho_1^r$, for some constants $\rho_1\in(0,1),C>0$, which is sufficient to apply Theorem~2.1 of
\cite{dedecker:merlevede:rio:2013}, with the coefficient $\beta_{2,\varepsilon}(\cdot)$ defined in that work. The theorem only requires $\beta_{2,\varepsilon}(r)=O(r^{-1-\delta})$ for some $\delta>0$. $\beta_{2,\varepsilon}(\cdot)$ is a dependence coefficient (so fast decay implies weak dependence), and we will show even exponential decay under our assumptions. By definition $\beta_{2,\varepsilon}(r)$ is the maximum of a one-indicator term and the supremum of two-indicator terms over all $i>j\ge r$, so that showing exponential decay for both components, uniformly over these pairs, is sufficient. The corresponding estimates are the subject of this proof and stated in \eqref{eq:df-predictive-one} and \eqref{eq:df-predictive-two}, respectively. We now begin by describing the coupling used to derive these bounds from our physical-dependence assumption.
Let
\[
    \mathcal F_0^{\varepsilon}:=\sigma(\varepsilon_s:s\le0),
    \qquad
    \mathcal G_0:=\sigma(\eta_s:s\le0).
\]
By causality, $\mathcal F_0^{\varepsilon}\subset\mathcal G_0$.
Choose any $q>2$. The $\Psi_2$ physical-dependence bound in
Assumption~\ref{ass:physical-dependence} implies the corresponding $L^q$ bound
\[
    \delta_q(v):=
    \|\varepsilon_t-\varepsilon_t^{(v)}\|_q
    \le C_q\rho^v,
    \qquad v\ge0.
\]
Let $(\eta_s')_{s\le0}$ be an iid copy of $(\eta_s)_{s\le0}$,
independent of the entire original innovation sequence
$(\eta_s)_{s\in\mathbb Z}$. For each $r\ge1$, define the modified
innovation history
\[
    \mathcal F_r^*
    :=
    (\eta_r,\eta_{r-1},\ldots,\eta_1,
      \eta_0',\eta_{-1}',\eta_{-2}',\ldots)
\]
and set
\[
    \varepsilon_r^*:=G_\varepsilon(\mathcal F_r^*),
\]
where $G_\varepsilon$ denotes the error component of the Bernoulli-shift
map $G$ in \eqref{eq:bernoulli-shift}.
Thus, for every future time $r\ge1$, the innovations
$\eta_1,\ldots,\eta_r$ are left unchanged, while the entire innovation
history at times $0,-1,-2,\ldots$ is replaced by the same independent
copy $(\eta_s')_{s\le0}$. In particular, the same copied past is used
simultaneously for all $r\ge1$.

Clearly the process $(\varepsilon_r^*)_{r\ge1}$ has the same finite-dimensional
distributions as $(\varepsilon_r)_{r\ge1}$. Moreover,
$(\varepsilon_r^*)_{r\ge1}$ is independent of
\[
    \mathcal G_0=\sigma(\eta_s:s\le0),
\]
because it depends on the original innovations only through
$\eta_1,\eta_2,\ldots$, which are independent of $\mathcal G_0$, and
through the copied past $(\eta_s')_{s\le0}$, which is independent of the
entire original innovation sequence. Hence it is also independent of
$\mathcal F_0^\varepsilon\subset\mathcal G_0$.
To compare $\varepsilon_r$ and $\varepsilon_r^*$, replace the original
past innovations one at a time. Replacing $\eta_{-v}$ in
$\varepsilon_r$ changes the Bernoulli-shift input at lag $r+v$.
Therefore, by Minkowski's inequality and the definition of
$\delta_q(\cdot)$,
\begin{equation}
\label{eq:df-past-coupling-bound}
    \|\varepsilon_r-\varepsilon_r^*\|_q
    \le
    \sum_{v\ge0}\delta_q(r+v)
    \le C_q'\rho^r,
    \qquad r\ge1.
\end{equation}
Successively replacing the past
innovations and using Minkowski's inequality gives, for every $r\ge1$,
\begin{equation}
\label{eq:df-past-coupling}
    \|\varepsilon_r-\varepsilon_r^*\|_q
    \le \sum_{v\ge0}\delta_q(r+v)
    \le C_q'\rho^r.
\end{equation}

The marginal density of $\varepsilon_0$ is bounded by $M$, because
\eqref{eq:df-density} remains bounded by $M$ after integrating over
$X_0$. Fix $\eta>0$. Since $\varepsilon_r^*$ is independent of
$\mathcal F_0^{\varepsilon}$ and has the same marginal law as
$\varepsilon_r$, for every $x\in\mathbb R$,
\begin{align*}
&\left|
 \E\!\left[\ind\{\varepsilon_r\le x\}\mid\mathcal F_0^{\varepsilon}\right]
 -F_\varepsilon(x)
 \right|=\left|
 \E\!\left[
   \ind\{\varepsilon_r\le x\}-\ind\{\varepsilon_r^*\le x\}
   \mid\mathcal F_0^{\varepsilon}
 \right]\right|\\
\le &
 \PR\!\left(|\varepsilon_r-\varepsilon_r^*|>\eta
             \mid\mathcal F_0^{\varepsilon}\right)
 +\PR\{|\varepsilon_r^*-x|\le\eta\}
 \le
 \PR\!\left(|\varepsilon_r-\varepsilon_r^*|>\eta
             \mid\mathcal F_0^{\varepsilon}\right)
 +2M\eta.
\end{align*}
Taking the supremum over $x$, then expectation, and using Markov's
inequality together with \eqref{eq:df-past-coupling}, we obtain
\begin{equation}
\label{eq:df-predictive-one}
 \E\sup_x
 \left|
 \E\!\left[\ind\{\varepsilon_r\le x\}\mid\mathcal F_0^{\varepsilon}\right]
 -F_\varepsilon(x)
 \right|
 \le C\left(\rho^{qr}\eta^{-q}+\eta\right).
\end{equation}
With $\eta=\rho^{qr/(q+1)}$ this is bounded by
$C\rho_1^r$ for some fixed $\rho_1\in(0,1)$.

For the two-indicator coefficient, put
$\xi_r^*(x):=\ind\{\varepsilon_r^*\le x\}-F_\varepsilon(x)$.
For $i>j\ge r$, the starred pair has the same joint distribution as the
original pair and is independent of $\mathcal F_0^{\varepsilon}$. Hence
\begin{align*}
&\sup_{x,y}
 \left|
 \E\!\left[\xi_i(x)\xi_j(y)\mid\mathcal F_0^{\varepsilon}\right]
 -\E[\xi_i(x)\xi_j(y)]
 \right|\le
 \sup_{x,y}
 \E\!\left[
   |\xi_i(x)\xi_j(y)-\xi_i^*(x)\xi_j^*(y)|
   \mid\mathcal F_0^{\varepsilon}
 \right]\\
&\quad\le
 \sup_x\E\!\left[
   |\ind\{\varepsilon_i\le x\}-\ind\{\varepsilon_i^*\le x\}|
   \mid\mathcal F_0^{\varepsilon}
 \right]+
 \sup_y\E\!\left[
   |\ind\{\varepsilon_j\le y\}-\ind\{\varepsilon_j^*\le y\}|
   \mid\mathcal F_0^{\varepsilon}
 \right].
\end{align*}
Applying the same conditional smoothing bound to the last two terms and
taking expectations gives
\begin{equation}
\label{eq:df-predictive-two}
 \E\sup_{x,y}
 \left|
 \E\!\left[\xi_i(x)\xi_j(y)\mid\mathcal F_0^{\varepsilon}\right]
 -\E[\xi_i(x)\xi_j(y)]
 \right|
 \le C\rho_1^r,
 \qquad i>j\ge r.
\end{equation}
The quantities on the left of \eqref{eq:df-predictive-one} and
\eqref{eq:df-predictive-two} are the one- and two-half-line conditional
discrepancies entering the coefficient $\beta_{2,\varepsilon}(r)$ of
\cite{dedecker:merlevede:rio:2013}. Consequently
\[
    \beta_{2,\varepsilon}(r)\le C\rho_1^r.
\]
In particular, for every $\delta>0$,
$\beta_{2,\varepsilon}(r)=O(r^{-1-\delta})$. Theorem~2.1 of
\cite{dedecker:merlevede:rio:2013} therefore provides a centered Kiefer
process with long-run covariance \eqref{eq:df-long-run-covariance} and,
for some $\eta_F>0$,
\[
    \max_{1\le u\le H}
    \left\|\sum_{i=1}^{u}\xi_i-\mathbb K_F(\cdot,u)\right\|_\infty
    =O_{\mathrm{a.s.}}(H^{1/2-\eta_F}),
\]
which is \eqref{eq:df-kiefer-coupling}.
\end{proof}
The next proposition controls Kiefer increments uniformly over all
window locations at a given scale. Combined with the logarithmic
weights, it implies that short Gaussian windows are negligible in
Lemma~\ref{lem:df-short-windows}. The increment concentration bound
established in its proof also supplies the condition of
Lemma~\ref{lem:df-geometric-shell-bookkeeping}(b), which yields the
global Gaussian modulus used in the Gaussian grid approximation.
\begin{proposition}
\label{prop:df-gaussian-scan}
Let $\mathbb K_F$ be as above. There are constants $A,c>0$ such that for $H\ge4$, $1\le m\le H/2$, and $y\ge1$,
\begin{equation}
\label{eq:df-gaussian-scan}
 \PR\left\{
 \max_{\substack{I\subset\{1,\ldots,H\}\text{consecutive}\\m/2<|I|\le m}}
 \|\mathbb K_F(I)\|_\infty
 >A\sqrt{m\{\log(eH/m)+y\}}
 \right\}
 \le A(m/H)^3e^{-cy},
\end{equation}
where $\mathbb K_F(I)$ denotes the time increment over $I$.
\end{proposition}
\begin{proof}
We partition the observation indices into consecutive blocks of length
about $m/2$. We get bounds over the left-bound increments of the process over each block. A union bound over the
$O(H/m)$ number of blocks makes this bound simultaneous over the partition,
introducing the logarithmic factor and giving the required failure
probability. So far we have looked at left-bound increments (in the sense that the scan interval begins at the beginning of a block). To transition to a general scan interval $I$ we simply split it at the block
boundaries. Since its length is at most $m$, it intersects at most
three blocks,  which only changes constants. Now to the formal derivation:\\
Put $b:=\lceil m/2\rceil$ and partition $\{1,\ldots,H\}$ into consecutive blocks of length $b$, with the last block possibly shorter:
\[
    B_a=\{(a-1)b+1,\ldots,\min(ab,H)\},
    \qquad a=1,\ldots,\lceil H/b\rceil.
\]
To control increments within a single block, let
\[
    Z_b
    :=
    \sup_{0\le u\le b}
    \|\mathbb K_F(\cdot,u)-\mathbb K_F(\cdot,0)\|_\infty.
\]
By Brownian scaling in the time coordinate,
$Z_b\stackrel d=\sqrt b\,Z_1$. Since $\E Z_1<\infty$ and
$\sup_x\Gamma_F(x,x)<\infty$, Gaussian concentration gives constants
$C_0,c_0>0$ such that
\begin{equation}
\label{eq:df-gaussian-increment-tail}
    \PR\{Z_b>\sqrt b(C_0+z)\}
    \le 2e^{-c_0z^2},
    \qquad z>0.
\end{equation}
For each block $B_a$, stationarity of the increments implies that
\eqref{eq:df-gaussian-increment-tail}, with $b$ replaced by $|B_a|$,
applies to
\[
    \sup_{0\le u\le |B_a|}
    \left\|
      \mathbb K_F(\cdot,(a-1)b+u)
      -
      \mathbb K_F(\cdot,(a-1)b)
    \right\|_\infty.
\]
There are at most $3H/m$ blocks. Hence, taking
$z=A_1\sqrt{\log(eH/m)+y}$ and using a union bound, we obtain
\begin{align*}
 &\PR\left\{
   \max_a\sup_{0\le u\le |B_a|}
   \left\|
      \mathbb K_F(\cdot,(a-1)b+u)
      -\mathbb K_F(\cdot,(a-1)b)
   \right\|_\infty
   >C\sqrt{m\{\log(eH/m)+y\}}
 \right\}\\
 &\qquad\le
 \frac{6H}{m}
 \exp\{-c_0A_1^2\{\log(eH/m)+y\}\}.
\end{align*}
Choosing $A_1$ sufficiently large, the right-hand side is bounded by
\[
    C(m/H)^3e^{-cy}.
\]

We now transfer this bound to arbitrary consecutive intervals. Fix
\[
    I=\{s+1,\ldots,t\}\subset\{1,\ldots,H\},
    \qquad
    \frac m2<|I|=t-s\le m.
\]
Since $m\le2b$, the interval $I$ intersects at most three consecutive
blocks of the partition. Denote these blocks by
$B_{a_1},\ldots,B_{a_J}$, where $J\le3$, and write
\[
    I\cap B_{a_j}
    =
    \{l_j+1,\ldots,r_j\},
    \qquad j=1,\ldots,J.
\]
Let
\[
    c_j:=(a_j-1)b
\]
be the left endpoint of $B_{a_j}$ in the time coordinate. Since the
sets $I\cap B_{a_j}$ form a disjoint partition of $I$,
\begin{align*}
   & \mathbb K_F(I)
    =
    \sum_{j=1}^J
    \{\mathbb K_F(\cdot,r_j)-\mathbb K_F(\cdot,l_j)\}\\
    =&
    \sum_{j=1}^J
    \Big[
       \{\mathbb K_F(\cdot,r_j)-\mathbb K_F(\cdot,c_j)\}
       -
       \{\mathbb K_F(\cdot,l_j)-\mathbb K_F(\cdot,c_j)\}
    \Big].
\end{align*}
Both increments in each bracket start at the left endpoint of the
same block, and
\[
    0\le l_j-c_j\le |B_{a_j}|,
    \qquad
    0\le r_j-c_j\le |B_{a_j}|.
\]
They are therefore among the increments controlled by the preceding
maximal inequality.

Outside the exceptional event bounded above, each of these increments
has norm at most
\[
    C\sqrt{m\{\log(eH/m)+y\}}.
\]
There are at most two increments for each of at most three blocks.
The triangle inequality therefore gives, simultaneously for all
consecutive $I$ with $m/2<|I|\le m$,
\[
    \|\mathbb K_F(I)\|_\infty
    \le
    6C\sqrt{m\{\log(eH/m)+y\}}.
\]
The probability that this bound fails is at most
$C(m/H)^3e^{-cy}$. Absorbing the constants into $A$ proves
\eqref{eq:df-gaussian-scan}.
\end{proof}

The following lemma bounds sums of centered indicators and their differences, simultaneously over all thresholds and all time intervals of comparable lengths. The bounds hold conditionally on a random object, such as our fitted regression function, and assume that the influence of past innovations decays geometrically. The resulting bounds are slightly different and have slightly different tasks: We have a Bernstein bound \eqref{eq:df-localized-bernstein} that exploits the small variance of the combined indicators (useful in large intervals) and a Hoeffding bound \eqref{eq:df-localized-hoeffding} that avoids an additive term that can dominate on short intervals. Importantly notice that in the bounds the constants $C,c$ may not depend on $\sigma$!

\begin{lemma}
\label{lem:df-localized-scan}
Let $\mathcal A$ be a sigma-field and 
$(\eta_t)_{t\in\mathbb Z}$ an iid innovation sequence, independent of $\mathcal A$. Further, for some suitably measurable maps $G_{i,j}$ let
\[
    U_{i,j}
    =
    G_{i,j}(Z,\eta_i,\eta_{i-1},\ldots),
    \qquad
    1\le i\le H,\quad 1\le j\le p.
\]
where $Z$ is $\mathcal A$-measurable. Suppose that
\begin{equation}
\label{eq:df-localized-nested-representation}
 V_i(x)
 =
 \sum_{j=1}^{p}a_j
 \left[
   \ind\{U_{i,j}\le x\}
   -\PR(U_{i,j}\le x\mid\mathcal A)
 \right],
 \qquad x\in\R,
\end{equation}
where $p\le p_0<\infty$ and $a_j\in\{-1,1\}$.
Assume that, conditionally on $\mathcal A$, the distributions of the
$U_{i,j}$ are continuous and
\begin{equation}
\label{eq:df-localized-radius}
 \sup_{1\le i\le H}\sup_x
 \|V_i(x)\|_{2\mid\mathcal A}
 \le\sigma,
 \qquad 0<\sigma\le1.
\end{equation}

For $r\ge0$, let $U_{i,j}^{(r)}$ be obtained by replacing
$\eta_{i-r}$ by an independent copy.  Suppose that, uniformly in
$i,j$,
\begin{equation}
\label{eq:df-localized-componentwise-dependence}
 \sup_x
 \left\|
   \ind\{U_{i,j}\le x\}
   -
   \ind\{U_{i,j}^{(r)}\le x\}
 \right\|_{2\mid\mathcal A}
 \le A\rho^r,
 \qquad r\ge0,
\end{equation}
for some $A\ge1$ and $\rho\in(0,1)$.

For $H\ge4$, $1\le m\le H/2$, and $y\ge1$, put
\begin{equation}
\label{eq:df-localized-RL}
 R:=1+y+\log(eH)+\log(eA/\sigma),
 \qquad
 L:=\lceil c_0R\rceil,
 \qquad
 d:=L\wedge m,
\end{equation}
where $c_0$ is sufficiently large, depending only on $p_0$ and
$\rho$.  Then there are constants $C,c>0$, depending only on these
fixed parameters, such that
\begin{align}
\label{eq:df-localized-hoeffding}
 \PR\left\{
 \max_{\substack{I\subset\{1,\ldots,H\}\ {\rm consecutive}\\
                 m/2<|I|\le m}}
 \sup_x\left|\sum_{i\in I}V_i(x)\right|
 >C\sqrt{dmR}
 \ \middle|\ \mathcal A
 \right\}
 &\le Ce^{-cy},\\
\label{eq:df-localized-bernstein}
 \PR\left\{
 \max_{\substack{I\subset\{1,\ldots,H\}\ {\rm consecutive}\\
                 m/2<|I|\le m}}
 \sup_x\left|\sum_{i\in I}V_i(x)\right|
 >C\{\sigma\sqrt{dmR}+dR\}
 \ \middle|\ \mathcal A
 \right\}
 &\le Ce^{-cy}.
\end{align}
\end{lemma}

\begin{proof}
All probabilities and expectations below are conditional on
$\mathcal A$, and we suppress this conditioning. The proof will proceed in three steps: First we use a bracketing argument to reduce the supremum over $x$ to a finite supremum. We then use finite memory approximations for the upper and lower bracketings, yielding an $L$-dependent process. Coloring the resulting triangular array into $L$ colors we then apply Hoeffding's and Bernstein's inequalities to each color. Summing the resulting bounds yields the desired result. Let us now give the somewhat cumbersome details:

\paragraph{Finite bracketing of the half-line parameter.}
We first reduce the supremum over $x\in\R$ to a finite collection of
processes. Write
\[
    S_i(x):=\sum_{j=1}^{p}a_j\ind\{U_{i,j}\le x\},
\]
so that
\[
    V_i(x)=S_i(x)-\E S_i(x).
\]
Set
\[
    \eta:=e^{-a_0R},
\]
where $a_0>2$ is fixed. For every pair $(i,j)$, choose conditional
quantiles of $U_{i,j}$ such that the probability between two successive
quantiles is at most $(\eta/p_0)^2$, and let $\mathcal T$ be the union
of all these quantiles. Since $p_0$ is fixed and there are at most
$Hp_0$ component distributions, the total number of thresholds satisfies
\begin{equation}
\label{eq:df-localized-net-size-simple}
    |\mathcal T|
    \le CH\eta^{-2}
    \le e^{C_1R}.
\end{equation}
We now use two consecutive thresholds $s<t$ in $\mathcal T$ to bracket
all values $S_i(x)$ with $s<x\le t$. Define
\begin{align*}
 g_i^-(s,t)
 &:=
 \sum_{a_j=1}\ind\{U_{i,j}\le s\}
 -
 \sum_{a_j=-1}\ind\{U_{i,j}\le t\},\\
 g_i^+(s,t)
 &:=
 \sum_{a_j=1}\ind\{U_{i,j}\le t\}
 -
 \sum_{a_j=-1}\ind\{U_{i,j}\le s\}.
\end{align*}
Indeed, if $s<x\le t$, then every summand with $a_j=1$ is bounded by
\[
    \ind\{U_{i,j}\le s\}
    \le
    \ind\{U_{i,j}\le x\}
    \le
    \ind\{U_{i,j}\le t\},
\]
whereas multiplication by $a_j=-1$ reverses these inequalities.
Consequently,
\begin{equation}
\label{eq:df-localized-uncentered-bracket}
    g_i^-(s,t)\le S_i(x)\le g_i^+(s,t).
\end{equation}
The bracket is narrow in $L^2$. To see this, notice that
\[
    g_i^+(s,t)-g_i^-(s,t)
    =
    \sum_{j=1}^{p}
    \ind\{s<U_{i,j}\le t\}.
\]
By construction, for every $j$,
\[
    \PR(s<U_{i,j}\le t)\le(\eta/p_0)^2.
\]
By Minkowski's inequality and $p\le p_0$,
\begin{equation}
\label{eq:df-localized-bracket-width}
    \|g_i^+(s,t)-g_i^-(s,t)\|_2
    \le
    \sum_{j=1}^{p}
    \PR(s<U_{i,j}\le t)^{1/2}
    \le\eta.
\end{equation}
Fix $x$ and let $s<t$ be the consecutive
thresholds with $s<x\le t$. For either
\[
    g_i\in\{g_i^-(s,t),g_i^+(s,t)\},
\]
\eqref{eq:df-localized-uncentered-bracket} and
\eqref{eq:df-localized-bracket-width} give
\[
    \|g_i-S_i(x)\|_2\le\eta.
\]
Therefore,
\begin{align*}
    \|g_i-\E g_i\|_2
    &\le
    \|S_i(x)-\E S_i(x)\|_2
    +
    \|(g_i-S_i(x))-\E\{g_i-S_i(x)\}\|_2 \le
    \sigma+2\eta.
\end{align*}
Since
\[
    R\ge\log(eA/\sigma),
    \qquad A\ge1,
\]
we have (recall $a_0>2$)
\[
    \eta=e^{-a_0R}
    \le e^{-R}
    \le \frac{\sigma}{eA}
    \le\frac{\sigma}{2},
\]
and hence
\begin{equation}
\label{eq:df-localized-bracket-radius}
    \|g_i-\E g_i\|_2\le2\sigma.
\end{equation}
It remains to record how the bracketing reduces the supremum over $x$
to a finite maximum. From
\eqref{eq:df-localized-uncentered-bracket},
\[
    S_i(x)\le g_i^+(s,t),
    \qquad
    \E S_i(x)\ge\E g_i^-(s,t),
\]
and therefore
\begin{align*}
    V_i(x)
    &\le
    g_i^+(s,t)-\E g_i^-(s,t)=
    \{g_i^+(s,t)-\E g_i^+(s,t)\}
    +\E\{g_i^+(s,t)-g_i^-(s,t)\}\\
    &\le
    \{g_i^+(s,t)-\E g_i^+(s,t)\}+\eta.
\end{align*}
Similarly,
\[
    V_i(x)
    \ge
    \{g_i^-(s,t)-\E g_i^-(s,t)\}-\eta.
\]
Let
\[
    \mathcal G
    :=
    \left\{
       (g_i^-(s,t))_{i=1}^{H},
       (g_i^+(s,t))_{i=1}^{H}
       : s<t\text{ consecutive in }\mathcal T
    \right\}.
\]
Thus, for every consecutive interval $I\subset\{1,\ldots,H\}$,
\begin{equation}
\label{eq:df-localized-bracket-simple}
 \sup_x\left|\sum_{i\in I}V_i(x)\right|
 \le
 \max_{g\in\mathcal G}
 \left|\sum_{i\in I}\{g_i-\E g_i\}\right|
 +|I|\eta.
\end{equation}
Moreover,
\[
    |\mathcal G|
    \le 2|\mathcal T|
    \le e^{C_1R}.
\]
Finally, since $|I|\le m\le H$, $R\ge\log(eH)$, and $a_0>2$,
\[
    |I|\eta
    \le H e^{-a_0R}
    \le H(eH)^{-a_0}
    \le 1.
\]
Thus the deterministic bracketing error is uniformly bounded and can
be absorbed into the constants below.

We are left with bounding the random part
\[
\max_{g\in\mathcal G}
 \left|\sum_{i\in I}\{g_i-\E g_i\}\right|. 
\]
We use a finite-memory approximation for $U_{i,j}$. This means keeping
the innovations at lags $0,\ldots,L-1$ and replacing all more remote
innovations $\eta_k$ by iid copies $\eta_k^{(i)}$. The copy sequences
$(\eta_k^{(i)})_{k\in\mathbb Z}$ are mutually independent across $i$
and independent of $\mathcal A$ and the original innovation sequence.
At a fixed time $i$, we use the same copies across all
$1\le j\le p$, preserving the conditional joint distribution of
$(U_{i,1},\ldots,U_{i,p})$ given $\mathcal A$.
Write $g_i^{[L]}$ for the resulting version of $g_i$.

Conditionally on $\mathcal A$, the row $(g_i)$ is
$(L-1)$-dependent, and observations in one residue class modulo $L$
are independent.  Since the copied innovations have the same law as
the original ones, $g_i^{[L]}$ has the same conditional marginal law
as $g_i$.  Telescoping
\eqref{eq:df-localized-componentwise-dependence} over the replaced
lags yields
\[
    \|g_i-g_i^{[L]}\|_2
    \le
    CA\sum_{r\ge L}\rho^r
    \le CA\rho^L.
\]
Because $g_i-g_i^{[L]}$ is integer valued,
\[
    \PR(g_i\ne g_i^{[L]})
    \le CA^2\rho^{2L}.
\]
Consequently, by \eqref{eq:df-localized-net-size-simple} and a union
bound,
\begin{equation}
\label{eq:df-localized-coupling-simple}
 \PR\left\{
 g_i\ne g_i^{[L]}
 \text{ for some }i\le H,\ g\in\mathcal G
 \right\}
 \le Ce^{-cR}
 \le Ce^{-cy},
\end{equation}
after choosing $c_0$ sufficiently large.

It hence suffices to find a bound for 
\[
    \max_{g\in\mathcal G}
 \left|\sum_{i\in I}\{g_i^{[L]}-\E g_i\}\right|
\]
Fix an admissible interval $I$ and partition its indices by their residue modulo $L$.  There
are at most $d=L\wedge m$ nonempty colors.  If $I_c$ is one color
and $n_c:=|I_c|$, then
\[
    \sum_cn_c=|I|\le m,
\]
and the variables
\[
    (g_i^{[L]}-\E g_i^{[L]})_{i\in I_c}
\]
are independent, uniformly bounded, and have $L^2$ norm at most
$2\sigma$.

The usual Hoeffding and Bernstein inequalities therefore give,
with probability at least $1-2e^{-KR}$,
\begin{align*}
 \left|\sum_{i\in I_c}
       \{g_i^{[L]}-\E g_i^{[L]}\}\right|
 &\le C\sqrt{n_cR},\\
 \left|\sum_{i\in I_c}
       \{g_i^{[L]}-\E g_i^{[L]}\}\right|
 &\le C\{\sigma\sqrt{n_cR}+R\},
\end{align*}
where $K$ can be made arbitrarily large by increasing $C$.

There are at most $H^2$ admissible intervals, at most $L$ colors,
and $|\mathcal G|\leq \exp(C_1R)$.  Since
$R\ge y+\log(eH)$, a union bound shows that both displays hold
simultaneously for all intervals, colors and $g \in \mathcal G$ outside an
event of probability at most $Ce^{-cy}$.

Finally,
\[
    \sum_c\sqrt{n_c}
    \le
    \sqrt{d\sum_cn_c}
    \le
    \sqrt{dm}.
\]
Summing the color bounds in the same way gives
\[
    C\sqrt{dmR}
\]
from Hoeffding and
\[
    C\{\sigma\sqrt{dmR}+dR\}
\]
from Bernstein.  Combining these estimates with
\eqref{eq:df-localized-bracket-simple} and
\eqref{eq:df-localized-coupling-simple} proves
\eqref{eq:df-localized-hoeffding} and
\eqref{eq:df-localized-bernstein}.
\end{proof}

\begin{corollary}
\label{cor:df-localized-weighted}
For each finite update endpoint $R_{a,N}$, let
$V_{a,v,N}(x)$, $v\ge1$, be a row which, conditionally on a sigma-field
$\mathcal A_{a,N}$, satisfies Lemma~\ref{lem:df-localized-scan} with parameters
$\sigma_{a,N}$ and $A_{a,N}$ and with a common geometric rate
$\rho\in(0,1)$. Assume that, for a fixed $K_0<\infty$,
\begin{equation}
\label{eq:df-scheduled-row-growth}
 \log(eA_{a,N}/\sigma_{a,N})
 \le K_0\log(eR_{a,N})
 \qquad\text{for every finite }R_{a,N},
\end{equation}
and
\begin{equation}
\label{eq:df-scheduled-row-radius}
 \sup_{a:R_{a,N}<\infty}\sigma_{a,N}\log N
 \longrightarrow0.
\end{equation}
For $2\le u\le R_{a+1,N}-R_{a,N}$ and $1\le\ell\le u/2$, define
\begin{equation}
\label{eq:df-scheduled-row-functional}
 \mathcal V_{a,N}(u,\ell)
 :=w_{F,N}(R_{a,N}+u,\ell)
 \left\{
 \left\|\sum_{v=u-\ell+1}^{u}V_{a,v,N}\right\|_\infty
 +\left\|\sum_{v=1}^{\ell}V_{a,v,N}\right\|_\infty
 \right\}.
\end{equation}
Then there is a finite constant $K_{\rm sh}$ such that
\begin{equation}
\label{eq:df-scheduled-row-short}
 \PR\left\{
 \sup_{r\ge0}\sup_{a\ge0}
 \sup_{\substack{2\le u\le R_{a+1,N}-R_{a,N}\\d_{a,N}+u\in J_r(N)}}
 \max_{\substack{1\le\ell<M_r\\\ell\le u/2}}
 \mathcal V_{a,N}(u,\ell)>K_{\rm sh}
 \right\}\longrightarrow0,
\end{equation}
and
\begin{equation}
\label{eq:df-scheduled-row-large}
 \sup_{r\ge0}\sup_{a\ge0}
 \sup_{\substack{2\le u\le R_{a+1,N}-R_{a,N}\\d_{a,N}+u\in J_r(N)}}
 \max_{M_r\le\ell\le u/2}
 \mathcal V_{a,N}(u,\ell)
 =o_{\PR}(1).
\end{equation}
The same conclusions hold if the expression in braces in
\eqref{eq:df-scheduled-row-functional} is replaced by the norm of the difference of the two block sums.
\end{corollary}

\begin{proof}
We treat the short- and large-window assertions separately. The geometry
used in both parts is the same. Write
\[
    j:=d_{a,N}+u.
\]
If $j\in J_r(N)$, then $j\le H_r$. Since $d_{a,N}\ge0$ and $u\ge1$,
this implies
\begin{equation}
\label{eq:df-scheduled-row-shell-geometry}
    d_{a,N}\le H_r,
    \qquad
    u\le H_r.
\end{equation}
Thus every update endpoint which can contribute to shell $r$ is among
those counted by Lemma~\ref{lem:df-schedule-count}, and both row
intervals
\[
    \{u-\ell+1,\ldots,u\},
    \qquad
    \{1,\ldots,\ell\}
\]
are contained in $\{1,\ldots,H_r\}$. We partition the window lengths
into dyadic classes
\[
    m/2<\ell\le m,
    \qquad m\in\{1,2,4,\ldots\}.
\]

\paragraph{Short windows.}
Choose $\gamma_1\in(\gamma,1)$. A dyadic class can contribute to the
short-window supremum in shell $r$ only if it contains some
$\ell<M_r$. Since $m<2\ell$ for every $\ell$ in the class, this gives
\[
    m<2M_r\le H_r^{\gamma_1}
\]
for all sufficiently large $N$, uniformly in $r$. In particular,
$m\le H_r/2$ for all sufficiently large $N$, so
Lemma~\ref{lem:df-localized-scan} may be applied with horizon $H_r$.

Fix $r$, a finite update endpoint with $d_{a,N}\le H_r$, and one such
dyadic class. Since
\[
    R_{a,N}=N+d_{a,N}\le N+H_r\le2H_r,
\]
assumption \eqref{eq:df-scheduled-row-growth} gives
\begin{equation}
\label{eq:df-scheduled-row-growth-shell}
    \log(eA_{a,N}/\sigma_{a,N})
    \le C\log(eH_r).
\end{equation}
Apply \eqref{eq:df-localized-hoeffding} to the first $H_r$ variables of
the conditional row with
\[
    y:=K\log(eH_r/m),
\]
where $K$ is a sufficiently large fixed constant. For this application,
set the quantities $R$ and $d$ from \eqref{eq:df-localized-RL} to
\[
    R
    :=1+y+\log(eH_r)+\log(eA_{a,N}/\sigma_{a,N}),
    \qquad
    d:=\lceil c_0R\rceil\wedge m.
\]
Because $m\le H_r^{\gamma_1}$,
\[
    \log(eH_r/m)\ge c_{\gamma_1}\log(eH_r).
\]
Together with \eqref{eq:df-scheduled-row-growth-shell}, this yields
\[
    R\le C\log(eH_r/m),
    \qquad
    d\le C\log(eH_r/m).
\]
Hence the Hoeffding threshold in
\eqref{eq:df-localized-hoeffding} is bounded by
\[
    C\sqrt{d\,m\,R}
    \le C\sqrt m\,\log(eH_r/m).
\]
Consequently, except on a conditional event of probability at most
$C\exp\{-cK\log(eH_r/m)\}$,
\begin{equation}
\label{eq:df-scheduled-row-short-block}
 \max_{\substack{I\subset\{1,\ldots,H_r\}\text{ consecutive}\\
                  m/2<|I|\le m}}
 \left\|\sum_{v\in I}V_{a,v,N}\right\|_\infty
 \le C\sqrt m\,\log(eH_r/m).
\end{equation}
The probability bound is conditional on $\mathcal A_{a,N}$, but its
right-hand side is deterministic. Taking expectations therefore gives
the same unconditional bound.

Increase $K$ so that, for some $p$ with
$p(1-\gamma_1)>2$,
\[
    C\exp\{-cK\log(eH_r/m)\}
    \le C(m/H_r)^p.
\]
We now take a union bound over the three indices which vary: the shell
$r$, the update endpoint $a$ contributing to that shell, and the
dyadic scale $m$. Thus the total failure probability is at most
\begin{align*}
 &C\sum_{r\ge0}
 \sum_{\substack{a:R_{a,N}<\infty\\ d_{a,N}\le H_r}}
 \sum_{\substack{m\le H_r^{\gamma_1}\\m\text{ dyadic}}}
 (m/H_r)^p.
\end{align*}
For each fixed $r$, Lemma~\ref{lem:df-schedule-count} gives
\[
    \#\{a:R_{a,N}<\infty,\ d_{a,N}\le H_r\}\le C2^r.
\]
Hence
\begin{align*}
 &C\sum_{r\ge0}
 \sum_{\substack{a:R_{a,N}<\infty\\ d_{a,N}\le H_r}}
 \sum_{\substack{m\le H_r^{\gamma_1}\\m\text{ dyadic}}}
 (m/H_r)^p\\
 \le & 
 C\sum_{r\ge0}2^r
 \sum_{\substack{m\le H_r^{\gamma_1}\\m\text{ dyadic}}}
 (m/H_r)^p \le
 C N^{-p(1-\gamma_1)}
 \sum_{r\ge0}2^{-r\{p(1-\gamma_1)-1\}}
 =o(1).
\end{align*}
Thus, with probability tending to one,
\eqref{eq:df-scheduled-row-short-block} holds simultaneously for every
shell, every update endpoint which can contribute to that shell, and
every relevant short-window dyadic class.

Work on this simultaneous event and fix $(r,a,u,\ell)$ appearing in
\eqref{eq:df-scheduled-row-short}. Let $m$ be the dyadic scale with
$m/2<\ell\le m$. By \eqref{eq:df-scheduled-row-shell-geometry}, both
blocks entering \eqref{eq:df-scheduled-row-functional} are admissible
intervals in \eqref{eq:df-scheduled-row-short-block}. Moreover,
$j=d_{a,N}+u\in J_r(N)$ and $\ell\le m$ imply
\[
  1+\log\!\left(1+\frac N\ell\right)
    +\log\!\left(1+\frac jN\right)
  \ge c\log(eH_r/m).
\]
Indeed, if $r=0$, then $H_0=2N$ and
\[
  1+\log\!\left(1+\frac N\ell\right)
  \ge
  1+\log\!\left(1+\frac Nm\right)
  \ge c\log(eH_0/m).
\]
If $r\ge1$, then $j>2^rN$, so
\[
  \log\!\left(1+\frac jN\right)\ge c(1+r),
\]
while $\ell\le m$ gives
\[
    \log(1+N/\ell)\ge\log(1+N/m).
\]
Since $H_r=2^{r+1}N$, these two bounds together yield the displayed
inequality. Hence \eqref{eq:df-log-comparison-3} gives
\begin{equation}
\label{eq:df-scheduled-row-short-weight}
 w_{F,N}(R_{a,N}+u,\ell)
 \le\frac{C}{\sqrt\ell\,\log(eH_r/m)}.
\end{equation}
Applying \eqref{eq:df-scheduled-row-short-block} to the two blocks in
\eqref{eq:df-scheduled-row-functional} and using $m/\ell<2$, we obtain
\[
    \mathcal V_{a,N}(u,\ell)
    \le
    \frac{C\sqrt m\,\log(eH_r/m)}
         {\sqrt\ell\,\log(eH_r/m)}
    \le C.
\]
This proves \eqref{eq:df-scheduled-row-short} for a sufficiently large
finite constant $K_{\rm sh}$.

\paragraph{Large windows.}
We now use the Bernstein bound to utilize the small conditional
radius $\sigma_{a,N}$. Fix $z\ge1$. For shell $r$, an update endpoint
$a$ with $d_{a,N}\le H_r$, and a dyadic class $m/2<\ell\le m$, apply
\eqref{eq:df-localized-bernstein} with horizon $2H_r$ and
\begin{equation}
\label{eq:df-scheduled-row-large-y}
    y:=z+K\log(eH_r/m)+d_1r,
\end{equation}
where $K$ and $d_1$ are sufficiently large fixed constants. The
parameter $z$ is kept fixed while $N\to\infty$; it will only be chosen
large after taking this limit.

For fixed $r$, $a$, and $m$, apply
\eqref{eq:df-localized-bernstein} to the first $H_r$ variables of the
row $(V_{a,v,N})_{v\ge1}$ with
\[
    y:=z+K\log(eH_r/m)+d_1r.
\]
Thus, conditionally on $\mathcal A_{a,N}$,
\begin{align*}
&\PR\Bigg\{
 \max_{\substack{I\subset\{1,\ldots,H_r\}\ {\rm consecutive}\\
                 m/2<|I|\le m}}
 \left\|\sum_{v\in I}V_{a,v,N}\right\|_\infty
 >
 C\{\sigma_{a,N}\sqrt{dmR}+dR\}
 \,\Bigg|\,\mathcal A_{a,N}
 \Bigg\}\\
&\qquad\le
 C\exp\{-c(z+K\log(eH_r/m)+d_1r)\},
\end{align*}
where $R$ and $d$ are the quantities in
\eqref{eq:df-localized-RL} for this application.

The right-hand side is deterministic. Hence, after taking expectations,
the same bound holds for the corresponding unconditional probability.
Consequently, the probability that the preceding Bernstein bound fails
for at least one shell $r$, one update endpoint $a$ with
$d_{a,N}\le H_r$, or one dyadic class $m/2<\ell\le m$ is at most
\begin{align}
\label{eq:df-scheduled-row-large-union}
 &C e^{-cz}
 \sum_{r\ge0}
 \sum_{\substack{a:R_{a,N}<\infty\\ d_{a,N}\le H_r}}
 \sum_{\substack{m\le H_r\\m\text{ dyadic}}}
 e^{-cd_1r}(m/H_r)^{cK}\notag\\
 &\qquad\le
 C e^{-cz}
 \sum_{r\ge0}2^r e^{-cd_1r}
 \sum_{\substack{m\le H_r\\m\text{ dyadic}}}
 (m/H_r)^{cK}
 \le C'e^{-cz}.
\end{align}
where the second line uses Lemma~\ref{lem:df-schedule-count}, and the
last bound follows after choosing $d_1$ sufficiently large. Hence,
outside an event of probability at most $C'e^{-cz}$, the Bernstein
bound holds simultaneously for all shells, all contributing update
endpoints, and all relevant dyadic classes.

For each such application, the quantities $R$ and $d$ in
\eqref{eq:df-localized-RL} are
\[
    R
    =
    1+y+\log(eH_r)+\log(eA_{a,N}/\sigma_{a,N}),
    \qquad
    d=\lceil c_0R\rceil\wedge m.
\]
By \eqref{eq:df-scheduled-row-growth-shell},
\eqref{eq:df-scheduled-row-large-y}, and $H_r=2^{r+1}N$,
\[
    R
    \le C\{1+z+\log N+r\}
    \le C(1+z)(1+\log N+r),
    \qquad
    d\le CR.
\]
The threshold in \eqref{eq:df-localized-bernstein} therefore satisfies
\begin{align*}
 C\{\sigma_{a,N}\sqrt{dmR}+dR\}
 &\le
 C\{\sigma_{a,N}\sqrt m\,R+R^2\}.
\end{align*}
Consequently, on the simultaneous event above, every consecutive
$I\subset\{1,\ldots,H_r\}$ with $m/2<|I|\le m$ satisfies
\begin{equation}
\label{eq:df-scheduled-row-large-block}
 \left\|\sum_{v\in I}V_{a,v,N}\right\|_\infty
 \le C\{\sigma_{a,N}\sqrt m\,R+R^2\}.
\end{equation}

We next show, for the fixed value of $z$, that both terms on the
right-hand side of \eqref{eq:df-scheduled-row-large-block} become
negligible after multiplication by the monitoring weight. Fix
$(r,a,u,\ell)$ appearing in \eqref{eq:df-scheduled-row-large}, and let
$m/2<\ell\le m$. Since $j=d_{a,N}+u\in J_r(N)$ and $\ell\le m$,
\eqref{eq:df-log-comparison-3} gives
\begin{equation}
\label{eq:df-scheduled-row-large-weight}
 w_{F,N}(R_{a,N}+u,\ell)
 \le
 \frac{C}
 {\sqrt\ell\{1+r+\log(1+N/m)\}}.
\end{equation}

Since
\[
    R\le C(1+z)(1+\log N+r)
\]
and
\[
    1+r+\log(1+N/m)\ge1+r,
\]
we have, uniformly in $r$ and $m$,
\[
 \frac{R}{1+r+\log(1+N/m)}
 \le
 C(1+z)\log(eN).
\]
Using $m/\ell<2$, the weighted contribution of the first term in
\eqref{eq:df-scheduled-row-large-block} is therefore at most
\[
    C(1+z)\sigma_{a,N}\log(eN).
\]
For every fixed $z$, this converges to zero uniformly over all update
endpoints by \eqref{eq:df-scheduled-row-radius}.

For the second term, a dyadic class contributing to the large-window
supremum satisfies
\[
    m\ge\ell\ge M_r\ge H_r^\gamma.
\]
Moreover,
\[
    R\le C(1+z)(1+\log H_r).
\]
Using \eqref{eq:df-scheduled-row-large-weight},
$m/\ell<2$, and
$1+r+\log(1+N/m)\ge1$, we obtain
\[
 w_{F,N}(R_{a,N}+u,\ell)R^2
 \le
 C(1+z)^2
 \frac{(1+\log H_r)^2}{\sqrt m}
 \le
 C(1+z)^2
 \frac{(1+\log H_r)^2}{H_r^{\gamma/2}}.
\]
For every fixed $z$,
\[
    \sup_{r\ge0}
    C(1+z)^2
    \frac{(1+\log H_r)^2}{H_r^{\gamma/2}}
    \longrightarrow0,
\]
since $H_r=2^{r+1}N\ge2N$.

It follows that, for every fixed $z\ge1$ and every $\varepsilon>0$,
there exists $N_0(z,\varepsilon)$ such that, whenever
$N\ge N_0(z,\varepsilon)$, the supremum in
\eqref{eq:df-scheduled-row-large} is at most $\varepsilon$ on the
simultaneous event whose complement is bounded in
\eqref{eq:df-scheduled-row-large-union}. Hence
\[
 \limsup_{N\to\infty}
 \PR\left\{
 \sup_{r\ge0}\sup_{a\ge0}
 \sup_{\substack{2\le u\le R_{a+1,N}-R_{a,N}\\
                  d_{a,N}+u\in J_r(N)}}
 \max_{M_r\le\ell\le u/2}
 \mathcal V_{a,N}(u,\ell)>\varepsilon
 \right\}
 \le C'e^{-cz}.
\]
This inequality holds for every fixed $z\ge1$. Let $z$ go to infinity. This proves
\eqref{eq:df-scheduled-row-large}.

Finally, if the expression in braces in
\eqref{eq:df-scheduled-row-functional} is replaced by the norm of the
difference of the two block sums, the triangle inequality bounds that
quantity by the original expression in braces. The same conclusions
therefore follow.
\end{proof}

\begin{proposition}
\label{prop:df-estimated-remainder}
Under Assumptions~\ref{ass:physical-dependence}, \ref{ass:convergence}, and
\ref{ass:df-regularity}, there is a finite constant $\tau_{est,sh}$ such that
\begin{align}
\label{eq:df-estimated-short}
&\PR\left\{
 \sup_{r\ge0}\sup_{a\ge0}
 \sup_{\substack{2\le u\le R_{a+1,N}-R_{a,N}\\d_{a,N}+u\in J_r(N)}}
 \max_{\substack{1\le\ell<M_r\\\ell\le u/2}}
 \mathcal R_{F,N}(a,u,\ell)>\tau_{est,sh}
 \right\}\longrightarrow0,\\
\label{eq:df-estimated-large}
&\sup_{r\ge0}\sup_{a\ge0}
 \sup_{\substack{2\le u\le R_{a+1,N}-R_{a,N}\\d_{a,N}+u\in J_r(N)}}
 \max_{M_r\le\ell\le u/2}
 \mathcal R_{F,N}(a,u,\ell)
 =o_{\PR}(1).
\end{align}
\end{proposition}
\begin{proof}
The proof has four parts. First, after each update we replace the past
observations up to that point, allowing us to treat the error from
estimating the residuals as a deterministic quantity. We then use the
bounds developed above to control the resulting process. Second, we
show that, sufficiently far away from the last update, this replacement
incurs only negligible error. Third, we observe that the observations
close to the update are so few in number that they do not matter.
Fourth, we combine these bounds and sum them over all update endpoints
and time shells. This yields a uniformly bounded contribution on short
windows and a vanishing contribution on large windows.

Choose
\begin{equation}
\label{eq:df-estimated-beta-lambda}
    0<\beta<b,
    \qquad
    \lambda_1>\lambda.
\end{equation}
For $r\ge1$, define
\begin{equation}
\label{eq:df-estimated-good-event-r}
 \mathcal G_r
 :=\left\{
 \|\Delta_r\|_{L^2(P_X)}\le r^{-\beta},\quad
 \|\Delta_r\|_\infty\le B_1,\quad
 \operatorname{Lip}(\Delta_r)\le r^{\lambda_1}
 \right\},
\end{equation}
where $B_1$ is a sufficiently large fixed constant, and put
\begin{equation}
\label{eq:df-estimated-uniform-good-event}
    \mathcal H_N:=\bigcap_{r\ge N}\mathcal G_r.
\end{equation}
Assumption~\ref{ass:convergence} implies
\begin{equation}
\label{eq:df-estimated-uniform-good-probability}
    \PR(\mathcal H_N)\longrightarrow1.
\end{equation}
Indeed, all three bounds in Assumption~\ref{ass:convergence} hold
almost surely eventually; $\beta<b$ absorbs the logarithmic factor in
\eqref{eq:L2-regression-rate}, and $\lambda_1>\lambda$ absorbs the
eventually finite multiplicative constant in
\eqref{eq:regression-lipschitz-envelope}.

\paragraph{Step 1: Replacing the pre-update innovations.}
Fix a finite update endpoint $r=R_{a,N}$ and let
\[
    \mathcal A_r:=\sigma(Z_1,\ldots,Z_r).
\]
Let $(\eta_j^{(a)})_{j\in\mathbb Z}$ be an iid copy of the innovation
sequence in \eqref{eq:bernoulli-shift}, independent of the original
innovations and of the copies used for the other update endpoints.
Define
\begin{equation}
\label{eq:df-estimated-innovation-replacement}
 \widetilde\eta_j^{(a,r)}
 :=\begin{cases}
 \eta_j,&j>r,\\
 \eta_j^{(a)},&j\le r.
 \end{cases}
\end{equation}
If $G=(G_\varepsilon,G_X)$ denotes the two coordinate maps in
\eqref{eq:bernoulli-shift}, put for $v\ge1$
\begin{align}
\label{eq:df-estimated-replaced-sequence}
 \varepsilon_{a,v}^{\circ}
 &:=G_\varepsilon(\widetilde\eta_{r+v}^{(a,r)},
                    \widetilde\eta_{r+v-1}^{(a,r)},\ldots),\notag\\
 X_{a,v}^{\circ}
 &:=G_X(\widetilde\eta_{r+v}^{(a,r)},
         \widetilde\eta_{r+v-1}^{(a,r)},\ldots).
\end{align}
The innovations in \eqref{eq:df-estimated-innovation-replacement} are
iid and independent of $\mathcal A_r$. Hence
$(\varepsilon_{a,v}^{\circ},X_{a,v}^{\circ})_{v\ge1}$ is independent of
$\mathcal A_r$ and has the same finite-dimensional distributions as the
original sequence starting at $1$. Replacing the innovations at times
$r,r-1,\ldots$ one at a time and summing the physical-dependence
coefficients gives, for every fixed $q>2$,
\begin{equation}
\label{eq:df-estimated-replacement-forgetting}
 \|\varepsilon_{r+v}-\varepsilon_{a,v}^{\circ}\|_q
 +\|X_{r+v}-X_{a,v}^{\circ}\|_q
 \le C_q\rho^v.
\end{equation}

We now analyze the error incured by this replacement with the help of
Corollary \ref{cor:df-localized-weighted}. To that end define
\begin{align}
\label{eq:df-estimated-D-replaced}
 D_{a,v}^{\circ}(x)
 &:={\ind}\{\varepsilon_{a,v}^{\circ}
              -\Delta_r(X_{a,v}^{\circ})\le x\}
   -{\ind}\{\varepsilon_{a,v}^{\circ}\le x\},\\
\label{eq:df-estimated-D-mean}
 \mu_r(x)
 &:=\E[D_{a,1}^{\circ}(x)\mid\mathcal A_r],\\
\label{eq:df-estimated-D-centered}
 \overline D_{a,v}^{\circ}(x)
 &:=D_{a,v}^{\circ}(x)-\mu_r(x).
\end{align}
The conditional distribution of
$(\varepsilon_{a,v}^{\circ},X_{a,v}^{\circ})$ does not depend on $v$.
Therefore the conditional mean $\mu_r$ cancels between the two blocks:
for every $u\ge2$ and $1\le\ell\le u/2$,
\begin{equation}
\label{eq:df-estimated-exact-cancellation}
 \sum_{v=u-\ell+1}^{u}D_{a,v}^{\circ}
 -\sum_{v=1}^{\ell}D_{a,v}^{\circ}
 =
 \sum_{v=u-\ell+1}^{u}\overline D_{a,v}^{\circ}
 -\sum_{v=1}^{\ell}\overline D_{a,v}^{\circ}.
\end{equation}

We now verify explicitly that the row
\[
    V_{a,v,N}(x):=\overline D_{a,v}^{\circ}(x)
\]
satisfies the hypotheses of Lemma~\ref{lem:df-localized-scan} which are
needed for the application of Corollary \ref{cor:df-localized-weighted}.
In line with the notation therein we define
\[
 U_{a,v,1}^{\circ}
 :=\varepsilon_{a,v}^{\circ}-\Delta_r(X_{a,v}^{\circ}),
 \qquad
 U_{a,v,2}^{\circ}
 :=\varepsilon_{a,v}^{\circ}.
\]
Since their conditional distributions do not depend on $v$,
\begin{align*}
 \overline D_{a,v}^{\circ}(x)
 &=
 \left[
   \ind\{U_{a,v,1}^{\circ}\le x\}
   -\PR(U_{a,v,1}^{\circ}\le x\mid\mathcal A_r)
 \right]\\
 &\quad-
 \left[
   \ind\{U_{a,v,2}^{\circ}\le x\}
   -\PR(U_{a,v,2}^{\circ}\le x\mid\mathcal A_r)
 \right].
\end{align*}
Thus \eqref{eq:df-localized-nested-representation} holds with two
half-line components and coefficients $1$ and $-1$.

On $\mathcal G_r$, Assumption~\ref{ass:df-regularity} gives, uniformly
in $x$,
\[
 \E[|D_{a,v}^{\circ}(x)|\mid\mathcal A_r]
 \le M\E[|\Delta_r(X_{a,v}^{\circ})|\mid\mathcal A_r]
 \le Mr^{-\beta}.
\]
Since an indicator difference takes values in $\{-1,0,1\}$,
\begin{equation}
\label{eq:df-estimated-replaced-radius}
 \sup_{v,x}
 \|\overline D_{a,v}^{\circ}(x)\|_{2\mid\mathcal A_r}
 \le Cr^{-\beta/2}.
\end{equation}
This verifies the conditional $L^2$-radius condition
\eqref{eq:df-localized-radius}.

For the componentwise physical-dependence condition, replacement of
the innovation at lag $j$ gives, on $\mathcal G_r$,
\[
 \max_{h=1,2}
 \|U_{a,v,h}^{\circ}-(U_{a,v,h}^{\circ})^{(j)}\|_q
 \le C(1+r^{\lambda_1})\rho^j.
\]
The conditional densities of the two scalar variables are bounded
uniformly. Lemma~\ref{lem:df-indicator-smoothing}, with
$\kappa=q/[2(q+1)]$, therefore gives a fixed $\rho_1\in(0,1)$ such that
\begin{equation}
\label{eq:df-estimated-replaced-pd}
 \max_{h=1,2}\sup_x
 \left\|
 \ind\{U_{a,v,h}^{\circ}\le x\}
 -\ind\{(U_{a,v,h}^{\circ})^{(j)}\le x\}
 \right\|_{2\mid\mathcal A_r}
 \le C(1+r^{\lambda_1})^\kappa\rho_1^j.
\end{equation}
Thus \eqref{eq:df-localized-componentwise-dependence} holds, and for
this application of Corollary~\ref{cor:df-localized-weighted} we may take
\[
    \sigma_{a,N}=Cr^{-\beta/2},
    \qquad
    A_{a,N}=C(1+r^{\lambda_1})^\kappa.
\]
These choices satisfy \eqref{eq:df-scheduled-row-growth}. Moreover,
since $r=R_{a,N}\ge N$,
\[
 \sup_a\sigma_{a,N}\log N
 \le CN^{-\beta/2}\log N\longrightarrow0,
\]
so \eqref{eq:df-scheduled-row-radius} also holds.

Corollary~\ref{cor:df-localized-weighted}, together with
\eqref{eq:df-estimated-exact-cancellation}, therefore controls the
two-block contrast formed from $D_{a,v}^{\circ}$. More precisely, by \eqref{eq:df-scheduled-row-short} and
$\PR(\mathcal H_N)\to1$, with probability tending to one,
$\mathcal H_N$,
\begin{equation}
\label{eq:df-estimated-replaced-short}
 \sup_{s\ge0}\sup_{a\ge0}
 \sup_{\substack{2\le u\le R_{a+1,N}-R_{a,N}\\
                  d_{a,N}+u\in J_s(N)}}
 \max_{\substack{1\le\ell<M_s\\\ell\le u/2}}
 w_{F,N}(R_{a,N}+u,\ell)
 \left\|
 \sum_{v=u-\ell+1}^{u}D_{a,v}^{\circ}
 -\sum_{v=1}^{\ell}D_{a,v}^{\circ}
 \right\|_\infty
  \leq K_{sh},
\end{equation}
whereas
\begin{equation}
\label{eq:df-estimated-replaced-large}
 \sup_{s\ge0}\sup_{a\ge0}
 \sup_{\substack{2\le u\le R_{a+1,N}-R_{a,N}\\
                  d_{a,N}+u\in J_s(N)}}
 \max_{M_s\le\ell\le u/2}
 w_{F,N}(R_{a,N}+u,\ell)
 \left\|
 \sum_{v=u-\ell+1}^{u}D_{a,v}^{\circ}
 -\sum_{v=1}^{\ell}D_{a,v}^{\circ}
 \right\|_\infty
 =o_{\PR}(1).
\end{equation}

\paragraph{Step 2: Difference between the actual and innovation-replaced rows away from the update endpoint.}
Define
\begin{equation}
\label{eq:df-estimated-E}
    E_{a,v}:=D_{a,v}-D_{a,v}^{\circ}.
\end{equation}
We will again use Corollary \ref{cor:df-localized-weighted} to control
this quantity - more precisely we first upper bound $E_{a,v}$ by a
different process to which we apply the corollary.

On $\mathcal H_N$, define
\[
 U_{a,v,1}:=\varepsilon_{r+v}-\Delta_r(X_{r+v}),
 \qquad
 U_{a,v,2}:=\varepsilon_{r+v}.
\]
Equation~\eqref{eq:df-estimated-replacement-forgetting} and the
Lipschitz bound on $\Delta_r$ imply
\begin{equation}
\label{eq:df-estimated-U-coupling}
 \max_{h=1,2}
 \|U_{a,v,h}-U_{a,v,h}^{\circ}\|_q
 \le C(1+r^{\lambda_1})\rho^v.
\end{equation}
Choose $A_0$ sufficiently large and set
\begin{equation}
\label{eq:df-estimated-boundary}
 \delta_{a,v}:=(1+r^{\lambda_1})\rho^{v/2},
 \qquad
 b_r:=\lceil A_0\log(er)\rceil.
\end{equation}
Increase $A_0$ so that
\begin{equation}
\label{eq:df-estimated-delta-sum}
 \sup_{v>b_r}\delta_{a,v}
 +\sum_{v>b_r}\delta_{a,v}
 \le Cr^{-10}.
\end{equation}
Markov's inequality and \eqref{eq:df-estimated-U-coupling} give
\begin{align}
\label{eq:df-estimated-uniform-value-coupling}
&\PR\left\{
 |U_{a,v,h}-U_{a,v,h}^{\circ}|>\delta_{a,v}
 \text{ for some finite }R_{a,N},\ v>b_{R_{a,N}},\ h=1,2,
 \ \mathcal H_N
 \right\}\notag\\
&\qquad\le
 C\sum_{a\ge0}\sum_{v>b_{R_{a,N}}}\rho^{qv/2}
 \le C\sum_{a\ge0}R_{a,N}^{-10}.
\end{align}
By \eqref{eq:df-update-spacing}, $R_{a,N}\ge N(1+c_Ra)$, and hence
\begin{equation}
\label{eq:df-estimated-update-sum}
 \sum_{a\ge0}R_{a,N}^{-10}
 \le N^{-10}\sum_{a\ge0}(1+c_Ra)^{-10}
 =O(N^{-10}).
\end{equation}
Thus the event in
\eqref{eq:df-estimated-uniform-value-coupling} has probability $o(1)$.

On the complement of that event, for $v>b_r$, a change in either of
the two indicators defining $D_{a,v}$ can occur only if the
corresponding replaced variable lies within $\delta_{a,v}$ of the
threshold $x$. Hence
\begin{equation}
\label{eq:df-estimated-band-domination}
 |E_{a,v}(x)|
 \le
 \mathcal B_{a,v}(x)
 :=
 \sum_{h=1}^{2}
 \ind\{x-\delta_{a,v}<U_{a,v,h}^{\circ}\le x+\delta_{a,v}\}.
\end{equation}
Set $\mathcal B_{a,v}=0$ for $v\le b_r$, and define
\[
 \beta_{a,v}(x)
 :=\E[\mathcal B_{a,v}(x)\mid\mathcal A_r],
 \qquad
 \overline{\mathcal B}_{a,v}(x)
 :=\mathcal B_{a,v}(x)-\beta_{a,v}(x).
\]
The bounded conditional densities of $U_{a,v,1}^{\circ}$ and
$U_{a,v,2}^{\circ}$ give
\begin{equation}
\label{eq:df-estimated-band-mean}
    \sup_x\beta_{a,v}(x)\le C\delta_{a,v},
    \qquad v>b_r.
\end{equation}
Together with \eqref{eq:df-estimated-delta-sum}, this yields
\begin{equation}
\label{eq:df-estimated-band-radius}
 \sup_{v,x}
 \|\overline{\mathcal B}_{a,v}(x)\|_{2\mid\mathcal A_r}
 \le Cr^{-5}.
\end{equation}

We now verify explicitly that $\|\overline{\mathcal B}_{a,v}(x)\|$
has the form required by Lemma~\ref{lem:df-localized-scan}. For
$v>b_r$,
\begin{align*}
 \mathcal B_{a,v}(x)
 &=
 \sum_{h=1}^{2}
 \left[
   \ind\{U_{a,v,h}^{\circ}-\delta_{a,v}\le x\}
   -
   \ind\{U_{a,v,h}^{\circ}+\delta_{a,v}\le x\}
 \right],
\end{align*}
because
\[
 \ind\{U-\delta\le x\}-\ind\{U+\delta\le x\}
 =
 \ind\{x-\delta<U\le x+\delta\}.
\]
Therefore
\begin{align}
\label{eq:df-estimated-band-halfline}
 \overline{\mathcal B}_{a,v}(x)
 &=
 \sum_{h=1}^{2}
 \Big[
   \ind\{U_{a,v,h}^{\circ}-\delta_{a,v}\le x\}
   -
   \PR(U_{a,v,h}^{\circ}-\delta_{a,v}\le x
       \mid\mathcal A_r)
 \Big]\notag\\
 &\quad-
 \sum_{h=1}^{2}
 \Big[
   \ind\{U_{a,v,h}^{\circ}+\delta_{a,v}\le x\}
   -
   \PR(U_{a,v,h}^{\circ}+\delta_{a,v}\le x
       \mid\mathcal A_r)
 \Big].
\end{align}
Thus, for $v>b_r$, $\overline{\mathcal B}_{a,v}$ is exactly a sum of
four centered half-line indicators, with coefficients
$1,1,-1,-1$, as in \eqref{eq:df-localized-nested-representation}.
For $v\le b_r$ the row is identically zero, so the two positive and
negative pairs may simply be taken equal.

It remains to check the componentwise physical-dependence condition in
Lemma~\ref{lem:df-localized-scan}. Since $\delta_{a,v}$ is deterministic
once the update endpoint is fixed, adding or subtracting
$\delta_{a,v}$ does not affect the coupling distance. Hence
\eqref{eq:df-estimated-replaced-pd} gives, for either sign,
\[
 \max_{h=1,2}\sup_x
 \left\|
 \ind\{U_{a,v,h}^{\circ}\pm\delta_{a,v}\le x\}
 -
 \ind\{(U_{a,v,h}^{\circ})^{(j)}
             \pm\delta_{a,v}\le x\}
 \right\|_{2\mid\mathcal A_r}
 \le
 C(1+r^{\lambda_1})^\kappa\rho_1^j.
\]
Thus the four components in
\eqref{eq:df-estimated-band-halfline} satisfy
\eqref{eq:df-localized-componentwise-dependence} with the same
dependence prefactor as in Step~1. Together with
\eqref{eq:df-estimated-band-radius},
\[
 \log\!\left(
 e\,C(1+r^{\lambda_1})^\kappa/(Cr^{-5})
 \right)
 \le C\log(er),
 \qquad
 r^{-5}\log N\le N^{-5}\log N\longrightarrow0,
\]
uniformly over $r=R_{a,N}\ge N$. Hence the hypotheses
\eqref{eq:df-scheduled-row-growth} and
\eqref{eq:df-scheduled-row-radius} of
Corollary~\ref{cor:df-localized-weighted} hold for the centered band
row. The corollary therefore controls
\[
 w_{F,N}(R_{a,N}+u,\ell)
 \left\{
 \left\|
 \sum_{v=u-\ell+1}^{u}\overline{\mathcal B}_{a,v}
 \right\|_\infty
 +
 \left\|
 \sum_{v=1}^{\ell}\overline{\mathcal B}_{a,v}
 \right\|_\infty
 \right\}
\]
by a finite constant on the short-window region and by
$o_{\PR}(1)$ on the large-window region, uniformly over all update
endpoints and global shells.

We finally transfer this bound from the band process to $E_{a,v}$.
On the complement of the event in
\eqref{eq:df-estimated-uniform-value-coupling},
\eqref{eq:df-estimated-band-domination} and
$\mathcal B_{a,v}
=\overline{\mathcal B}_{a,v}+\beta_{a,v}$ give, for every admissible
$u,\ell$,
\begin{align}
\label{eq:df-estimated-away-bound}
& w_{F,N}(R_{a,N}+u,\ell)
 \left\|
 \sum_{v=u-\ell+1}^{u}
 E_{a,v}\ind\{v>b_r\}
 -
 \sum_{v=1}^{\ell}
 E_{a,v}\ind\{v>b_r\}
 \right\|_\infty
 \notag\\
&\quad\le
 w_{F,N}(R_{a,N}+u,\ell)
 \left\{
 \left\|
 \sum_{v=u-\ell+1}^{u}
 \overline{\mathcal B}_{a,v}
 \right\|_\infty
 +
 \left\|
 \sum_{v=1}^{\ell}
 \overline{\mathcal B}_{a,v}
 \right\|_\infty
 \right\}
 \notag\\
&\qquad+
 2w_{F,N}(R_{a,N}+u,\ell)
 \sum_{v>b_r}\sup_x\beta_{a,v}(x).
\end{align}
The last term satisfies
\[
 2w_{F,N}(R_{a,N}+u,\ell)
 \sum_{v>b_r}\sup_x\beta_{a,v}(x)
 \le Cr^{-10}
\]
by \eqref{eq:df-estimated-band-mean},
\eqref{eq:df-estimated-delta-sum}, and
$w_{F,N}\le(2\log C)^{-1}$.

Since the event in
\eqref{eq:df-estimated-uniform-value-coupling} has probability $o(1)$
by \eqref{eq:df-estimated-update-sum}, the left-hand side of
\eqref{eq:df-estimated-away-bound} is uniformly bounded by a finite
constant with probability tending to one on the short-window region in
\eqref{eq:df-estimated-short}, and is $o_{\PR}(1)$ on the large-window
region in \eqref{eq:df-estimated-large}.

\paragraph{Step 3: The first $b_r$ observations after the update.}
For $v\le b_r$, $|E_{a,v}(x)|\le2$. Consequently, for every admissible
$u,\ell$,
\begin{equation}
\label{eq:df-estimated-boundary-numerator}
 \left\|
 \sum_{v=u-\ell+1}^{u}E_{a,v}\ind\{v\le b_r\}
 -\sum_{v=1}^{\ell}E_{a,v}\ind\{v\le b_r\}
 \right\|_\infty
 \le4\min\{\ell,b_r\}.
\end{equation}
It remains to show that the right-hand side is negligible after
weighting. Write $b=b_r$ and recall that $r=R_{a,N}$ and
$d_{a,N}=r-N$. Since $d_{a,N}+u\ge d_{a,N}$,
\eqref{eq:df-log-comparison-3} gives
\begin{equation}
\label{eq:df-estimated-boundary-weight-basic}
 w_{F,N}(R_{a,N}+u,\ell)
 \le
 \frac{C}
 {\sqrt\ell\{1+\log(1+N/\ell)+\log(r/N)\}}.
\end{equation}

The bound in \eqref{eq:df-estimated-boundary-weight-basic} is largest,
after multiplication by $\min\{\ell,b\}$, at $\ell=b$. Indeed, for
$\ell\le b$,
\[
 \frac{\sqrt\ell}
 {1+\log(1+N/\ell)+\log(r/N)}
 \le
 \frac{\sqrt b}
 {1+\log(1+N/b)+\log(r/N)}.
\]
For $\ell>b$, the function
\[
 x\longmapsto
 \sqrt x\{1+\log(1+N/x)+\log(r/N)\}
\]
is increasing on $(0,\infty)$. Therefore
\begin{equation}
\label{eq:df-estimated-boundary-weight-bN}
 \min\{\ell,b\}w_{F,N}(R_{a,N}+u,\ell)
 \le
 \frac{C\sqrt b}
 {1+\log(1+N/b)+\log(r/N)}.
\end{equation}

Since $b_r=O(\log r)$, the right-hand side tends to zero uniformly in
$r\ge N$. Indeed, if $N\le r\le N^2$, then $b_r\le C\log N$ and
\[
 \log(1+N/b_r)\ge c\log N,
\]
so \eqref{eq:df-estimated-boundary-weight-bN} is
$O((\log N)^{-1/2})$. If $r>N^2$, then
\[
 \log(r/N)\ge \frac12\log r,
\]
and hence the same bound is
\[
 O((\log r)^{-1/2})
 =O((\log N)^{-1/2}).
\]
Thus
\begin{equation}
\label{eq:df-estimated-boundary-vanishes}
 \sup_{a\ge0}
 \sup_{2\le u\le R_{a+1,N}-R_{a,N}}
 \max_{1\le\ell\le u/2}
 4\min\{\ell,b_{R_{a,N}}\}
 w_{F,N}(R_{a,N}+u,\ell)
 =o(1).
\end{equation}

Combining \eqref{eq:df-estimated-boundary-numerator} and
\eqref{eq:df-estimated-boundary-vanishes}, the actual contribution of
the first $b_{R_{a,N}}$ observations satisfies
\begin{align}
\label{eq:df-estimated-boundary-contrast-vanishes}
&\sup_{a\ge0}
 \sup_{2\le u\le R_{a+1,N}-R_{a,N}}
 \max_{1\le\ell\le u/2}
 w_{F,N}(R_{a,N}+u,\ell)\notag\\
&\qquad\times
 \left\|
 \sum_{v=u-\ell+1}^{u}
 E_{a,v}\ind\{v\le b_{R_{a,N}}\}
 -
 \sum_{v=1}^{\ell}
 E_{a,v}\ind\{v\le b_{R_{a,N}}\}
 \right\|_\infty
 =o(1).
\end{align}

\paragraph{Step 4: Assembly.}
By \eqref{eq:df-estimated-E} and \eqref{eq:df-estimated-boundary},
\[
 D_{a,v}
 =
 D_{a,v}^{\circ}
 +E_{a,v}\ind\{v>b_{R_{a,N}}\}
 +E_{a,v}\ind\{v\le b_{R_{a,N}}\}.
\]
Hence \eqref{eq:df-remainder-window} and the triangle inequality reduce
the desired bounds to the three corresponding weighted two-block
contrasts. The first is at most $K_{\rm sh}$ on short windows with probability
tending to one by \eqref{eq:df-estimated-replaced-short}, and is
$o_{\PR}(1)$ on large windows by \eqref{eq:df-estimated-replaced-large}.. For the second,
\eqref{eq:df-estimated-away-bound}, together with
\eqref{eq:df-estimated-band-mean},
\eqref{eq:df-estimated-delta-sum}, and
\eqref{eq:df-estimated-uniform-value-coupling}--\eqref{eq:df-estimated-update-sum}, gives the same two bounds. The
third is $o(1)$ uniformly by
\eqref{eq:df-estimated-boundary-contrast-vanishes}.

Thus, on $\mathcal H_N$, these bounds give
\eqref{eq:df-estimated-short} for a sufficiently large finite
$\tau_{est,sh}$ and give \eqref{eq:df-estimated-large}. Finally,
\eqref{eq:df-estimated-uniform-good-probability} removes the
restriction to $\mathcal H_N$ and completes the proof.
\end{proof}

\section{Almost sure convergence of neural network estimators under physical dependence}
In the following, we first provide the overall proof of Theorem \ref{thm:nn-physical-dependence} and then state and proof the lemmas used within the proof.

\begin{proof}[Proof of Theorem~3.6]
Set
\[
\epsilon_n:=n^{-b_*}(\log n)^{4b_*}.
\]
and
\[
 H_n(\delta):=\log N\!\left(
   \delta,\mathcal F_n^{(\lambda)},
   \|\cdot\|_{\infty,[0,1]^p}
 \right).
\]
Fix $A>1$. Proposition \ref{prop:dependent-oracle} with $\mathcal G_n = \mathcal F_n^{(\lambda)}$ decomposes the excess risk bound in an approximation term, a complexity term and a remainder which accounts for the physical dependencies of the input data and yields, with probability at
least $1-C_A n^{-A}$,
\begin{equation}\label{eq:thm36-oracle}
 \begin{aligned}
 \|\widehat f_{1:n}-f\|_{L^2(P_X)}^2
 \le C_A\Bigg[
 &\inf_{h\in\mathcal F_n^{(\lambda)}}
      \|h-f\|_{L^2(P_X)}^2\\
 &+\frac{(\log n)^2}{n}
   \bigl\{H_n(n^{-3}/2)+(A+4)\log n\bigr\}
   +n^{-2}\Bigg].
 \end{aligned}
\end{equation}
The entropy bound $H_n(\delta)$ of the network class $\mathcal{F}_n^{(\lambda)}$ provided in Lemma~\ref{lem:nn-entropy} gives
\[
 H_n(n^{-3}/2)
 \le C N_n^2L_n(\log n)^2.
\]
Using the architecture choice in \eqref{eq:nn-architecture}, we obtain
\[
 \frac{N_n^2L_n(\log n)^4}{n}
 \asymp n^{-2b_*}(\log n)^{8b_*}
 =\epsilon_n^2.
\]
Moreover, $0<b_*<1/2$ implies
\[
 \frac{(\log n)^3}{n}+n^{-2}=o(\epsilon_n^2).
\]
Consequently, the complexity term and the remainder in
\eqref{eq:thm36-oracle} are $O(\epsilon_n^2)$.

\medskip 

Our network architecture fulfills the architectural requirements of Proposition~\ref{prop:nn-composite-approx}.
Since $\lambda>\lambda_{\mathrm{NL}}$, we have
$Cn^{\lambda_{\mathrm{NL}}}\le n^\lambda$ eventually. 
In turn, there exists a network $f_n^\circ \in \mathcal{F}_n^{(\lambda)}$ 
\[
 \|f_n^\circ-f\|_{\infty,\mathcal M}\le C\epsilon_n,
 \qquad
 \operatorname{Lip}_{[0,1]^p}(f_n^\circ)
 \le Cn^{\lambda_{\mathrm{NL}}}
\]
for all sufficiently large $n$ and
\[
 \inf_{h\in\mathcal F_n^{(\lambda)}}\|h-f\|_{L^2(P_X)}^2
 \le \|f_n^\circ-f\|_{L^2(P_X)}^2
 \le \|f_n^\circ-f\|_{\infty,\mathcal M}^2
 \le C\epsilon_n^2.
\]

\medskip
Combining the two bounds in \eqref{eq:thm36-oracle} and enlarging
$C_A$ if necessary gives, for all sufficiently large $n$,
\[
 \mathbb P\!\left(
   \|\widehat f_{1:n}-f\|_{L^2(P_X)}^2>C_A\epsilon_n^2
 \right)\le C_A n^{-A}.
\]
Since $A>1$, these probabilities are summable. The first
Borel--Cantelli lemma therefore yields
\[
 \|\widehat f_{1:n}-f\|_{L^2(P_X)}^2
 =O_{\mathrm{a.s.}}(\epsilon_n^2).
\]
Taking square roots proves
\[
 \|\widehat f_{1:n}-f\|_{L^2(P_X)}
 =O_{\mathrm{a.s.}}\!\left(n^{-b_*}(\log n)^{4b_*}\right).
\]
\end{proof}

\subsection{Oracle inequality of empirical risk minimizers under dependendet data}
\label{sec:stoch-bound}
The proof of Theorem \ref{thm:nn-physical-dependence} is based on the following oracle inequality which decomposes the excess risk bound in an approximation error and a stochastic error.

\begin{proposition}
\label{prop:dependent-oracle}
Let $\widehat f_{1:n}$ be a measurable empirical risk minimizer over function class
$\mathcal G_n$, and define
\[
 H_n(\delta):=\log N\!\left(
   \delta,\mathcal G_n,\|\cdot\|_{\infty,[0,1]^p}
 \right).
\]
For every fixed $A>0$, there exists $C_A<\infty$ such that, for all
sufficiently large $n$, with probability at least $1-C_A n^{-A}$,
\begin{equation}\label{eq:dependent-oracle}
 \begin{aligned}
 \|\widehat f_{1:n}-f\|_{L^2(P_X)}^2
 \le C_A\Bigg[
 &\inf_{h\in\mathcal F_n^{(\lambda)}}\|h-f\|_{L^2(P_X)}^2\\
 &+\frac{(\log n)^2}{n}
   \bigl\{H_n(n^{-3}/2)+(A+4)\log n\bigr\}+n^{-2}
 \Bigg].
 \end{aligned}
\end{equation}
\end{proposition}

The proof relies on two auxiliary results. In Lemma \ref{lem:finite-memory}, we first approximate the physically dependent observations by variables with independent subsequences. Lemma \ref{lem:uniform-excess-risk} then establishs a uniform bound for the empirical excess risk and combines
it with empirical risk minimization.

\begin{lemma}
\label{lem:finite-memory}
Fix $A,D>0$. Let $(\epsilon_t, X_t)$ fulfill Assumption \ref{ass:physical-dependence}. There exists $c_0>0$ such that, with
$k_n:=\lceil c_0\log n\rceil$, one can construct, on an enlarged
probability space, pairs
$\{(\varepsilon_t^{[k_n]},X_t^{[k_n]}):1\le t\le n\}$ satisfying:
\begin{enumerate}[label=(\roman*),leftmargin=2em,itemsep=4pt]
\item Each $(\varepsilon_t^{[k_n]},X_t^{[k_n]})$ has the same
distribution as $(\varepsilon_t,X_t)$.
\item For any indices $t_1<\cdots<t_m$ with
$t_{j+1}-t_j\ge k_n$, the corresponding approximating pairs are
mutually independent.
\item For all sufficiently large $n$,
\begin{equation}\label{eq:sample-coupling}
 \mathbb P\!\left(
  \max_{1\le t\le n}
  \left\{\|X_t-X_t^{[k_n]}\|_2
            +|\varepsilon_t-\varepsilon_t^{[k_n]}|\right\}
  >n^{-D}
 \right)\le Cn^{-A}.
\end{equation}
\end{enumerate}
\end{lemma}

\begin{proof}
For each $t$, retain the innovations
$\eta_t,\ldots,\eta_{t-k_n+1}$ and replace all earlier innovations
by an independent copy. Use mutually independent copied tails for
different $t$, independent also of the entire original innovation
sequence. Applying the Bernoulli-shift map $G$ to this modified
sequence defines $(\varepsilon_t^{[k_n]},X_t^{[k_n]})$.

The modified innovation sequence has the same distribution as the
original one, which proves (i). For indices separated by at least
$k_n$, the retained blocks are disjoint and the copied tails are
mutually independent. This proves (ii).

Replacing the earlier innovations one at a time and using the
physical-dependence bound gives
\begin{equation}\label{eq:coupling-mean}
 \mathbb E\!\left[
   \|X_t-X_t^{[k_n]}\|_2
   +|\varepsilon_t-\varepsilon_t^{[k_n]}|
 \right]
 \le C\sum_{j\ge k_n}\delta_{\Psi_2}(j)
 \le C\rho^{k_n}.
\end{equation}
For completeness, the passage to infinitely many replacements is
justified by approximating $G$ in $L^1$ by functions of finitely many
innovations. The finite and complete replacements eventually agree
on each such approximation. Hence the pairs obtained by finite
replacement converge in $L^1$ to the pair obtained by replacing the
entire earlier tail.

Markov's inequality and a union bound now yield
\[
 \mathbb P\!\left(
  \max_{1\le t\le n}
  \left\{\|X_t-X_t^{[k_n]}\|_2
          +|\varepsilon_t-\varepsilon_t^{[k_n]}|\right\}
  >n^{-D}
 \right)
 \le Cn^{D+1}\rho^{k_n}.
\]
Choosing $c_0\log(1/\rho)\ge A+D+1$ proves (iii).
\end{proof}

The output and Lipschitz constraints imply, for every
$h\in\mathcal F_n^{(\lambda)}$,
\begin{equation}\label{eq:uniform-network-bounds}
 \|h-f\|_{\infty,\mathcal M}\le B_{\mathrm{out}}+B_f,
 \qquad
 \mathrm{Lip}_{\mathcal M}(h-f)
 \le n^\lambda+\Lambda_0\le Cn^\lambda.
\end{equation}
These bounds turn the observation-level approximation into a bound
that holds simultaneously over the network class.

For the following lemma, let $R$ denote the population counterpart of the empirical risk $R_n$:
\[
 R_n(h):=\frac{1}{n}\sum_{t=1}^n\{Y_t-h(X_t)\}^2,
 \qquad
 R(h):=\mathbb{E}\bigl[\{Y-h(X)\}^2\bigr].
\]
Note that, under $H_0$, the regression model and
$\mathbb{E}[\varepsilon_t\mid X_t]=0$ imply
\[
 R(h)-R(f)=\|h-f\|_{L^2(P_X)}^2.
\]

\begin{lemma}
\label{lem:uniform-excess-risk}
For every fixed $A>0$, there exists $C_A<\infty$ such that, for all
sufficiently large $n$, with probability at least $1-C_A n^{-A}$,
simultaneously for every $h\in\mathcal F_n^{(\lambda)}$,
\begin{equation}\label{eq:uniform-excess-risk}
 \begin{aligned}
 \bigl|(R_n-R)(h)-(R_n-R)(f)\bigr|
 &\le \frac14\|h-f\|_{L^2(P_X)}^2\\
 &\quad+C_A\left[
   \frac{(\log n)^2}{n}
   \bigl\{H_n(n^{-3}/2)+(A+4)\log n\bigr\}+n^{-2}
 \right].
 \end{aligned}
\end{equation}
\end{lemma}

\begin{proof}
Expanding the empirical excess risk gives
\begin{equation}\label{eq:excess-risk-expansion}
 \begin{aligned}
 (R_n-R)(h)-(R_n-R)(f)
 &=\frac1n\sum_{t=1}^n\{h(X_t)-f(X_t)\}^2
       -\|h-f\|_{L^2(P_X)}^2\\
 &\quad-\frac2n\sum_{t=1}^n
       \varepsilon_t\{h(X_t)-f(X_t)\}.
 \end{aligned}
\end{equation}
We bound the quadratic and multiplier terms on a finite covering
set, and then extend the result to the full class.

\paragraph{1. A finite covering set.}
Choose one class member from each nonempty covering ball of radius
$n^{-3}/2$. The resulting set
$\mathcal H_n\subset\mathcal F_n^{(\lambda)}$ satisfies
\begin{equation}\label{eq:internal-net}
 \log|\mathcal H_n|\le H_n(n^{-3}/2),
 \qquad
 \sup_{h\in\mathcal F_n^{(\lambda)}}
 \min_{h^\circ\in\mathcal H_n}
 \|h-h^\circ\|_{\infty,[0,1]^p}\le n^{-3}.
\end{equation}
For this proof, put
\[
 u_n:=H_n(n^{-3}/2)+(A+4)\log n.
\]

\paragraph{2. Approximating the sample.}
Apply Lemma~\ref{lem:finite-memory} with failure exponent $A+3$
and accuracy exponent $D=\lambda+6$. Outside an event of probability
at most $Cn^{-A-3}$,
\begin{equation}\label{eq:sample-coupling-for-loss}
 \max_{1\le t\le n}
 \left\{\|X_t-X_t^{[k_n]}\|_2
         +|\varepsilon_t-\varepsilon_t^{[k_n]}|\right\}
 \le n^{-\lambda-6},
 \qquad k_n=O(\log n).
\end{equation}
Let $\tau_n=C_\tau\sqrt{\log n}$, with $C_\tau$ chosen below, and
define
\[
 \varepsilon_{t,n}:=\mathrm{clip}_{\tau_n}(\varepsilon_t),
 \qquad
 \varepsilon_{t,n}^{[k_n]}
 :=\mathrm{clip}_{\tau_n}(\varepsilon_t^{[k_n]}).
\]
Here $\mathrm{clip}_\tau(v)=\max\{-\tau,\min\{v,\tau\}\}$.
Both $X_t$ and $X_t^{[k_n]}$ lie in $\mathcal M$ almost surely,
by equality of their marginal distributions.

By \eqref{eq:uniform-network-bounds}, replacing $X_t$ by
$X_t^{[k_n]}$ changes the quadratic summand
$\{h(X_t)-f(X_t)\}^2$ by at most
\[
 Cn^\lambda\|X_t-X_t^{[k_n]}\|_2\le Cn^{-6}.
\]
Since clipping is one-Lipschitz, replacing the pair in the clipped
multiplier $\varepsilon_{t,n}\{h(X_t)-f(X_t)\}$ changes it by at most
\[
 (B_{\mathrm{out}}+B_f)|\varepsilon_t-\varepsilon_t^{[k_n]}|
 +C\tau_n n^\lambda\|X_t-X_t^{[k_n]}\|_2
 \le C(1+\tau_n)n^{-6}.
\]
Thus each empirical average changes by at most $n^{-4}$ for all
sufficiently large $n$, simultaneously for every network in the class.

\paragraph{3. The quadratic term.}
For a fixed $h\in\mathcal H_n$, define the centered summands
\[
 V_t(h):=\{h(X_t^{[k_n]})-f(X_t^{[k_n]})\}^2
              -\|h-f\|_{L^2(P_X)}^2.
\]
The marginal-distribution identity and
\eqref{eq:uniform-network-bounds} imply
\[
 \mathbb EV_t(h)=0,
 \qquad |V_t(h)|\le C,
 \qquad \mathbb EV_t(h)^2\le C\|h-f\|_{L^2(P_X)}^2.
\]
Split $\{1,\ldots,n\}$ into residue classes modulo $k_n$.
Each class contains at most $2n/k_n$ indices for large $n$, and its
summands are mutually independent by Lemma~\ref{lem:finite-memory}.
Bernstein's inequality on each class and a union bound give, for $u>0$,
\begin{equation}\label{eq:grouped-bernstein}
 \mathbb P\!\left(
  \left|\frac1n\sum_{t=1}^n V_t(h)\right|
  >C\left[
      \|h-f\|_{L^2(P_X)}\sqrt{\frac{k_nu}{n}}
      +\frac{k_nu}{n}
    \right]
 \right)\le 2k_ne^{-u}.
\end{equation}
Taking $u=u_n$ and using \eqref{eq:internal-net}, the union bound over
$\mathcal H_n$ is at most
\[
 2k_n|\mathcal H_n|e^{-u_n}
 \le 2k_n n^{-A-4}
 \le Cn^{-A-3}.
\]
Young's inequality, $k_n=O(\log n)$, and Step~2 therefore give
\begin{equation}\label{eq:quadratic-on-net}
 \begin{aligned}
 \left|\frac1n\sum_{t=1}^n\{h(X_t)-f(X_t)\}^2
       -\|h-f\|_{L^2(P_X)}^2\right|
 \le \frac1{16}\|h-f\|_{L^2(P_X)}^2
       +C_A\frac{(\log n)u_n}{n}+Cn^{-4}
 \end{aligned}
\end{equation}
simultaneously for all $h\in\mathcal H_n$, outside an event of
probability $O(n^{-A-3})$.

\paragraph{4. The multiplier term.}
For a fixed $h\in\mathcal H_n$, define
\[
 \begin{aligned}
 W_t(h)
 &:={\varepsilon}_{t,n}^{[k_n]}
       \{h(X_t^{[k_n]})-f(X_t^{[k_n]})\}\\
 &\quad-\mathbb E\bigl[
       \varepsilon_{0,n}\{h(X_0)-f(X_0)\}\bigr].
 \end{aligned}
\]
Again, the marginal-distribution identity gives $\mathbb EW_t(h)=0$,
and
\[
 |W_t(h)|\le C\tau_n,
 \qquad
 \mathbb EW_t(h)^2\le\tau_n^2\|h-f\|_{L^2(P_X)}^2.
\]
The same Bernstein argument applies, with the threshold in
\eqref{eq:grouped-bernstein} multiplied by $\tau_n$. Taking $u=u_n$,
applying the union bound over $\mathcal H_n$, and using Young's
inequality and Step~2 yields
\begin{equation}\label{eq:clipped-multiplier-on-net}
 \begin{aligned}
 &\left|\frac1n\sum_{t=1}^n
    \varepsilon_{t,n}\{h(X_t)-f(X_t)\}
    -\mathbb E[\varepsilon_{0,n}\{h(X_0)-f(X_0)\}]\right|\\
 &\qquad\le\frac1{16}\|h-f\|_{L^2(P_X)}^2
       +C_A\frac{(\log n)^2u_n}{n}+Cn^{-4},
       \qquad h\in\mathcal H_n,
 \end{aligned}
\end{equation}
outside an event of probability $O(n^{-A-3})$.
Here we used $\tau_n^2=O(\log n)$ and $k_n=O(\log n)$.

To remove clipping, note that
$\mathbb E[\varepsilon_0\{h(X_0)-f(X_0)\}]=0$.
The sub-Gaussian tail of $\varepsilon_0$ and
\eqref{eq:uniform-network-bounds} imply
\begin{align*}
 \sup_{h\in\mathcal F_n^{(\lambda)}}
 \left|\mathbb E[\varepsilon_{0,n}\{h(X_0)-f(X_0)\}]\right|
 &\le C e^{-c\tau_n^2},\\
 \mathbb P\!\left(\max_{1\le t\le n}|\varepsilon_t|>\tau_n\right)
 &\le Cn e^{-c\tau_n^2}.
\end{align*}
Choose $C_\tau$ sufficiently large that these bounds are at most
$n^{-4}$ and $Cn^{-A-3}$, respectively. On the event
$\max_{t\le n}|\varepsilon_t|\le\tau_n$, the observed errors are
unchanged by clipping. Thus \eqref{eq:clipped-multiplier-on-net}
gives
\begin{equation}\label{eq:multiplier-on-net}
 \left|\frac1n\sum_{t=1}^n
     \varepsilon_t\{h(X_t)-f(X_t)\}\right|
 \le\frac1{16}\|h-f\|_{L^2(P_X)}^2
       +C_A\frac{(\log n)^2u_n}{n}+Cn^{-4}
\end{equation}
simultaneously for all $h\in\mathcal H_n$.

\paragraph{5. Extension to the full network class.}
Combining \eqref{eq:excess-risk-expansion},
\eqref{eq:quadratic-on-net}, and \eqref{eq:multiplier-on-net} gives
\begin{equation}\label{eq:excess-risk-on-net}
 \bigl|(R_n-R)(h)-(R_n-R)(f)\bigr|
 \le\frac3{16}\|h-f\|_{L^2(P_X)}^2
       +C_A\frac{(\log n)^2u_n}{n}+Cn^{-4},
 \qquad h\in\mathcal H_n.
\end{equation}
For an arbitrary $h\in\mathcal F_n^{(\lambda)}$, choose
$h^\circ\in\mathcal H_n$ with
$\|h-h^\circ\|_{\infty,[0,1]^p}\le n^{-3}$.
On the event $\max_{t\le n}|\varepsilon_t|\le\tau_n$,
\begin{align*}
 |R_n(h)-R_n(h^\circ)|
 &\le 2(B_{\mathrm{out}}+B_f+\tau_n)n^{-3},\\
 |R(h)-R(h^\circ)|
 &=\left|\|h-f\|_{L^2(P_X)}^2
         -\|h^\circ-f\|_{L^2(P_X)}^2\right|\\
 &\le 2(B_{\mathrm{out}}+B_f)n^{-3}.
\end{align*}
Apply \eqref{eq:excess-risk-on-net} to $h^\circ$ and use these
inequalities. Since $(1+\tau_n)n^{-3}=O(n^{-2})$ and
$3/16<1/4$, this proves \eqref{eq:uniform-excess-risk}.
The exceptional probabilities from the coupling, the two net bounds,
and clipping sum to $O(n^{-A-3})$, and are therefore bounded by
$C_A n^{-A}$.
\end{proof}

\begin{proof}[Proof of Proposition~\ref{prop:dependent-oracle}]
Fix $h\in\mathcal F_n^{(\lambda)}$. Empirical risk minimization and
the excess-risk identity give
\begin{align*}
 \|\widehat f_{1:n}-f\|_{L^2(P_X)}^2
 &\le \|h-f\|_{L^2(P_X)}^2
       +(R-R_n)(\widehat f_{1:n})-(R-R_n)(h).
\end{align*}
Add and subtract $(R-R_n)(f)$. On the event in
Lemma~\ref{lem:uniform-excess-risk}, apply its bound to both
$\widehat f_{1:n}$ and $h$. The bound applies to the fitted network
because it holds simultaneously over the entire class. Rearranging
gives
\[
 \begin{aligned}
 \frac34\|\widehat f_{1:n}-f\|_{L^2(P_X)}^2
 &\le\frac54\|h-f\|_{L^2(P_X)}^2\\
 &\quad+C_A\left[
   \frac{(\log n)^2}{n}
   \bigl\{H_n(n^{-3}/2)+(A+4)\log n\bigr\}+n^{-2}
 \right].
 \end{aligned}
\]
Divide by $3/4$, take the infimum over $h$, and enlarge $C_A$.
This proves \eqref{eq:dependent-oracle} with the stated probability.
\end{proof}

To bound the entropy term in \eqref{eq:dependent-oracle} we apply the following lemma.

\begin{lemma}
\label{lem:nn-entropy}
Let $p,N,L\in\N$ with $N\ge p$, let $B\ge1$, and let $0<\delta\le1$.
For every nonempty subclass $\mathcal H\subseteq\mathcal F_{p,1}(N,L,B)$,
\begin{equation}
\label{eq:nn-dense-entropy}
\begin{aligned}
&\log\Ncal\!\left(\delta,\mathcal H,
             \|\cdot\|_{\infty,[0,1]^p}\right)\\
&\qquad\le C_pN^2L
\left\{L\log(N+1)+L\log B+\log(1/\delta)\right\},
\end{aligned}
\end{equation}
where $C_p$ depends only on $p$.
\end{lemma}

\begin{proof}
The bound for the full class $\mathcal F_{p,1}(N,L,B)$ is the
covering estimate used in the proof of
\citet[Proposition~3.3]{nagler:langer:2026}.
Take a $\delta/2$-cover of this class and choose one element of
$\mathcal H$ from each covering ball that intersects $\mathcal H$.
These representatives form a $\delta$-cover of $\mathcal H$ with at
most the same cardinality. Applying the full-class bound at radius
$\delta/2$ and absorbing the factor two into $C_p$ proves the.
\end{proof}

\begin{proof}[Proof of Example \ref{ex:classical-learners}]
We apply Proposition~C.1 with a fixed $A>1$, so that its exceptional
probabilities are summable. 

\smallskip
\noindent\textit{(i) Parametric regression.}
Write
\[
\mathcal P
:=
\{x\mapsto\beta^\top\psi(x):\beta\in\Theta\}.
\]
Compactness of $\Theta$ and boundedness and Lipschitz continuity
of $\psi$ imply
\[
\sup_{g\in\mathcal P}\|g\|_{\infty,[0,1]^p}<\infty,
\qquad
\sup_{g\in\mathcal P}\operatorname{Lip}_{[0,1]^p}(g)<\infty.
\]
Moreover,
\[
\|(\beta-\beta')^\top\psi\|_{\infty,[0,1]^p}
\le C_\psi\|\beta-\beta'\|_2.
\]
Covering the bounded set $\Theta\subset\mathbb R^d$ therefore gives,
for $0<\delta\le1$,
\[
\log\mathcal N(\delta,\mathcal P,\|\cdot\|_{\infty,[0,1]^p})
\le d\log(1+C/\delta).
\]
Since $\beta_0\in\Theta$ and $f=\beta_0^\top\psi$ on $\mathcal M$,
the approximation error vanishes. Proposition~\ref{prop:dependent-oracle} and the first
Borel--Cantelli lemma consequently yield
\[
\|\widehat f_{1:n}-f\|_{L^2(P_X)}^2
=
O_{\mathrm{a.s.}}\!\left(\frac{(\log n)^3}{n}\right).
\]
Taking square roots proves the asserted rate. The uniform
boundedness and Lipschitz bounds above verify the remaining
requirements of Assumption~\ref{ass:convergence} with $\lambda=0$.

\smallskip
\noindent\textit{(ii) Spline regression.}
For $s_\theta=\sum_{j=1}^{J_n}\theta_jB_{j,n}$, nonnegativity
and the partition-of-unity property imply
\[
\|s_\theta-s_\vartheta\|_{\infty,[0,1]^p}
\le\|\theta-\vartheta\|_\infty.
\]
Hence, for $0<\delta\le1$,
\[
\log\mathcal N(\delta,\mathcal S_n,\|\cdot\|_{\infty,[0,1]^p})
\le
J_n\log\!\left(1+\frac{2B_{\mathrm{spl}}}{\delta}\right).
\]
The same properties give
$\|s_\theta\|_{\infty,[0,1]^p}\le B_{\mathrm{spl}}$.
Since adjacent coefficients differ by at most
$2B_{\mathrm{spl}}$, each coordinate slope is bounded by
$2B_{\mathrm{spl}}q_n$. Thus
\[
\sup_{s\in\mathcal S_n}\operatorname{Lip}_{[0,1]^p}(s)
\le 2\sqrt p\,B_{\mathrm{spl}}q_n.
\]

To bound the approximation error, put
$M_f=\|f\|_{\infty,\mathcal M}$ and
$L_f=\operatorname{Lip}_{\mathcal M}(f)$.
Extend $f$ to $[0,1]^p$ by
\[
\widetilde f(x)
=
\max\!\left\{-M_f,\,
\min\!\left\{M_f,\,
\inf_{u\in\mathcal M}
\bigl(f(u)+L_f\|x-u\|_2\bigr)
\right\}\right\}.
\]
Then $\widetilde f=f$ on $\mathcal M$,
$\|\widetilde f\|_{\infty,[0,1]^p}\le M_f$, and
$\operatorname{Lip}_{[0,1]^p}(\widetilde f)\le L_f$.
Let $x_{j,n}$ denote the grid node associated with $B_{j,n}$.
The interpolant
\[
s_n(x)
=
\sum_{j=1}^{J_n}\widetilde f(x_{j,n})B_{j,n}(x)
\]
belongs to $\mathcal S_n$, since $M_f<B_{\mathrm{spl}}$.
Whenever $B_{j,n}(x)>0$, we have
$\|x-x_{j,n}\|_2\le\sqrt p/q_n$. Consequently,
\[
\|s_n-f\|_{\infty,\mathcal M}
\le \frac{\sqrt p\,L_f}{q_n}.
\]
Since $J_n\asymp q_n^p$, Proposition~\ref{prop:dependent-oracle} and the first
Borel--Cantelli lemma now give
\[
\|\widehat f_{1:n}-f\|_{L^2(P_X)}^2
=
O_{\mathrm{a.s.}}\!\left(
q_n^{-2}+\frac{q_n^p(\log n)^3}{n}
\right).
\]
The choice
$q_n\asymp\{n/(\log n)^3\}^{1/(p+2)}$
balances these terms. Taking square roots yields
\[
\|\widehat f_{1:n}-f\|_{L^2(P_X)}
=
O_{\mathrm{a.s.}}\!\left(
n^{-1/(p+2)}(\log n)^{3/(p+2)}
\right).
\]
Finally, deterministically,
\[
\|\widehat f_{1:n}-f\|_{\infty,\mathcal M}
\le B_{\mathrm{spl}}+M_f\le2B_{\mathrm{spl}},
\qquad
\operatorname{Lip}_{\mathcal M}(\widehat f_{1:n}-f)
\le2\sqrt p\,B_{\mathrm{spl}}q_n+L_f.
\]
Together with $q_n=O(n^{1/(p+2)})$, these bounds verify
Assumption~\ref{ass:convergence} with the stated values of
$a$, $b$, and $\lambda$.
\end{proof}

\subsection{Approximation bound of the network class}
\label{app:nn-low-dimensional}
In the following, we derive the approximation bound in \eqref{eq:dependent-oracle} of our network class $\mathcal{F}_n^{(\lambda)}$ for the true regression function $f \in \mathcal{G}(q, \mathcal{P}, D)$ in Definition \ref{def:compos_structure}. We note that each $f \in \mathcal{G}(q, \mathcal{P}, D)$ consists of component functions $g_{ij}$ ($i \in \{1, \dots, \ell\}$, $j \in \{1, \dots, D_{i+1}\})$, where each input does not depend on the input dimension $p$ but only on a subset $|S_{ij}|$ with $S_{ij} \subset \{1, \dots, p\}$. Therefore, we use the representation
\begin{equation}
\label{eq:nn-coordinate-sparsity}
g_{ij}(x)=\bar g_{ij}(\pi_{S_{ij}}x),
\qquad
\pi_{S_{ij}}x:=x_{S_{ij}}.
\end{equation}
Here $\bar g_{ij}:[-K,K]^{|S_{ij}|}\to[-K,K]$ belongs to the
H\"older ball specified in Assumption~\ref{ass:nn-composition}.
We further define compositions up to level $i$ as
\[
G_{-1}(x):=x,
\qquad
G_i:=g_i\circ\cdots\circ g_0,
\qquad i=0,\ldots,q.
\]
Here $\mathcal M_{ij}=\pi_{S_{ij}}(G_{i-1}(\mathcal M))$ measures the intrinsic input dimensionality of component function $g_{ij}$. To simplify our final result, we further define
\begin{equation}
\label{eq:nn-proof-rate-index}
\vartheta_*:=\max_{0\le i\le q}\max_{1\le j\le D_{i+1}}
\frac{d_{ij}}{s_{ij}}=\frac1{b_*}-2,
\end{equation}
and, for $n\ge2$, put
\begin{equation}
\label{eq:nn-epsilon-J}
\varepsilon_n:=n^{-b_*}(\log n)^{4b_*},
\qquad
J_n:=\left\lceil\varepsilon_n^{-\vartheta_*}\right\rceil.
\end{equation}
These choices satisfy
\begin{equation}
\label{eq:nn-balance}
\varepsilon_n^{2+\vartheta_*}=\frac{(\log n)^4}{n},
\qquad
\frac{J_n(\log n)^4}{n}=O(\varepsilon_n^2).
\end{equation}
We can now specialize Lemma~\ref{lem:nn-entropy} to the stabilized
sieve. Under \eqref{eq:nn-architecture}, $L_n\asymp\log n$,
$N_n$ grows at most polynomially in $n$, and $N_n^2L_n=O(J_n)$.
Since $B_{\rm net}$ is fixed, set $\delta_n:=n^{-3}$ and apply the lemma
with $\mathcal H=\mathcal F_n^{(\lambda)}$, $N=N_n$, $L=L_n$,
$B=B_{\rm net}$, and $\delta=\delta_n/2$ to obtain
\begin{equation}
\label{eq:nn-entropy-rate}
H_n(\delta_n/2)
\le C N_n^2L_n(\log n)^2
=O\!\left(J_n(\log n)^2\right).
\end{equation}

An explicit architecture satisfying \eqref{eq:nn-architecture} is
\begin{equation}
\label{eq:nn-architecture-explicit}
L_n:=\lceil C_L\log n\rceil,
\qquad
N_n:=\left\lceil C_W\left(1+\sqrt{J_n/L_n}\right)\right\rceil,
\end{equation}
with fixed $C_L,C_W$ sufficiently large. Indeed,
\[
J_n\asymp
\left\{\frac{n}{(\log n)^4}\right\}^{1-2b_*},
\qquad
J_n/L_n\longrightarrow\infty,
\]
and hence
\begin{equation}
\label{eq:nn-parameter-order}
N_n^2L_n=O(J_n).
\end{equation}
The constants $C_L,C_W$ and $B_{\rm net}$ are chosen sufficiently
large to contain the constructive networks below. The Lipschitz
threshold $\lambda>\lambda_{\rm NL}$ and the definitions of
$\kappa_i,\lambda_{\rm NL}$ remain exactly as in
\eqref{eq:nn-kappa-lambda}.

With this notation, the conclusion \eqref{eq:nn-as-rate} is
equivalent to
\begin{equation}
\label{eq:nn-as-squared-rate}
\|\widehat f_{1:n}-f\|_{L^2(P_X)}^2
=O_{\mathrm{a.s.}}(\varepsilon_n^2),
\end{equation}
which is the form established in the proof below.

The construction is based on the approximation result in \citet{nagler:langer:2026}: the compact input domain is decomposed in a grid and the smooth component functions are approximated by local Taylor-polynomials that are approximated by neural networks. The construction includes storing the Taylor coefficients on each grid cell via a bit-decoding network. We instead
project those grid corners onto the real line and interpolate the coefficients
with a one-dimensional piecewise-linear function. The interpolation requires a wider network with the same depth, but its slopes can be read off directly. This is what
allows us to prove a polynomial Lipschitz bound while keeping depth of order
$\log n$.

\subsection{Elementary network constructions}

We first provide three elementary approximation results for basic operations that are then used in the approximation proof for functions in $\mathcal{G}(q, \mathcal{P}, \mathbf{D}).$ The first gives a network representation of a one-dimensional
piecewise-linear interpolant and is essentially just Lemma C.1 of \cite{nagler:langer:2026}. We only specify its Lipschitz constant.

\begin{lemma}
\label{lem:nn-pwl-interpolant}
Let $x_1<\cdots<x_m$ lie in a fixed bounded interval, let $|y_j|\le Y$, and put
\[
\Delta:=\min_{1\le j<m}(x_{j+1}-x_j)>0.
\]
If $m\le W^2L$, there is a ReLU network $I$ with width at most $CW$ and depth
at most $CL$ which satisfies $I(x_j)=y_j$, is affine on each
$[x_j,x_{j+1}]$, and is constant outside $[x_1,x_m]$. Its parameters may be
chosen so that
\begin{equation}
\label{eq:nn-pwl-parameter}
\max_{\theta\text{ parameter of }I}|\theta|
\le
C\exp\!\left[
 \frac{C\{\log(em)+\log(e/\Delta)+\log(e+Y)\}}{L}
\right],
\end{equation}
and the realized function satisfies
\begin{equation}
\label{eq:nn-pwl-lipschitz}
\operatorname{Lip}(I)
=\max_{1\le j<m}\frac{|y_{j+1}-y_j|}{x_{j+1}-x_j}
\le\frac{2Y}{\Delta}.
\end{equation}
\end{lemma}

\begin{proof}
Lemma C.1 from \cite{nagler:langer:2026}, applied with
$M=m$, $N=W$, and the present $L$, gives a ReLU network
$I$ which satisfies
\[
    I(x_j)=y_j,
    \qquad j=1,\ldots,m,
\]
is affine on every interval $[x_j,x_{j+1}]$, and is constant on
$(-\infty,x_1]$ and $[x_m,\infty)$.

The separation parameter appearing in that result is
\[
 \frac{
   \min_{1\le j<m}(x_{j+1}-x_j)
 }{
   \max\{1,\max_{1\le j\le m}|x_j|\}
 }.
\]
Since the points $x_1,\ldots,x_m$ lie in a fixed bounded interval and
their minimal separation is $\Delta$, this quantity is bounded below by
$c\Delta$ for a fixed $c>0$. Moreover,
$\max_j|y_j|\le Y$. Hence Lemma C.1 gives width at most $CW$, depth at
most $CL$, and maximum parameter magnitude at most
\[
 C\bigl\{m^6\Delta^{-4}(1+Y)\bigr\}^{C/L}.
\]
Equivalently,
\[
 \max_{\theta\text{ parameter of }I}|\theta|
 \le
 C\exp\!\left[
 \frac{C\{\log(em)+\log(e/\Delta)+\log(e+Y)\}}{L}
 \right],
\]
which proves \eqref{eq:nn-pwl-parameter}.

It remains to bound the Lipschitz constant of the realized function.
On $[x_j,x_{j+1}]$, its slope is
\[
 \frac{y_{j+1}-y_j}{x_{j+1}-x_j},
 \qquad j=1,\ldots,m-1,
\]
while outside $[x_1,x_m]$ the slope is zero. Therefore
\[
 \operatorname{Lip}(I)
 =
 \max_{1\le j<m}
 \frac{|y_{j+1}-y_j|}{x_{j+1}-x_j}
 \le
 \frac{2Y}{\Delta},
\]
which proves \eqref{eq:nn-pwl-lipschitz}.
\end{proof}

The proof of Theorem 3.1 in \citet{nagler:langer:2026} uses
Lemma C.3 there to approximate the monomials in the local Taylor
polynomial and, with multi-index $(1,1)$, to multiply the Taylor
coefficients by these monomials. For our purposes we additionally need
the realized functions in these approximations to have Lipschitz
constants bounded uniformly in the approximation accuracy. The next
lemma records this additional property.

\begin{lemma}
\label{lem:nn-monomial-lip}
Fix $A<\infty$, $D\in\N$, and $r\in\N$. For every $0<\eta<1$ there are ReLU
networks $\operatorname{Mult}_\eta:[-A,A]^2\to\R$ and, for every multi-index
$\alpha\in\N_0^D$ with $|\alpha|\le r$, networks
$P_{\alpha,\eta}:[-A,A]^D\to\R$ such that
\begin{align}
\label{eq:nn-mult-approx}
\sup_{|x|,|y|\le A}
|\operatorname{Mult}_\eta(x,y)-xy|&\le\eta,\\
\label{eq:nn-monomial-approx}
\sup_{x\in[-A,A]^D}|P_{\alpha,\eta}(x)-x^\alpha|&\le\eta,
\end{align}
and
\begin{equation}
\label{eq:nn-monomial-lip}
\operatorname{Lip}(\operatorname{Mult}_\eta)
+\max_{|\alpha|\le r}\operatorname{Lip}(P_{\alpha,\eta})
\le C_{A,D,r}.
\end{equation}
Their widths are bounded by $C_{A,D,r}$, their depths are at most
$C_{A,D,r}\log(1/\eta)$, and all weights and biases are bounded by a constant
depending only on $A,D,r$.
\end{lemma}

\begin{proof}
It is enough to construct a uniformly Lipschitz approximation of the square on
$[0,1]$. Let
\[
T(x):=2\sigma(x)-4\sigma(x-1/2)+2\sigma(x-1),
\qquad 0\le x\le1,
\]
and let $T^{\circ j}$ denote its $j$-fold composition. Define
\begin{equation}
\label{eq:nn-square-interpolant}
Q_m(x):=x-\sum_{j=1}^m4^{-j}T^{\circ j}(x).
\end{equation}
For $j=0,\ldots,2^m-1$, the function $Q_m$ is affine on
\[
    \left[\frac{j}{2^m},\frac{j+1}{2^m}\right]
\]
and agrees with $x\mapsto x^2$ at both endpoints. Hence its slope on
this interval is
\[
 \frac{((j+1)2^{-m})^2-(j2^{-m})^2}{2^{-m}}
 =(2j+1)2^{-m}\le2.
\]
Consequently,
\[
    \operatorname{Lip}(Q_m)\le2.
\]
Hence
\begin{equation}
\label{eq:nn-square-bounds}
\sup_{0\le x\le1}|Q_m(x)-x^2|\le 2^{-2m},
\qquad
\operatorname{Lip}(Q_m)\le2.
\end{equation}
To see the network complexity explicitly, set
\[
u_0(x):=x,\qquad s_0(x):=x,
\]
and, for $j=1,\ldots,m$, define
\[
u_j(x):=T(u_{j-1}(x)),
\qquad
s_j(x):=s_{j-1}(x)-4^{-j}u_j(x).
\]
Then $u_j=T^{\circ j}(x)$ and
\[
s_j(x)
=
x-\sum_{k=1}^j4^{-k}T^{\circ k}(x),
\]
so that $s_m=Q_m$. Since
\[
T(u)=2\sigma(u)-4\sigma(u-1/2)+2\sigma(u-1),
\]
each pair $(u_j,s_j)$ is obtained from $(u_{j-1},s_{j-1})$
by a fixed-size ReLU subnetwork. The coefficients in this subnetwork
are bounded uniformly in $j$, because the coefficients defining $T$
are fixed and $4^{-j}\le1$. Concatenating these $m$ subnetworks
therefore represents $Q_m$ with fixed width, depth $O(m)$, and
parameters bounded independently of $m$.

For $x,y\in[0,1]$ use
\[
xy=2\left(\frac{x+y}{2}\right)^2-\frac{x^2+y^2}{2}.
\]
Replacing the three squares by $Q_m$ gives a multiplication network with error
$O(2^{-2m})$. The affine maps in the display have fixed Lipschitz constants,
so \eqref{eq:nn-square-bounds} also gives a Lipschitz constant for this
multiplication network that is uniform in $m$. Taking
$m\asymp\log(2/\eta)$ and applying fixed affine rescalings gives
\eqref{eq:nn-mult-approx} and the multiplication part of
\eqref{eq:nn-monomial-lip} on $[-A,A]^2$.

For $\alpha=0$, take $P_{0,\eta}\equiv1$ exactly, and represent
monomials of degree one by coordinate projections. For a monomial of degree
$h=|\alpha|$ with $2\le h\le r$, put
\[
M:=\max\{1,A\},\qquad B:=2M^r+1,\qquad
\zeta:=\frac{\eta}{rM^r}.
\]
Apply the multiplication construction above on the larger fixed box
$[-B,B]^2$ at accuracy $\zeta$, and denote the resulting module by
$\operatorname{Mult}^{(B)}_\zeta$. Its Lipschitz constant on this box
is bounded by $C_B$, independently of $\zeta$.
Write $x^\alpha=\prod_{\ell=1}^h z_\ell(x)$, where each
$z_\ell$ is a coordinate projection, with repetitions as prescribed by
$\alpha$. Set $p_1=z_1$ and recursively define
\[
p_k(x):=\operatorname{Mult}^{(B)}_\zeta
\bigl(p_{k-1}(x),z_k(x)\bigr),\qquad k=2,\ldots,h.
\]
Let
\[
E_k:=\sup_{x\in[-A,A]^D}
\left|p_k(x)-\prod_{\ell=1}^k z_\ell(x)\right|.
\]
Starting with $E_1=0$, the multiplier error bound gives inductively
\[
E_k\le M E_{k-1}+\zeta
\le\zeta\sum_{\ell=0}^{k-2}M^\ell
\le rM^r\zeta=\eta.
\]
Indeed, the induction also gives
$|p_k(x)|\le M^k+\eta\le M^r+1<B$. Together with
$|z_k(x)|\le A\le B$, this ensures that every use of the multiplication
module has inputs in its prescribed box. Thus $P_{\alpha,\eta}:=p_h$
satisfies \eqref{eq:nn-monomial-approx}.

For the Lipschitz bound, let $L_k$ be the Lipschitz constant of $p_k$
on $[-A,A]^D$. Since coordinate projections are one-Lipschitz,
\[
L_1=1,\qquad L_k\le C_B\sqrt{L_{k-1}^2+1}.
\]
There are at most $r-1$ multiplication steps, with $r$ fixed, so this
recursion bounds $L_h$ independently of $\eta$ and proves
\eqref{eq:nn-monomial-lip}. The input coordinates can be carried through
the layers by fixed-width identity subnetworks. Since $B$ and $r$ are
fixed and $\zeta$ is a fixed multiple of $\eta$, these compositions have
fixed width, depth $O_{A,D,r}(\log(2/\eta))$, and weights and biases
bounded independently of $\eta$.
\end{proof}

The last elementary fact removes the narrow strips on which the grid-corner
map constructed below is not constant. It is essentially Proposition B.7
from \cite{nagler:langer:2026}. We only add bookkeeping for the
Lipschitz constant.

\begin{lemma}
\label{lem:nn-median-smoothing}
Let $K\in\N$, $0<\delta\le 1/(3K)$, and
$\mathcal B\subseteq\{0,\ldots,K-1\}^D$. Write
\[
 I_{k,K}:=[k/K,(k+1)/K) \quad (0\le k<K-1),
 \qquad I_{K-1,K}:=[(K-1)/K,1],
 \qquad Q_\beta:=\prod_{i=1}^D I_{\beta_i,K}.
\]
Define
\[
 \mathcal B^+
 :=\{\gamma\in\{0,\ldots,K-1\}^D:
       \|\gamma-\beta\|_\infty\le1
       \text{ for some }\beta\in\mathcal B\}
\]
and
\begin{equation}
\label{eq:nn-median-strips}
 \Omega_{K,\delta}
 :=\bigcup_{i=1}^D\bigcup_{k=1}^{K-1}
 \left\{x\in[0,1]^D:\frac{k}{K}-\delta<x_i<\frac{k}{K}\right\}.
\end{equation}
Suppose $f$ is $L_f$-Lipschitz on $[0,1]^D$ and a ReLU network
$g:\R^D\to\R$ satisfies
\begin{equation}
\label{eq:nn-median-premise}
 |g(x)-f(x)|\le\eta
 \qquad\text{for }x\in
 \left(\bigcup_{\beta\in\mathcal B^+}Q_\beta\right)
 \setminus\Omega_{K,\delta}.
\end{equation}
Then there is a ReLU network $M_g$ such that
\begin{equation}
\label{eq:nn-median-approx}
|M_g(x)-f(x)|\le\eta+D L_f\delta,
\qquad
x\in\bigcup_{\beta\in\mathcal B}Q_\beta.
\end{equation}
If $g$ is $L_g$-Lipschitz, then $M_g$ can be chosen so that
\begin{equation}
\label{eq:nn-median-lip}
\operatorname{Lip}(M_g)\le L_g.
\end{equation}
Moreover, if $g$ has width $W$, depth $L$, and parameter bound $B\ge1$, then
$M_g$ has width at most $C_D(W+1)$, depth at most $L+C_D$, and parameter bound
at most $C_D B$.
\end{lemma}
\begin{proof}
We will use the median construction of Proposition~B.7 of
\citet{nagler:langer:2026}, which gives the stated width, depth and
parameter bounds. Set $M_{g,0}:=g$ and, for $j=1,\ldots,D$, put
\[
 M_{g,j}(x):=\operatorname{median}\{
 M_{g,j-1}(x-\delta e_j),\,
 M_{g,j-1}(x),\,
 M_{g,j-1}(x+\delta e_j)\}.
\]
Set $M_g:=M_{g,D}$. The idea is very simple: At most one of the three arguments has coordinate $j$ living within the offending strip. Taking the median thus always eliminates this one. Repeating this across coordinates leaves us with a function evaluation of an argument that lies outside the strip. The below argument makes this heuristic rigorous. 

Fix $\beta\in\mathcal B$ and $x\in Q_\beta$. For each $i$, let $A_i$
consist of those values among $x_i-\delta,x_i,x_i+\delta$ that belong
to $[0,1]$ and lie outside all intervals $(k/K-\delta,k/K)$,
$1\le k<K$ - i.e. all values for which the approximation \eqref{eq:nn-median-premise} holds. Since $3\delta\le1/K$, at least two of the three values
belong to $A_i$. Indeed, each open interval can contain at most one
value, and distinct intervals are separated by at least $2\delta$.
If one value falls outside $[0,1]$, the other two avoid all intervals.

For $y\in\prod_{i=1}^D A_i$, we have $y\notin\Omega_{K,\delta}$ and
$\|y-x\|_\infty\le\delta$, so $y\in Q_\gamma$ for some
$\gamma\in\mathcal B^+$. Hence \eqref{eq:nn-median-premise} gives
\[
 |g(y)-f(x)|\le\eta+L_f\|y-x\|_2\le\eta+D L_f\delta.
\]
The same bound holds with $g(y)$ replaced by
$M_{g,D}(x_1,\ldots,x_j,y_{j+1},\ldots,y_D)$, by induction over $j$.

Finally, the median is $1$-Lipschitz in the sup norm on $\R^3$.
Since translations preserve Lipschitz constants, the recursion gives
$\operatorname{Lip}(M_{g,j})\le\operatorname{Lip}(M_{g,j-1})$.
This proves \eqref{eq:nn-median-lip}.
\end{proof}

\subsection{Approximation on a low-dimensional set}

We now modify the smooth-function construction of
\citet{nagler:langer:2026}. The proof makes explicit where their coefficient
memorization network is replaced and tracks the Lipschitz constant of every
piece that depends on the approximation accuracy.

\begin{proposition}
\label{prop:nn-lowdim-lip}
Fix $D\in\N$, $s\ge1$, $d\ge1$, and constants $K,C_{\mathcal A}<\infty$.
Let $g$ belong to a H\"older ball of smoothness $s$ and radius $K$ on a fixed
$D$-dimensional rectangle, let $\mathcal A$ be a subset of that rectangle, and
fix a sufficiently small accuracy level $\varepsilon>0$. Set
\begin{equation}
\label{eq:nn-local-complexity}
K_\varepsilon:=\left\lceil c_K\varepsilon^{-1/s}\right\rceil,
\qquad
J_\varepsilon:=\left\lceil c_JK_\varepsilon^d\right\rceil,
\qquad
L_\varepsilon:=\left\lceil c_L\log(1/\varepsilon)\right\rceil.
\end{equation}
Assume that
\begin{equation}
\label{eq:nn-lowdim-cover}
N\!\left((2K_\varepsilon)^{-1},\mathcal A,\|\cdot\|_\infty\right)
\le C_{\mathcal A}K_\varepsilon^d.
\end{equation}
Define also
\begin{equation}
\label{eq:nn-local-width}
W_\varepsilon
:=\left\lceil c_W\left(1+\sqrt{J_\varepsilon/L_\varepsilon}\right)\right\rceil.
\end{equation}
For sufficiently large fixed $c_K,c_J,c_L,c_W$, there is a ReLU network
$g_\varepsilon^\circ$ with width at most $CW_\varepsilon$, depth at most
$CL_\varepsilon$, and weights and shifts bounded by a fixed constant, such
that
\begin{align}
\label{eq:nn-lowdim-approx}
|g_\varepsilon^\circ-g|_{\infty,\mathcal A}
&\le C\varepsilon,\\
\label{eq:nn-lowdim-lip}
\operatorname{Lip}(g_\varepsilon^\circ)
&\le C\frac{J_\varepsilon^2}{\varepsilon}
\le C\varepsilon^{-(1+2d/s)}.
\end{align}
The constants depend only on the fixed quantities in the proposition, including
$C_{\mathcal A}$.
\end{proposition}

\begin{proof}
An affine change of variables reduces the proof to a function on $[0,1]^D$;
this changes only fixed constants. Put $r_s:=\lceil s\rceil-1$, as in
Definition~\ref{def:holder-smoothness}. We work on this cube below. The proof has
five steps. We first put a grid on the cube and then identify the grid cells that meet $\mathcal A$. We then
construct a continuous piecewise-linear map that, on each cell, returns a specific vertex of that cell (with the exception of a narrow boundary strip where this does not happen). Next, we interpolate the Taylor
coefficients at these grid corners. We then assemble the local Taylor
polynomial and track its Lipschitz constant. Finally, the median construction
in Lemma~\ref{lem:nn-median-smoothing} removes the boundary strips.

\paragraph{Step 1: Relevant grid cells and Taylor expansion.}
Partition $[0,1]^D$ into cubes
\[
Q_\beta
:=
\prod_{j=1}^D I_{\beta_j,K_\varepsilon},
\qquad
\beta\in\{0,\ldots,K_\varepsilon-1\}^D,
\]
with $I_{\beta_j,K_\varepsilon}$ as in
Lemma~\ref{lem:nn-median-smoothing}, and let $\mathcal I_\varepsilon$
be the set of indices for which $Q_\beta\cap\mathcal A\ne\varnothing$.
Put $\mathcal B_\varepsilon:=\mathcal I_\varepsilon^+$.
A sup-norm ball of radius $(2K_\varepsilon)^{-1}$ has side length
$K_\varepsilon^{-1}$ and therefore intersects at most three of the
grid intervals in each coordinate. Hence it intersects at most $3^D$
of the cubes $Q_\beta$. Since each index in $\mathcal I_\varepsilon$
has at most $3^D$ indices within sup-norm distance one, it follows from
\eqref{eq:nn-lowdim-cover} and \eqref{eq:nn-local-complexity} that
\begin{equation}
\label{eq:nn-active-cubes}
|\mathcal B_\varepsilon|
\le 3^D|\mathcal I_\varepsilon|
\le CK_\varepsilon^d
\le J_\varepsilon.
\end{equation}
For $\beta\in\mathcal B_\varepsilon$, put
\[
x_\beta:=\frac{\beta}{K_\varepsilon}
\]
and define the Taylor polynomial
\[
T_\beta(x)
:=
\sum_{|\alpha|\le r_s}
\frac{\partial^\alpha g(x_\beta)}{\alpha!}
(x-x_\beta)^\alpha.
\]
For $s=1$, we have $r_s=0$ and $T_\beta(x)=g(x_\beta)$, so the
Lipschitz condition gives the following bound directly. For $s>1$,
Taylor's theorem with H\"older-continuous derivatives of order $r_s$
gives the same bound; in particular, at integer $s$, only derivatives
through order $s-1$ are used:
\begin{equation}
\label{eq:nn-local-taylor}
|g(x)-T_\beta(x)|
\le CK_\varepsilon^{-s}
\le C\varepsilon,
\qquad x\in Q_\beta.
\end{equation}
Moreover, there is a constant $C_0<\infty$, depending only on $D,s,$ and
the H\"older radius $K$, such that
\begin{equation}
\label{eq:nn-taylor-coefficient-bound}
\left|
\frac{\partial^\alpha g(x_\beta)}{\alpha!}
\right|
\le C_0
\end{equation}
for every $\beta\in\mathcal B_\varepsilon$ and every
$|\alpha|\le r_s$. The remaining steps construct a network approximant for this taylor polynomial.

\paragraph{Step 2: A continuous grid-corner map.}
Put
\begin{equation}
\label{eq:nn-boundary-width}
\tau_\varepsilon:=c_\tau\varepsilon
\end{equation}
with $c_\tau>0$ fixed and sufficiently small. Since $s\ge1$ and
$K_\varepsilon^{-1}\asymp\varepsilon^{1/s}$, for sufficiently small
$\varepsilon$,
\[
\tau_\varepsilon\le(3K_\varepsilon)^{-1}.
\]

Define the one-dimensional piecewise-linear function $q_\varepsilon$ as
follows. For $k=0,\ldots,K_\varepsilon-2$, set
\[
q_\varepsilon(x)=\frac{k}{K_\varepsilon},
\qquad
x\in
\left[
\frac{k}{K_\varepsilon},
\frac{k+1}{K_\varepsilon}-\tau_\varepsilon
\right],
\]
and define $q_\varepsilon$ on
\[
\left[
\frac{k+1}{K_\varepsilon}-\tau_\varepsilon,
\frac{k+1}{K_\varepsilon}
\right]
\]
by linear interpolation between $k/K_\varepsilon$ and
$(k+1)/K_\varepsilon$. On the final grid interval
$[(K_\varepsilon-1)/K_\varepsilon,1]$, set
$q_\varepsilon=(K_\varepsilon-1)/K_\varepsilon$. Thus
\begin{equation}
\label{eq:nn-grid-map-lip-1d}
\operatorname{Lip}(q_\varepsilon)
\le
\frac{1}{K_\varepsilon\tau_\varepsilon}.
\end{equation}

The function $q_\varepsilon$ is determined by at most
$2K_\varepsilon$ interpolation points, and the distance between two
successive interpolation points is at least $c\tau_\varepsilon$. Since
$d\ge1$, \eqref{eq:nn-local-complexity}--\eqref{eq:nn-local-width} give,
for sufficiently large $c_W$,
\[
2K_\varepsilon
\le C J_\varepsilon
\le W_\varepsilon^2L_\varepsilon.
\]
Lemma~\ref{lem:nn-pwl-interpolant} therefore represents
$q_\varepsilon$ with width $CW_\varepsilon$ and depth
$CL_\varepsilon$.

For the parameter bound in that lemma we may take
\[
m\le2K_\varepsilon,
\qquad
\Delta\ge c\tau_\varepsilon,
\qquad
Y=1.
\]
Since
\[
K_\varepsilon\asymp\varepsilon^{-1/s},
\qquad
\tau_\varepsilon=c_\tau\varepsilon,
\qquad
L_\varepsilon\asymp\log(1/\varepsilon),
\]
we have
\[
\frac{
\log(em)+\log(e/\Delta)+\log(e+Y)
}{
L_\varepsilon
}
\le C.
\]
Equation~\eqref{eq:nn-pwl-parameter} therefore gives a parameter bound
independent of $\varepsilon$.

Apply $q_\varepsilon$ coordinatewise and define
\begin{equation}
\label{eq:nn-grid-map}
Q_\varepsilon(x)
:=
\bigl(q_\varepsilon(x_1),\ldots,q_\varepsilon(x_D)\bigr).
\end{equation}
The $D$ copies of $q_\varepsilon$ can be computed in parallel. Since $D$
is fixed, $Q_\varepsilon$ is therefore represented by a network of width
$CW_\varepsilon$, depth $CL_\varepsilon$, and parameters bounded
independently of $\varepsilon$.

If
\[
x\in Q_\beta\setminus\Omega_{K_\varepsilon,\tau_\varepsilon},
\]
then $q_\varepsilon(x_j)=\beta_j/K_\varepsilon$ in each coordinate,
by the definition of $q_\varepsilon$ and the convention for the grid
intervals. Consequently,
\begin{equation}
\label{eq:nn-grid-map-vertex}
Q_\varepsilon(x)=x_\beta.
\end{equation}
Moreover, \eqref{eq:nn-grid-map-lip-1d} and
\eqref{eq:nn-boundary-width} give
\begin{equation}
\label{eq:nn-grid-map-lip}
\operatorname{Lip}(Q_\varepsilon)
\le
\frac{C}{K_\varepsilon\varepsilon}.
\end{equation}

\paragraph{Step 3: Interpolating the Taylor coefficients.}
We next construct, for each multi-index $\alpha$, a network which recovers
the coefficient
\[
\frac{\partial^\alpha g(x_\beta)}{\alpha!}
\]
from the vertex $x_\beta$ returned by $Q_\varepsilon$. We want to apply Lemma~\ref{lem:nn-pwl-interpolant}. It is designed for vertices lying on one line. We thus first construct a map that gives each $x_\beta$ an address and then a map that retrieves from an address the taylor coefficient belonging to the vertex living in that address.

Enumerate the distinct points $x_\beta$,
$\beta\in\mathcal B_\varepsilon$, as $x_1,\ldots,x_J$, where
$J\le J_\varepsilon$ by \eqref{eq:nn-active-cubes}. The
separating-projection argument used in the proof of Proposition 3.4 of
\citet{nagler:langer:2026} gives a linear functional
$a_\varepsilon:\R^D\to\R$ whose Lipschitz constant is bounded by a
constant depending only on $D$ and such that
\begin{equation}
\label{eq:nn-projected-separation}
|a_\varepsilon(x_j)-a_\varepsilon(x_k)|
\ge
\frac{c}{K_\varepsilon J_\varepsilon^2},
\qquad j\ne k.
\end{equation}

For each $|\alpha|\le r_s$, order the real numbers
$a_\varepsilon(x_1),\ldots,a_\varepsilon(x_J)$ and let
$\chi_{\alpha,\varepsilon}$ be the piecewise-linear function that
interpolates the values
\[
\frac{\partial^\alpha g(x_j)}{\alpha!}
\]
at the corresponding points $a_\varepsilon(x_j)$, and is constant to the
left of the smallest and to the right of the largest interpolation
abscissa. Then
\begin{equation}
\label{eq:nn-coefficient-interpolation}
\chi_{\alpha,\varepsilon}(a_\varepsilon(x_j))
=
\frac{\partial^\alpha g(x_j)}{\alpha!},
\qquad
\operatorname{Lip}(\chi_{\alpha,\varepsilon})
\le CK_\varepsilon J_\varepsilon^2.
\end{equation}
The Lipschitz bound follows from
\eqref{eq:nn-projected-separation} and
\eqref{eq:nn-taylor-coefficient-bound}. The same coefficient bound also
implies
\begin{equation}
\label{eq:nn-coefficient-interpolation-bound}
|\chi_{\alpha,\varepsilon}(u)|
\le C_0,
\qquad u\in\R,
\end{equation}
because linear interpolation between two values in $[-C_0,C_0]$ remains
in $[-C_0,C_0]$, and the function is constant outside the interpolation
interval.

Since
\[
J\le J_\varepsilon\le W_\varepsilon^2L_\varepsilon,
\]
Lemma~\ref{lem:nn-pwl-interpolant} applies to $\chi_{a,\epsilon}$ with
\[
m=J\le J_\varepsilon,
\qquad
\Delta\ge\frac{c}{K_\varepsilon J_\varepsilon^2},
\qquad
Y=C_0.
\]
Now
\[
K_\varepsilon\asymp\varepsilon^{-1/s},
\qquad
J_\varepsilon\asymp K_\varepsilon^d,
\]
and therefore
\[
\log(eJ_\varepsilon)
+
\log(eK_\varepsilon J_\varepsilon^2)
+
\log(e+C_0)
\le
C\log(1/\varepsilon).
\]
Since $L_\varepsilon\asymp\log(1/\varepsilon)$,
\eqref{eq:nn-pwl-parameter} gives a parameter bound independent of
$\varepsilon$. Thus every $\chi_{\alpha,\varepsilon}$ is represented by a
network of width $CW_\varepsilon$, depth $CL_\varepsilon$, and parameters
bounded independently of $\varepsilon$. This is the step that replaces the
bit-decoding coefficient network of \citet{nagler:langer:2026}.

\paragraph{Step 4: The local Taylor network and its Lipschitz constant.}
Fix $\beta\in\mathcal B_\varepsilon$. We now construct a network which
approximates the Taylor polynomial $T_\beta$ from Step~1 whenever
$x\in Q_\beta$ lies outside the boundary strips.

If
\[
x\in
Q_\beta\setminus\Omega_{K_\varepsilon,\tau_\varepsilon},
\]
then \eqref{eq:nn-grid-map-vertex} gives
\[
Q_\varepsilon(x)=x_\beta,
\qquad
x-Q_\varepsilon(x)=x-x_\beta.
\]
Moreover, by \eqref{eq:nn-coefficient-interpolation},
\begin{equation}
\label{eq:nn-retrieved-coefficient}
\chi_{\alpha,\varepsilon}
\bigl(a_\varepsilon(Q_\varepsilon(x))\bigr)
=
\frac{\partial^\alpha g(x_\beta)}{\alpha!}.
\end{equation}
Thus the first quantity in \eqref{eq:nn-retrieved-coefficient} is exactly
the coefficient multiplying $(x-x_\beta)^\alpha$ in $T_\beta(x)$.

We next approximate the monomial. Since $x,Q_\varepsilon(x)\in[0,1]^D$,
\[
x-Q_\varepsilon(x)\in[-1,1]^D.
\]
Choose a fixed
\[
A>\max\{C_0,2\}.
\]
Apply Lemma~\ref{lem:nn-monomial-lip} with this $A$, with
$r=r_s$, and with approximation accuracy $\varepsilon$. For
every $|\alpha|\le r_s$,
\begin{equation}
\label{eq:nn-local-monomial-error}
\left|
P_{\alpha,\varepsilon}
\bigl(x-Q_\varepsilon(x)\bigr)
-
\bigl(x-Q_\varepsilon(x)\bigr)^\alpha
\right|
\le\varepsilon.
\end{equation}
Since
\[
\left|
\bigl(x-Q_\varepsilon(x)\bigr)^\alpha
\right|\le1,
\]
the output of $P_{\alpha,\varepsilon}$ is bounded in absolute value by
$2$ for sufficiently small $\varepsilon$. Together with
\eqref{eq:nn-coefficient-interpolation-bound}, this shows that the two
quantities to be multiplied lie in $[-A,A]$.

Define
\begin{equation}
\label{eq:nn-local-network}
\widetilde g_\varepsilon(x)
:=
\sum_{|\alpha|\le r_s}
\operatorname{Mult}_{\varepsilon}\!\left(
 \chi_{\alpha,\varepsilon}
   \bigl(a_\varepsilon(Q_\varepsilon(x))\bigr),
 P_{\alpha,\varepsilon}
   \bigl(x-Q_\varepsilon(x)\bigr)
\right).
\end{equation}
For
$x\in Q_\beta\setminus\Omega_{K_\varepsilon,\tau_\varepsilon}$,
\eqref{eq:nn-retrieved-coefficient} gives, for each
$|\alpha|\le r_s$,
\begin{align*}
&
\left|
\operatorname{Mult}_{\varepsilon}\!\left(
 \frac{\partial^\alpha g(x_\beta)}{\alpha!},
 P_{\alpha,\varepsilon}(x-x_\beta)
\right)
-
\frac{\partial^\alpha g(x_\beta)}{\alpha!}
(x-x_\beta)^\alpha
\right|
\\
&\qquad\le
\left|
\operatorname{Mult}_{\varepsilon}\!\left(
 \frac{\partial^\alpha g(x_\beta)}{\alpha!},
 P_{\alpha,\varepsilon}(x-x_\beta)
\right)
-
\frac{\partial^\alpha g(x_\beta)}{\alpha!}
P_{\alpha,\varepsilon}(x-x_\beta)
\right|
\\
&\qquad\quad+
\left|
\frac{\partial^\alpha g(x_\beta)}{\alpha!}
\right|
\left|
P_{\alpha,\varepsilon}(x-x_\beta)
-
(x-x_\beta)^\alpha
\right|
\\
&\qquad\le
(1+C_0)\varepsilon
\le C\varepsilon,
\end{align*}
where the first term is bounded by the multiplication approximation in
Lemma~\ref{lem:nn-monomial-lip}, and the second by
\eqref{eq:nn-taylor-coefficient-bound} and
\eqref{eq:nn-local-monomial-error}. The number of multi-indices
$|\alpha|\le r_s$ depends only on the fixed quantities $D$
and $s$. Summing the preceding bound therefore yields
\[
|\widetilde g_\varepsilon(x)-T_\beta(x)|
\le C\varepsilon.
\]
Combining this with \eqref{eq:nn-local-taylor} gives
\begin{equation}
\label{eq:nn-away-boundary-approx}
|\widetilde g_\varepsilon(x)-g(x)|
\le C\varepsilon,
\qquad
x\in
Q_\beta\setminus\Omega_{K_\varepsilon,\tau_\varepsilon}.
\end{equation}

We next verify the network architecture. The network $Q_\varepsilon$ from
Step~2 and each coefficient network $\chi_{\alpha,\varepsilon}$ from
Step~3 have width $CW_\varepsilon$, depth $CL_\varepsilon$, and parameters
bounded independently of $\varepsilon$. The linear functional
$a_\varepsilon$ is represented by one affine layer with parameters bounded
by a fixed constant. Lemma~\ref{lem:nn-monomial-lip} gives fixed width,
depth $O(\log(1/\varepsilon))=O(L_\varepsilon)$, and uniformly bounded
parameters for $P_{\alpha,\varepsilon}$ and
$\operatorname{Mult}_\varepsilon$.

The coordinates of $x$ can be carried through the preceding layers by
fixed-width identity subnetworks so that $x-Q_\varepsilon(x)$ can be
formed when the monomial networks are evaluated. Since $D$ is fixed and
the number of multi-indices $|\alpha|\le r_s$ is fixed, all
terms in \eqref{eq:nn-local-network} can be computed in parallel and then
added in the final layer. Hence $\widetilde g_\varepsilon$ is represented
by a network of width $CW_\varepsilon$, depth $CL_\varepsilon$, and a
parameter bound independent of $\varepsilon$.

It remains to bound the Lipschitz constant. By
\eqref{eq:nn-grid-map-lip},
\eqref{eq:nn-coefficient-interpolation}, and the fixed Lipschitz bound for
$a_\varepsilon$,
\begin{equation}
\label{eq:nn-coefficient-composition-lip}
\operatorname{Lip}\!\left(
\chi_{\alpha,\varepsilon}\circ
a_\varepsilon\circ
Q_\varepsilon
\right)
\le
CK_\varepsilon J_\varepsilon^2
\frac{1}{K_\varepsilon\varepsilon}
=
C\frac{J_\varepsilon^2}{\varepsilon}.
\end{equation}
Moreover,
\[
\operatorname{Lip}(\operatorname{id}-Q_\varepsilon)
\le
1+\operatorname{Lip}(Q_\varepsilon)
\le
C\left(
1+\frac{1}{K_\varepsilon\varepsilon}
\right).
\]
Since Lemma~\ref{lem:nn-monomial-lip} gives
$\operatorname{Lip}(P_{\alpha,\varepsilon})\le C$,
\begin{equation}
\label{eq:nn-monomial-composition-lip}
\operatorname{Lip}\!\left(
P_{\alpha,\varepsilon}
\circ(\operatorname{id}-Q_\varepsilon)
\right)
\le
C\left(
1+\frac{1}{K_\varepsilon\varepsilon}
\right)
\le
C\frac{J_\varepsilon^2}{\varepsilon},
\end{equation}
where the last inequality uses $J_\varepsilon\ge1$,
$K_\varepsilon\ge1$, and $\varepsilon<1$.

The multiplication network is Lipschitz on $[-A,A]^2$ with a constant
independent of $\varepsilon$ by
\eqref{eq:nn-monomial-lip}. Therefore the Lipschitz constant of each
summand in \eqref{eq:nn-local-network} is at most
\[
C\left\{
\operatorname{Lip}\!\left(
\chi_{\alpha,\varepsilon}\circ
a_\varepsilon\circ Q_\varepsilon
\right)
+
\operatorname{Lip}\!\left(
P_{\alpha,\varepsilon}\circ
(\operatorname{id}-Q_\varepsilon)
\right)
\right\}
\le
C\frac{J_\varepsilon^2}{\varepsilon}.
\]
Again, the number of summands depends only on $D$ and $s$. Hence
\begin{equation}
\label{eq:nn-local-network-lip}
\operatorname{Lip}(\widetilde g_\varepsilon)
\le
C\frac{J_\varepsilon^2}{\varepsilon}.
\end{equation}

\paragraph{Step 5: Removing the grid-boundary strips.}
Apply Lemma~\ref{lem:nn-median-smoothing} to the target function $g$ and
the preliminary network $\widetilde g_\varepsilon$, with
\[
K=K_\varepsilon,
\qquad
\delta=\tau_\varepsilon,
\qquad
\mathcal B=\mathcal I_\varepsilon,
\qquad
\eta=C\varepsilon.
\]
Since $\mathcal I_\varepsilon^+=\mathcal B_\varepsilon$, the required
approximation premise is exactly \eqref{eq:nn-away-boundary-approx}
for $\beta\in\mathcal B_\varepsilon$. Since $s\ge1$ and $g$ belongs
to the fixed H\"older ball, $\operatorname{Lip}(g)\le C$. Hence
\[
\eta+D\operatorname{Lip}(g)\tau_\varepsilon
\le C\varepsilon
\]
by \eqref{eq:nn-boundary-width}. Equation~\eqref{eq:nn-median-approx}
therefore gives a network $g_\varepsilon^\circ$ such that
\[
|g_\varepsilon^\circ(x)-g(x)|
\le C\varepsilon
\]
on every cube $Q_\beta$ with $\beta\in\mathcal I_\varepsilon$, and
consequently on $\mathcal A$. This proves \eqref{eq:nn-lowdim-approx}.

By \eqref{eq:nn-median-lip} and
\eqref{eq:nn-local-network-lip},
\[
\operatorname{Lip}(g_\varepsilon^\circ)
\le
\operatorname{Lip}(\widetilde g_\varepsilon)
\le
C\frac{J_\varepsilon^2}{\varepsilon}.
\]
Finally, \eqref{eq:nn-local-complexity} gives
\[
J_\varepsilon
\le
C\varepsilon^{-d/s},
\]
and therefore
\[
\operatorname{Lip}(g_\varepsilon^\circ)
\le
C\varepsilon^{-(1+2d/s)},
\]
which proves \eqref{eq:nn-lowdim-lip}.

The width, depth, and parameter conclusions in
Lemma~\ref{lem:nn-median-smoothing}, together with the corresponding bounds
for $\widetilde g_\varepsilon$ established in Step~4, give
\[
\operatorname{width}(g_\varepsilon^\circ)
\le
C_D(CW_\varepsilon+1)
\le
CW_\varepsilon,
\]
and
\[
\operatorname{depth}(g_\varepsilon^\circ)
\le
CL_\varepsilon+C_D
\le
CL_\varepsilon,
\]
after enlarging the fixed constants. The parameter bound remains a fixed
constant as well. This completes the proof.
\end{proof}

\subsection{Composing the subnetworks}

\begin{proposition}
\label{prop:nn-composite-approx}
Under \eqref{eq:nn-composition}--\eqref{eq:nn-minkowski-dimension}, there is a
sequence of ReLU networks $f_n^\circ$ such that, for all sufficiently large
$n$,
\begin{align}
\label{eq:nn-composite-sup-approx}
|f_n^\circ-f|_{\infty,\mathcal M}
&\le C\varepsilon_n,\\
\label{eq:nn-composite-lip}
\operatorname{Lip}(f_n^\circ)
&\le C\varepsilon_n^{-\sum_{i=0}^q\kappa_i}
\le Cn^{\lambda_{\rm NL}},\\
\label{eq:nn-composite-size}
\operatorname{depth}(f_n^\circ)&\le C L_n,
\qquad
\operatorname{width}(f_n^\circ)\le C W_n,
\end{align}
all weights and biases are bounded by a fixed constant, and
\begin{equation}
\label{eq:nn-composite-output-bound}
|f_n^\circ|_{\infty,[0,1]^p}\le F.
\end{equation}
Consequently, after choosing the fixed constants in
\eqref{eq:nn-architecture} and $B_{\rm net}$ sufficiently large, every
$\lambda>\lambda_{\rm NL}$ satisfies
\begin{equation}
\label{eq:nn-approximant-in-stable}
f_n^\circ\in\mathcal F_n^{(\lambda)}
\qquad\text{eventually}.
\end{equation}
\end{proposition}

\begin{proof}
The proof has three steps. First, we apply
Proposition~\ref{prop:nn-lowdim-lip} separately to every scalar component
$\bar g_{ij}$ of the composition. The approximating network at level $i$
will be evaluated at the output of the preceding approximating levels,
rather than at the exact output of
$g_{i-1}\circ\cdots\circ g_0$. We therefore construct each component
approximation on a small enlargement of its exact input set
$\mathcal M_{ij}$. Second, we compose the component networks and show
inductively that the accumulated approximation error remains at most
$\varepsilon_n$. Finally, we combine the componentwise Lipschitz and
architecture bounds.

\paragraph{Step 1: Approximation of the component functions.}
Because the number of component functions is fixed and every $s_{ij}\ge1$,
there is a constant $L_0<\infty$ such that
\[
\operatorname{Lip}(\bar g_{ij})\le L_0
\]
for every $(i,j)$. Since there are only finitely many components, the
constant in the approximation bound of
Proposition~\ref{prop:nn-lowdim-lip} can also be chosen uniformly over
$(i,j)$. Denote such a common constant by $C_{\rm app}$. Choose
$C_q<\infty$ such that
\begin{equation}
\label{eq:nn-propagation-constant}
C_{\rm app}\sum_{k=0}^qL_0^k\le C_q,
\end{equation}
and put
\[
\bar\varepsilon_n:=\frac{\varepsilon_n}{C_q}.
\]
Thus each scalar component will be approximated with error at most
$C_{\rm app}\bar\varepsilon_n$, and
\eqref{eq:nn-propagation-constant} ensures that these errors remain below
$\varepsilon_n$ after propagation through the finitely many levels.

Fix a component $(i,j)$. Recall that
\[
\mathcal M_{ij}
=
\pi_{S_{ij}}\bigl(G_{i-1}(\mathcal M)\bigr)
\]
is the set of inputs at which the exact component $\bar g_{ij}$ is
evaluated. Since the approximating composition need not produce a point
exactly in $\mathcal M_{ij}$, define
\begin{equation}
\label{eq:nn-component-enlargement}
\mathcal A_{ij,n}
:=
\left\{
z\in[-F,F]^{|S_{ij}|}:
\operatorname{dist}_\infty(z,\mathcal M_{ij})
\le\varepsilon_n
\right\}.
\end{equation}
We construct the approximation of $\bar g_{ij}$ on
$\mathcal A_{ij,n}$.

For accuracy $\bar\varepsilon_n$, let
\begin{equation}
\label{eq:nn-component-grid-scale}
K_{ij,n}
:=
\left\lceil
c_K\bar\varepsilon_n^{-1/s_{ij}}
\right\rceil,
\qquad
\eta_{ij,n}:=(2K_{ij,n})^{-1}.
\end{equation}
We first verify the covering condition of
Proposition~\ref{prop:nn-lowdim-lip}.

By \eqref{eq:nn-minkowski-dimension}, for every $(i,j)$ we have
\begin{equation}
\label{eq:nn-component-cover-from-minkowski}
N\!\left(\eta,\mathcal M_{ij},\|\cdot\|_\infty\right)
\le C_{\mathcal M}\eta^{-d_{ij}},
\qquad 0<\eta\le1.
\end{equation}

For sufficiently large $n$, $\eta_{ij,n}\le\eta_0$. Take an
$\eta_{ij,n}$-cover of $\mathcal M_{ij}$. If
$z\in\mathcal A_{ij,n}$, then $z$ is within $\varepsilon_n$ of some point
of $\mathcal M_{ij}$ and hence within
$\eta_{ij,n}+\varepsilon_n$ of the center of one of these covering balls.
A sup-norm ball of radius
$\eta_{ij,n}+\varepsilon_n$ can be covered by at most
\[
C\left(
1+\frac{\varepsilon_n}{\eta_{ij,n}}
\right)^{|S_{ij}|}
\]
sup-norm balls of radius $\eta_{ij,n}$. Moreover,
\[
\eta_{ij,n}
\asymp
\bar\varepsilon_n^{1/s_{ij}}.
\]
Since $s_{ij}\ge1$ and $\bar\varepsilon_n$ differs from
$\varepsilon_n$ only by the fixed factor $C_q$,
\[
\frac{\varepsilon_n}{\eta_{ij,n}}
\le C
\]
for all sufficiently large $n$. Combining this observation with
\eqref{eq:nn-component-cover-from-minkowski} gives
\begin{equation}
\label{eq:nn-enlarged-component-cover}
N\!\left(
\eta_{ij,n},\mathcal A_{ij,n},\|\cdot\|_\infty
\right)
\le
C\eta_{ij,n}^{-d_{ij}}
\le
C K_{ij,n}^{d_{ij}}.
\end{equation}
Thus the covering condition
\eqref{eq:nn-lowdim-cover} in
Proposition~\ref{prop:nn-lowdim-lip} holds for
$\mathcal A_{ij,n}$ with accuracy $\bar\varepsilon_n$ and exponent
$d_{ij}$.

Apply Proposition~\ref{prop:nn-lowdim-lip} to $\bar g_{ij}$ on
$\mathcal A_{ij,n}$ and clip the resulting scalar network to $[-F,F]$.
Denote this clipped network by $\bar g_{ij,n}^\circ$. Since
$\bar g_{ij}$ itself takes values in $[-F,F]$, clipping does not increase
the approximation error; since clipping is one-Lipschitz, it does not
increase the Lipschitz constant either. Define the corresponding network
on the full input of level $i$ by
\begin{equation}
\label{eq:nn-component-network}
g_{ij,n}^\circ(x)
:=
\bar g_{ij,n}^\circ(\pi_{S_{ij}}x).
\end{equation}
The coordinate projection $\pi_{S_{ij}}$ is one-Lipschitz in the sup norm.
Therefore Proposition~\ref{prop:nn-lowdim-lip} gives
\begin{equation}
\label{eq:nn-component-approx}
\sup_{z\in\mathcal A_{ij,n}}
\left|
\bar g_{ij,n}^\circ(z)-\bar g_{ij}(z)
\right|
\le
C_{\rm app}\bar\varepsilon_n,
\qquad
\operatorname{Lip}(g_{ij,n}^\circ)
\le
C\bar\varepsilon_n^{-(1+2d_{ij}/s_{ij})}.
\end{equation}
By the definition of $\kappa_i$ in
\eqref{eq:nn-kappa-lambda} and because
$\bar\varepsilon_n$ is a fixed multiple of $\varepsilon_n$,
\begin{equation}
\label{eq:nn-component-lip-level}
\operatorname{Lip}(g_{ij,n}^\circ)
\le
C\varepsilon_n^{-\kappa_i}.
\end{equation}

The architecture supplied by
Proposition~\ref{prop:nn-lowdim-lip} also fits inside the architecture
chosen in \eqref{eq:nn-architecture}. Indeed,
\[
\bar\varepsilon_n^{-d_{ij}/s_{ij}}
\le
C\varepsilon_n^{-\vartheta_*}
\le
C J_n
\]
by \eqref{eq:nn-intrinsic-rate} and \eqref{eq:nn-epsilon-J}, and
\[
\log(1/\bar\varepsilon_n)\asymp\log n.
\]
Hence the width and depth supplied by
Proposition~\ref{prop:nn-lowdim-lip} are bounded by
$CW_n$ and $CL_n$, respectively. Since the number $D_{i+1}$ of
coordinates at each level is fixed, the scalar component networks at a
fixed level can be run in parallel without changing these orders. Their
parameters are bounded by one constant independent of $n$.

\paragraph{Step 2: Composition and propagation of the approximation error.}
For every level $i$, collect its coordinate networks into
\[
g_{i,n}^\circ
:=
(g_{ij,n}^\circ)_{j=1}^{D_{i+1}}.
\]
Define
\[
G_{-1,n}^\circ(x):=x,
\qquad
G_{i,n}^\circ
:=
g_{i,n}^\circ\circ\cdots\circ g_{0,n}^\circ,
\qquad
i=0,\ldots,q.
\]
Because every scalar component network was clipped to $[-F,F]$,
\[
G_{i,n}^\circ(x)\in[-F,F]^{D_{i+1}}
\]
for every $i$ and every input $x$.

We now compare $G_{i,n}^\circ$ with the exact partial composition $G_i$.
Put
\begin{equation}
\label{eq:nn-propagated-error}
\delta_i
:=
\sup_{x\in\mathcal M}
\|G_i(x)-G_{i,n}^\circ(x)\|_\infty,
\qquad
\delta_{-1}:=0.
\end{equation}
We prove inductively that
\[
\delta_i\le\varepsilon_n,
\qquad
i=0,\ldots,q.
\]

Suppose $\delta_{i-1}\le\varepsilon_n$. Fix
$x\in\mathcal M$ and a coordinate $j$ at level $i$, and put
\[
u
:=
\pi_{S_{ij}}(G_{i-1}(x)),
\qquad
u^\circ
:=
\pi_{S_{ij}}(G_{i-1,n}^\circ(x)).
\]
By the definition of $\mathcal M_{ij}$,
\[
u\in\mathcal M_{ij}.
\]
The clipping of the preceding component networks gives
\[
u^\circ\in[-F,F]^{|S_{ij}|},
\]
and the induction assumption gives
\[
\|u-u^\circ\|_\infty
\le
\delta_{i-1}
\le
\varepsilon_n.
\]
Consequently,
\[
u^\circ\in\mathcal A_{ij,n}
\]
by \eqref{eq:nn-component-enlargement}. Thus the componentwise
approximation bound \eqref{eq:nn-component-approx} is valid at
$u^\circ$. Using also the $L_0$-Lipschitz property of $\bar g_{ij}$,
\begin{align*}
&
|g_{ij}(G_{i-1}(x))
   -g_{ij,n}^\circ(G_{i-1,n}^\circ(x))|
\\
&\qquad=
|\bar g_{ij}(u)-\bar g_{ij,n}^\circ(u^\circ)|
\\
&\qquad\le
|\bar g_{ij}(u)-\bar g_{ij}(u^\circ)|
+
|\bar g_{ij}(u^\circ)-\bar g_{ij,n}^\circ(u^\circ)|
\\
&\qquad\le
L_0\delta_{i-1}
+
C_{\rm app}\bar\varepsilon_n.
\end{align*}
Taking the maximum over $j$ and then the supremum over
$x\in\mathcal M$ gives
\begin{equation}
\label{eq:nn-error-recursion}
\delta_i
\le
L_0\delta_{i-1}
+
C_{\rm app}\bar\varepsilon_n.
\end{equation}
Since $\delta_{-1}=0$, iterating
\eqref{eq:nn-error-recursion} yields
\begin{equation}
\label{eq:nn-composition-error}
\delta_i
\le
C_{\rm app}\bar\varepsilon_n
\sum_{k=0}^{i}L_0^k
\le
\varepsilon_n,
\qquad
i=0,\ldots,q,
\end{equation}
where the last inequality follows from
\eqref{eq:nn-propagation-constant}. This also verifies the induction
assumption at every level.

Since $G_q=f$, define
\begin{equation}
\label{eq:nn-final-composite-definition}
f_n^\circ:=G_{q,n}^\circ.
\end{equation}
The case $i=q$ in \eqref{eq:nn-composition-error} gives
\[
|f_n^\circ-f|_{\infty,\mathcal M}
\le
\varepsilon_n,
\]
which proves \eqref{eq:nn-composite-sup-approx}.

\paragraph{Step 3: Lipschitz constant, architecture, and sieve membership.}
Under the sup norm, the Lipschitz constant of the vector-valued network
$g_{i,n}^\circ$ is the maximum of the Lipschitz constants of its
coordinates. Hence \eqref{eq:nn-component-lip-level} gives
\[
\operatorname{Lip}(g_{i,n}^\circ)
\le
C\varepsilon_n^{-\kappa_i}.
\]
The Lipschitz constant of a composition is at most the product of the
Lipschitz constants of its factors. Therefore
\begin{equation}
\label{eq:nn-composition-lip-product}
\operatorname{Lip}(f_n^\circ)
\le
C\prod_{i=0}^q
\varepsilon_n^{-\kappa_i}
=
C\varepsilon_n^{-\sum_{i=0}^q\kappa_i}.
\end{equation}
By \eqref{eq:nn-epsilon-J} and
\eqref{eq:nn-kappa-lambda},
\[
\varepsilon_n^{-\sum_{i=0}^q\kappa_i}
=
n^{\lambda_{\rm NL}}
(\log n)^{-4\lambda_{\rm NL}}
\le
n^{\lambda_{\rm NL}},
\]
which proves \eqref{eq:nn-composite-lip}.

At every level there are only finitely many coordinate networks, and the
number $q+1$ of levels is fixed. Parallelizing the coordinates therefore
changes the width only by a fixed factor, and composing the levels changes
the depth only by a fixed factor. The bounds established in Step~1 give
\[
\operatorname{width}(f_n^\circ)
\le
CW_n,
\qquad
\operatorname{depth}(f_n^\circ)
\le
CL_n,
\]
and all weights and biases are bounded by one constant independent of
$n$. This proves \eqref{eq:nn-composite-size}.

Because every scalar component network was clipped to $[-F,F]$, this
applies in particular to the scalar output of the final level. Hence
\[
|f_n^\circ|_{\infty,[0,1]^p}
\le
F,
\]
which proves \eqref{eq:nn-composite-output-bound}. No additional clipping
of $f_n^\circ$ is needed.

Finally, if $\lambda>\lambda_{\rm NL}$, then
\[
Cn^{\lambda_{\rm NL}}\le n^\lambda
\]
for all sufficiently large $n$. Choosing the fixed constants
$C_L,C_W$ in \eqref{eq:nn-architecture} and the fixed parameter bound
$B_{\rm net}$ sufficiently large to absorb the fixed constants in the
preceding construction gives
\[
f_n^\circ\in\mathcal F_n^{(\lambda)}
\]
eventually, which proves \eqref{eq:nn-approximant-in-stable}.
\end{proof}

\bibliographystyle{plainnat}
\bibliography{reference}

\begin{thebibliography}{51}
\providecommand{\natexlab}[1]{#1}
\providecommand{\url}[1]{\texttt{#1}}
\expandafter\ifx\csname urlstyle\endcsname\relax
  \providecommand{\doi}[1]{doi: #1}\else
  \providecommand{\doi}{doi: \begingroup \urlstyle{rm}\Url}\fi

\bibitem[Andersen et~al.(2025)Andersen, Tan, Todorov, and
  Zhang]{andersen:tan:todorov:zhang:2025}
T.~G. Andersen, Y.~Tan, V.~Todorov, and Z.~Zhang.
\newblock On-line detection of changes in the shape of intraday volatility
  curves.
\newblock \emph{Journal of Econometrics}, 252\penalty0 (Part A):\penalty0
  106089, 2025.
\newblock \doi{10.1016/j.jeconom.2025.106089}.

\bibitem[Aue and Kirch(2024)]{aue:kirch:2024}
A.~Aue and C.~Kirch.
\newblock The state of cumulative sum sequential change point testing seventy
  years after {Page}.
\newblock \emph{Biometrika}, Volume 111(2):\penalty0 367--391, 2024.

\bibitem[Bastian and Kutta(2025)]{bastian:kutta:2025}
P.~Bastian and T.~Kutta.
\newblock {TWIN}: Two window inspection for online change point detection,
  2025.
\newblock URL \url{https://arxiv.org/abs/2510.11348}.

\bibitem[Berkes et~al.(2009)Berkes, H{\"o}rmann, and
  Schauer]{berkes:hormann:schauer:2009}
I.~Berkes, S.~H{\"o}rmann, and J.~Schauer.
\newblock Asymptotic results for the empirical process of stationary sequences.
\newblock \emph{Stochastic Processes and their Applications}, 119\penalty0
  (4):\penalty0 1298--1324, 2009.
\newblock \doi{10.1016/j.spa.2008.06.010}.

\bibitem[Bifet and Gavald{\`a}(2007)]{doi:10.1137/1.9781611972771.42}
A.~Bifet and R.~Gavald{\`a}.
\newblock Learning from time-changing data with adaptive windowing.
\newblock In \emph{Proceedings of the 2007 SIAM International Conference on
  Data Mining (SDM)}, pages 443--448, 2007.
\newblock \doi{10.1137/1.9781611972771.42}.
\newblock URL \url{https://epubs.siam.org/doi/abs/10.1137/1.9781611972771.42}.

\bibitem[Bogachev(1998)]{Bogachev:1998}
V.~I. Bogachev.
\newblock \emph{{Gaussian} measures}, volume~62 of \emph{Mathematical Surveys
  and Monographs}.
\newblock American Mathematical Society, Providence, RI, 1998.
\newblock ISBN 978-0-8218-1054-5.
\newblock \doi{10.1090/surv/062}.

\bibitem[Boniece et~al.(2026)Boniece, Horv{\'a}th, and
  Trapani]{boniece:horvath:trapani:2026}
B.~C. Boniece, L.~Horv{\'a}th, and L.~Trapani.
\newblock Online detection of distributional changes for time series in metric
  spaces.
\newblock \emph{arXiv preprint arXiv:2608.26422}, 2026.

\bibitem[Chevallier(2023)]{chevallier2023}
J.~Chevallier.
\newblock Uniform in time modulus of continuity of {Brownian} motion.
\newblock \emph{arXiv preprint arXiv:2312.15931}, 2023.
\newblock URL \url{https://arxiv.org/abs/2312.15931}.

\bibitem[Chu et~al.(1996)Chu, Stinchcombe, and
  White]{chu:stinchcombe:white:1996}
C.-S.~J. Chu, M.~Stinchcombe, and H.~White.
\newblock Monitoring structural change.
\newblock \emph{Econometrica}, 64(5):\penalty0 1045--1065, 1996.

\bibitem[Dedecker et~al.(2013)Dedecker, Merlev{\`e}de, and
  Rio]{dedecker:merlevede:rio:2013}
J.~Dedecker, F.~Merlev{\`e}de, and E.~Rio.
\newblock Strong approximation results for the empirical process of stationary
  sequences.
\newblock \emph{The Annals of Probability}, 41\penalty0 (5):\penalty0
  3658--3696, 2013.
\newblock \doi{10.1214/12-AOP798}.

\bibitem[D{\"o}rnemann et~al.(2027)D{\"o}rnemann, Kokoszka, Kutta, and
  Lee]{doernemann:2027}
N.~D{\"o}rnemann, P.~Kokoszka, T.~Kutta, and S.~Lee.
\newblock Monitoring for a phase transition in a time series of {Wigner}
  matrices.
\newblock \emph{Journal of the Royal Statistical Society Series B: Statistical
  Methodology}, 2027.
\newblock URL \url{https://arxiv.org/abs/2507.04983}.
\newblock Accepted for publication.

\bibitem[Dvoretzky et~al.(1956)Dvoretzky, Kiefer, and
  Wolfowitz]{dvoretzky:kiefer:wolfowitz:1956}
A.~Dvoretzky, J.~Kiefer, and J.~Wolfowitz.
\newblock Asymptotic minimax character of the sample distribution function and
  of the classical multinomial estimator.
\newblock \emph{The Annals of Mathematical Statistics}, 27\penalty0
  (3):\penalty0 642--669, 1956.

\bibitem[Gama et~al.(2014)Gama, {\v Z}liobait{\.e}, Bifet, Pechenizkiy, and
  Bouchachia]{Gama2014ConceptDrift}
J.~Gama, I.~{\v Z}liobait{\.e}, A.~Bifet, M.~Pechenizkiy, and A.~Bouchachia.
\newblock A survey on concept drift adaptation.
\newblock \emph{ACM Computing Surveys}, 46\penalty0 (4):\penalty0 44:1--44:37,
  2014.
\newblock \doi{10.1145/2523813}.

\bibitem[Ghezzi et~al.(2025)Ghezzi, Rossi, and
  Trapani]{ghezzi:rossi:trapani:2025}
F.~Ghezzi, E.~Rossi, and L.~Trapani.
\newblock Fast on-line changepoint detection using heavily-weighted {CUSUM} and
  veto-based decision rules.
\newblock \emph{Journal of Econometrics}, 251:\penalty0 106071, 2025.
\newblock ISSN 0304-4076.
\newblock \doi{10.1016/j.jeconom.2025.106071}.
\newblock URL
  \url{https://www.sciencedirect.com/science/article/pii/S0304407625001253}.

\bibitem[G{\"o}smann et~al.(2022)G{\"o}smann, Stoehr, Heiny, and
  Dette]{gosmann:stoehr:heiny:dette:2022}
J.~G{\"o}smann, C.~Stoehr, J.~Heiny, and H.~Dette.
\newblock Sequential change point detection in high dimensional time series.
\newblock \emph{Electronic Journal of Statistics}, 16:\penalty0 3608--3671,
  2022.

\bibitem[Gunasekara et~al.(2023)Gunasekara, Pfahringer, Gomes, and
  Bifet]{gunasekara:2023}
N.~Gunasekara, B.~Pfahringer, H.~M. Gomes, and A.~Bifet.
\newblock Survey on online streaming continual learning.
\newblock In \emph{Proceedings of the Thirty-Second International Joint
  Conference on Artificial Intelligence}, pages 6628--6637, 2023.
\newblock \doi{10.24963/ijcai.2023/743}.

\bibitem[Gy{\"o}rfi et~al.(2002)Gy{\"o}rfi, Kohler, Krzy{\.z}ak, and
  Walk]{gyorfi2002distribution}
L.~Gy{\"o}rfi, M.~Kohler, A.~Krzy{\.z}ak, and H.~Walk.
\newblock \emph{A distribution-free theory of nonparametric regression}.
\newblock Springer, 2002.

\bibitem[Hinder et~al.(2024)Hinder, Vaquet, and Hammer]{Hinder2024ConceptDrift}
F.~Hinder, V.~Vaquet, and B.~Hammer.
\newblock One or two things we know about concept drift---a survey on
  monitoring in evolving environments. {Part A}: Detecting concept drift.
\newblock \emph{Frontiers in Artificial Intelligence}, 7:\penalty0 1330257,
  2024.
\newblock \doi{10.3389/frai.2024.1330257}.

\bibitem[Horv{\'a}th and Rice(2024)]{horvath:rice:2024}
L.~Horv{\'a}th and G.~Rice.
\newblock \emph{Change point analysis for time series}.
\newblock Springer Series in Statistics. Springer Cham, 1 edition, 2024.
\newblock ISBN 978-3-031-51608-5.
\newblock \doi{10.1007/978-3-031-51609-2}.
\newblock URL \url{https://doi.org/10.1007/978-3-031-51609-2}.

\bibitem[Horv{\'a}th and Trapani(2026)]{horvath:trapani:2026}
L.~Horv{\'a}th and L.~Trapani.
\newblock Real-time monitoring with {RCA} models.
\newblock \emph{Econometric Theory}, 42\penalty0 (3):\penalty0 514--547, 2026.
\newblock \doi{10.1017/S0266466625000052}.

\bibitem[Horv{\'a}th et~al.(2004)Horv{\'a}th, Hu{\v s}kov{\'a}, Kokoszka, and
  Steinebach]{horvath:kokoszka:huskova:steinebach:2004}
L.~Horv{\'a}th, M.~Hu{\v s}kov{\'a}, P.~Kokoszka, and J.~Steinebach.
\newblock Monitoring changes in linear models.
\newblock \emph{Journal of Statistical Planning and Inference}, 126:\penalty0
  225--251, 2004.

\bibitem[Horv{\'a}th et~al.(2021)Horv{\'a}th, Kokoszka, and
  Wang]{horvath:kokoszka:wang:2021}
L.~Horv{\'a}th, P.~Kokoszka, and S.~Wang.
\newblock Monitoring for a change point in a sequence of distributions.
\newblock \emph{The Annals of Statistics}, 49\penalty0 (4):\penalty0
  2271--2291, 2021.
\newblock \doi{10.1214/20-AOS2036}.

\bibitem[Howard et~al.(2021)Howard, Ramdas, McAuliffe, and
  Sekhon]{howard:ramdas:mcauliffe:sekhon:2021}
S.~R. Howard, A.~Ramdas, J.~McAuliffe, and J.~Sekhon.
\newblock Time-uniform, nonparametric, nonasymptotic confidence sequences.
\newblock \emph{The Annals of Statistics}, 49\penalty0 (2):\penalty0
  1055--1080, 2021.
\newblock \doi{10.1214/20-AOS1991}.

\bibitem[Khmaladze and Koul(2009)]{khmaladze:koul:2009}
E.~V. Khmaladze and H.~L. Koul.
\newblock Goodness-of-fit problem for errors in nonparametric regression:
  Distribution free approach.
\newblock \emph{The Annals of Statistics}, 37\penalty0 (6A):\penalty0
  3165--3185, 2009.
\newblock \doi{10.1214/08-AOS680}.

\bibitem[Kohler and Langer(2021)]{kohler2021rate}
M.~Kohler and S.~Langer.
\newblock On the rate of convergence of fully connected deep neural network
  regression estimates.
\newblock \emph{The Annals of Statistics}, 49\penalty0 (4):\penalty0
  2231--2249, 2021.
\newblock \doi{10.1214/20-AOS2034}.

\bibitem[K{\"o}hne and Mies(2025)]{koehne:mies:2025}
J.~K{\"o}hne and F.~Mies.
\newblock At the edge of {Donsker}'s theorem: Asymptotics of multiscale scan
  statistics, 2025.
\newblock URL \url{https://arxiv.org/abs/2506.05112}.

\bibitem[Kosorok(2008)]{kosorok:2008}
M.~R. Kosorok.
\newblock \emph{Introduction to empirical processes and semiparametric
  inference}.
\newblock Springer, 2008.
\newblock \doi{10.1007/978-0-387-74978-5}.

\bibitem[Kurisu et~al.(2025)Kurisu, Fukami, and
  Koike]{KurisuFukamiKoike2025Adaptive}
D.~Kurisu, R.~Fukami, and Y.~Koike.
\newblock Adaptive deep learning for nonlinear time series models.
\newblock \emph{Bernoulli}, 31\penalty0 (1):\penalty0 240--270, 2025.
\newblock \doi{10.3150/24-BEJ1726}.

\bibitem[Kutta and D{\"o}rnemann(2025)]{kutta:doernemann:2025}
T.~Kutta and N.~D{\"o}rnemann.
\newblock Monitoring time series with short detection delay.
\newblock \emph{Electronic Journal of Statistics}, 19\penalty0 (1):\penalty0
  2239--2275, 2025.
\newblock \doi{10.1214/25-EJS2385}.

\bibitem[Kutta and Kokoszka(2025)]{Kutta:kokoszka:2025}
T.~Kutta and P.~Kokoszka.
\newblock Monitoring of functional time series.
\newblock \emph{Bernoulli}, 31\penalty0 (4):\penalty0 3356--3381, 2025.
\newblock \doi{10.3150/24-BEJ1850}.
\newblock URL \url{https://doi.org/10.3150/24-BEJ1850}.

\bibitem[Lee and Wei(1999)]{lee:wei:1999}
S.~Lee and C.-Z. Wei.
\newblock On residual empirical processes of stochastic regression models with
  applications to time series.
\newblock \emph{The Annals of Statistics}, 27\penalty0 (1):\penalty0 237--261,
  1999.
\newblock \doi{10.1214/aos/1018031109}.

\bibitem[Liu et~al.(2021)Liu, Gao, and Samworth]{liu:2021}
H.~Liu, C.~Gao, and R.~J. Samworth.
\newblock Minimax rates in sparse, high-dimensional change point detection.
\newblock \emph{The Annals of Statistics}, 49\penalty0 (2):\penalty0
  1081--1112, 2021.
\newblock \doi{10.1214/20-AOS1994}.

\bibitem[Ma and Safikhani(2022)]{MaSafikhani2022TemporallyDependent}
M.~Ma and A.~Safikhani.
\newblock Theoretical analysis of deep neural networks for temporally dependent
  observations.
\newblock In \emph{Advances in Neural Information Processing Systems},
  volume~35, pages 37324--37334, 2022.
\newblock \doi{10.52202/068431-2705}.

\bibitem[Massart(1990)]{massart:1990}
P.~Massart.
\newblock The tight constant in the {Dvoretzky}--{Kiefer}--{Wolfowitz}
  inequality.
\newblock \emph{The Annals of Probability}, 18\penalty0 (3):\penalty0
  1269--1283, 1990.

\bibitem[Moen(2027)]{moen:2027}
P.~A.~J. Moen.
\newblock Minimax rates in variance and covariance change-point testing.
\newblock \emph{Bernoulli}, 2027.
\newblock URL \url{https://arxiv.org/abs/2405.07757}.
\newblock Forthcoming.

\bibitem[Mohr and Neumeyer(2020)]{mohr:neumeyer:2020}
M.~Mohr and N.~Neumeyer.
\newblock Consistent nonparametric change point detection combining {CUSUM} and
  marked empirical processes.
\newblock \emph{Electronic Journal of Statistics}, 14\penalty0 (1):\penalty0
  2238--2271, 2020.
\newblock \doi{10.1214/20-EJS1715}.

\bibitem[Nagler and Langer(2026)]{nagler:langer:2026}
T.~Nagler and S.~Langer.
\newblock Optimal neural network approximation of smooth compositional
  functions on sets with low intrinsic dimension.
\newblock In S.~Hanneke and T.~Lattimore, editors, \emph{Proceedings of the
  Thirty-Ninth Conference on Learning Theory}, volume 336 of \emph{Proceedings
  of Machine Learning Research}, pages 5244--5272. PMLR, 2026.

\bibitem[Nakada and Imaizumi(2020)]{nakada2020adaptive}
R.~Nakada and M.~Imaizumi.
\newblock Adaptive approximation and generalization of deep neural network with
  intrinsic dimensionality.
\newblock \emph{Journal of Machine Learning Research}, 21\penalty0
  (174):\penalty0 1--38, 2020.

\bibitem[Neumeyer and Van~Keilegom(2009)]{neumeyer:vankeilegom:2009}
N.~Neumeyer and I.~Van~Keilegom.
\newblock Change-point tests for the error distribution in non-parametric
  regression.
\newblock \emph{Scandinavian Journal of Statistics}, 36\penalty0 (3):\penalty0
  518--541, 2009.
\newblock \doi{10.1111/j.1467-9469.2009.00639.x}.

\bibitem[Neumeyer and Van~Keilegom(2019)]{neumeyer:vankeilegom:2019}
N.~Neumeyer and I.~Van~Keilegom.
\newblock Bootstrap of residual processes in regression: To smooth or not to
  smooth?
\newblock \emph{Biometrika}, 106\penalty0 (2):\penalty0 385--400, 2019.
\newblock \doi{10.1093/biomet/asz009}.

\bibitem[Newey and West(1987)]{newey:west:1987}
W.~K. Newey and K.~D. West.
\newblock A simple, positive semi-definite, heteroskedasticity and
  autocorrelation consistent covariance matrix.
\newblock \emph{Econometrica}, 55\penalty0 (3):\penalty0 703--708, 1987.
\newblock ISSN 00129682, 14680262.
\newblock URL \url{http://www.jstor.org/stable/1913610}.

\bibitem[Otto and Breitung(2023)]{otto:breitung:2023}
S.~Otto and J.~Breitung.
\newblock Backward {CUSUM} for testing and monitoring structural change with an
  application to {COVID-19} pandemic data.
\newblock \emph{Econometric Theory}, 39\penalty0 (4):\penalty0 659--692, 2023.
\newblock \doi{10.1017/S0266466622000159}.
\newblock URL \url{https://doi.org/10.1017/S0266466622000159}.

\bibitem[Schmidt-Hieber(2020)]{schmidt-hieber2020nonparametric}
J.~Schmidt-Hieber.
\newblock Nonparametric regression using deep neural networks with {ReLU}
  activation function.
\newblock \emph{The Annals of Statistics}, 48\penalty0 (4):\penalty0
  1875--1897, 2020.
\newblock \doi{10.1214/19-AOS1875}.

\bibitem[Selk and Neumeyer(2013)]{selk:neumeyer:2013}
L.~Selk and N.~Neumeyer.
\newblock Testing for a change of the innovation distribution in nonparametric
  autoregression: The sequential empirical process approach.
\newblock \emph{Scandinavian Journal of Statistics}, 40\penalty0 (4):\penalty0
  770--788, 2013.
\newblock \doi{10.1111/sjos.12030}.

\bibitem[Shao(1995)]{Shao:1996}
Q.-M. Shao.
\newblock On a conjecture of {R{\'e}v{\'e}sz}.
\newblock \emph{Proceedings of the American Mathematical Society}, 123\penalty0
  (2):\penalty0 575--582, 1995.
\newblock ISSN 00029939, 10886826.
\newblock URL \url{http://www.jstor.org/stable/2160916}.

\bibitem[Shorack and Wellner(1986)]{shorack:wellner:1986}
G.~R. Shorack and J.~A. Wellner.
\newblock \emph{Empirical processes with applications to statistics}.
\newblock John Wiley \& Sons, New York, 1986.
\newblock ISBN 9780471867258.

\bibitem[Steland(2026)]{steland:2026}
A.~Steland.
\newblock Adaptive thresholds for monitoring and screening in imbalanced
  samples: Optimality and boosting sensitivity.
\newblock \emph{Annals of the Institute of Statistical Mathematics}, pages
  1--36, 2026.
\newblock \doi{10.1007/s10463-025-00970-9}.
\newblock URL \url{https://doi.org/10.1007/s10463-025-00970-9}.

\bibitem[Stone(1982)]{stone1982optimal}
C.~J. Stone.
\newblock Optimal global rates of convergence for nonparametric regression.
\newblock \emph{The Annals of Statistics}, 10\penalty0 (4):\penalty0
  1040--1053, 1982.

\bibitem[Webb et~al.(2016)Webb, Hyde, Cao, Nguyen, and
  Petitjean]{Webb2016Characterizing}
G.~I. Webb, R.~Hyde, H.~Cao, H.-L. Nguyen, and F.~Petitjean.
\newblock Characterizing concept drift.
\newblock \emph{Data Mining and Knowledge Discovery}, 30\penalty0 (4):\penalty0
  964--994, 2016.
\newblock \doi{10.1007/s10618-015-0448-4}.

\bibitem[Wu(2005)]{wu2005}
W.~B. Wu.
\newblock Nonlinear system theory: Another look at dependence.
\newblock \emph{Proceedings of the National Academy of Sciences of the United
  States of America}, 102\penalty0 (40):\penalty0 14150--14154, 2005.
\newblock \doi{10.1073/pnas.0506715102}.

\bibitem[Yu et~al.(2023)Yu, Madrid~Padilla, Wang, and
  Rinaldo]{Yu:Madrid:Wang:Alessandro:2023}
Y.~Yu, O.~H. Madrid~Padilla, D.~Wang, and A.~Rinaldo.
\newblock A note on online change point detection.
\newblock \emph{Sequential Analysis}, 42\penalty0 (4):\penalty0 438--471, 2023.
\newblock \doi{10.1080/07474946.2023.2276170}.
\newblock URL \url{https://doi.org/10.1080/07474946.2023.2276170}.

\end{thebibliography}

\end{document}